\def\JRSSBPageAudit{}
\ifdefined\JRSSBPageAudit
  \documentclass[12pt,a4paper]{article}
\else
  \documentclass[webpdf,modern,medium,namedate]{template}
\fi

\ifdefined\JRSSBPageAudit\else
  \onecolumn
\fi
\usepackage{amsmath,amssymb,amsthm,mathtools}
\usepackage{microtype}
\usepackage{graphicx}
\usepackage{booktabs}
\usepackage{xcolor}
\usepackage{etoolbox}
\usepackage[british]{babel}
\ifdefined\JRSSBPageAudit
  \usepackage{fix-cm}
  \usepackage[round,authoryear]{natbib}
  \usepackage{hyperref}
  \usepackage{caption}
\fi
\hypersetup{colorlinks=true,allcolors=black}
\ifdefined\JRSSBPageAudit
  \usepackage[a4paper,textwidth=170mm,textheight=672pt,centering]{geometry}
  \DeclareCaptionFont{jrssbaudit}{\linespread{1}\fontsize{10.5}{12.6}\selectfont}
  \makeatletter
  \patchcmd{\section}{2.3ex \@plus.2ex}
    {\dimexpr 2.3ex-3pt\relax \@plus.2ex}{}{
      \PackageError{jrssb}{Cannot adjust section spacing}{Check article.cls}}
  \patchcmd{\subsection}{1.5ex \@plus .2ex}
    {\dimexpr 1.5ex-2pt\relax \@plus .2ex}{}{
      \PackageError{jrssb}{Cannot adjust subsection spacing}{Check article.cls}}
  \makeatother
\else
  \makeatletter
  \pretocmd{\@figurecaption}{\linespread{1}\fontsize{10.5}{12.6}\selectfont}{}{
    \PackageError{jrssb}{Cannot set figure caption font}{Check template.cls}}
  \patchcmd{\@tablecaption}{\fontsize{7.5pt}{10.5pt}}{\linespread{1}\fontsize{10.5pt}{12.6pt}}{}{
    \PackageError{jrssb}{Cannot set table caption font}{Check template.cls}}
  \makeatother
  \let\JRSSBSubsectionStyle\subsecsize
  \renewcommand{\subsecsize}{\JRSSBSubsectionStyle\large}
\fi
\usepackage{bm,bbm}
\usepackage{tabularx}
\usepackage{adjustbox} 
\ifdefined\JRSSBPageAudit\else
  
\fi
\usepackage{enumitem}
\ifdefined\JRSSBPageAudit\else
  \setlist{topsep=7pt,partopsep=0pt,itemsep=0pt,parsep=0pt,labelsep=.5em}
  \setlist[enumerate]{leftmargin=*}
  \setlist[itemize]{leftmargin=*}
\fi
\setlist[enumerate,1]{label=(\alph*),ref=(\alph*)}
\setlist[enumerate,2]{label=(\roman*),ref=(\roman*)}
\RenewDocumentEnvironment{itemize}{O{}}{\begin{enumerate}[#1]}{\end{enumerate}}
\ifdefined\JRSSBPageAudit
  \theoremstyle{plain}
\else
  \theoremstyle{thmstyleone}
\fi
\newtheorem{theorem}{Theorem}
\newtheorem{proposition}{Proposition}
\newtheorem{lemma}{Lemma}
\newtheorem{corollary}{Corollary}
\ifdefined\JRSSBPageAudit
  \theoremstyle{definition}
\else
  \theoremstyle{thmstylethree}
\fi
\newtheorem{assumption}{Assumption}

\ifdefined\JRSSBPageAudit
  \theoremstyle{remark}
\else
  \theoremstyle{thmstyletwo}
\fi
\newtheorem{remark}{Remark}

\makeatletter
\long\def\AG@split#1\caption#2\AG@end{%
  \def\AG@pre{#1}\def\AG@post{#2}%
  \ifx\AG@post\AG@nocaption\let\AG@post\@empty\else\AG@strip\@empty#2\AG@end\fi}
\long\def\AG@strip#1\caption\AG@none\AG@end{%
  \expandafter\def\expandafter\AG@post\expandafter{\@gobble#1}}
\def\AG@none{}
\def\AG@nocaption{\AG@none}
\newcount\AG@intable
\newcount\AG@tabulardepth
\let\AG@table\table
\let\endAG@table\endtable
\RenewDocumentEnvironment{table}{O{tbp} +b}{%
  \AG@table[#1]%
  \AG@split#2\caption\AG@none\AG@end
  \ifx\AG@post\@empty\else\expandafter\caption\AG@post\par\fi
  \AG@intable=\@ne\AG@pre
}{\endAG@table}
\AddToHook{env/tabular/before}{%
  \global\advance\AG@tabulardepth\@ne
  \let\AG@next\relax
  \ifnum\AG@intable=\@ne\ifnum\AG@tabulardepth=\@ne
    \def\AG@next{\begin{adjustbox}{max width=\linewidth}}%
  \fi\fi
  \AG@next}
\AddToHook{env/tabular/after}{%
  \let\AG@next\relax
  \ifnum\AG@intable=\@ne\ifnum\AG@tabulardepth=\@ne
    \def\AG@next{\end{adjustbox}}%
  \fi\fi
  \AG@next
  \global\advance\AG@tabulardepth\m@ne}

\ifdefined\JRSSBPageAudit
  \newcounter{algorithm}
  \newenvironment{algorithm}[1]{%
    \refstepcounter{algorithm}\par\medskip\noindent
    \begin{minipage}{\linewidth}\small
    \hrule\vspace{5pt}\textbf{Algorithm \thealgorithm. #1}\par
    \vspace{3pt}\hrule\vspace{5pt}
  }{\vspace{4pt}\hrule\end{minipage}\par\medskip}
\else
  \let\AG@algorithm\algorithm
  \let\endAG@algorithm\endalgorithm
  \renewenvironment{algorithm}[1]{\AG@algorithm[!ht]\caption{#1}}{\endAG@algorithm}
  \newcount\AG@level
  \let\AG@section\section
  \let\AG@subsection\subsection
  \let\AG@subsubsection\subsubsection
  \let\AG@paragraph\paragraph
  \def\section{\global\AG@level=\@ne\AG@section}
  \def\subsection{\global\AG@level=\tw@\AG@subsection}
  \def\subsubsection{\global\AG@level=\thr@@\AG@subsubsection}
  \def\AG@settitle#1{\AG@settitle@#1\@nil.\@nil\@nnil}
  \def\AG@settitle@#1.\@nil#2\@nnil{%
    \if\relax\detokenize{#2}\relax\AG@dropnil#1\else\def\AG@title{#1}\fi}
  \def\AG@dropnil#1\@nil{\def\AG@title{#1}}
  \renewcommand{\paragraph}[1]{%
    \AG@settitle{#1}%
    \ifnum\AG@level=\@ne\let\AG@next\AG@subsection
    \else\ifnum\AG@level=\tw@\let\AG@next\AG@subsubsection
    \else\let\AG@next\AG@paragraph\fi\fi
    \expandafter\AG@next\expandafter{\AG@title}}
\fi
\makeatother

\newcommand{\papertitle}{Accelerated Gibbs: a
dimension-free ballistic sampler for conditionally-conjugate models}

\newenvironment{steps}{\begin{enumerate}[label=\arabic*:,leftmargin=1.9em,
  labelsep=.5em,itemsep=3pt,topsep=4pt,parsep=0pt]}{\end{enumerate}}
\newcommand{\ind}{\hspace*{1.1em}}

\newcommand{\R}{\mathbb{R}}
\newcommand{\N}{\mathbb{N}}
\newcommand{\E}{\mathbb{E}}

\newcommand{\Norm}[1]{\left\Vert #1\right\Vert}

\newcommand{\Nor}{\mathcal{N}}
\newcommand{\dd}{\mathrm{d}}   
\newcommand{\diag}{\operatorname{diag}}
\newcommand{\spec}{\operatorname{spec}}
\newcommand{\cay}{\operatorname{cay}} 

\newcommand{\transpose}{\mathsf T}

\newcommand{\bigtheta}{\Theta}
\newcommand{\bigo}{\mathcal{O}}
\DeclareMathOperator{\Repart}{Re}

\hypersetup{
  pdftitle={Accelerated Gibbs: a dimension-free ballistic sampler for conditionally-conjugate models},
  pdfauthor={Sebastiano Grazzi, Andrea Pandolfi and Giacomo Zanella},
  pdfsubject={JRSSB research article}
}

\newcommand{\paperabstract}{%
The Gibbs sampler is a popular sampling algorithm for models with tractable full-conditional distributions, i.e.\ conditionally-conjugate models. Compared to gradient-based alternatives, such as Hamiltonian Monte Carlo and its variants, the Gibbs sampler enjoys dimension-free convergence rates and is invariant with respect to coordinate rescaling, which makes it easier to tune and robust to poorly scaled coordinates. However, the Gibbs sampler can become prohibitively slow for strongly correlated targets, since its convergence time scales linearly with the condition number $\kappa$ of the target as $\kappa\to\infty$. To overcome this limitation, we propose Accelerated Gibbs, an accelerated coordinate-wise sampling algorithm for conditionally conjugate models, obtained through appropriate splittings of underdamped Langevin dynamics. We formally prove that Accelerated Gibbs achieves a ballistic (i.e.\ $\sqrt{\kappa}$) and dimension-free convergence rate for quadratic potentials. Numerical illustrations with various conditionally-conjugate Bayesian models suggest that Accelerated Gibbs can outperform both the Gibbs sampler and Hamiltonian Monte Carlo by orders of magnitude on high-dimensional and ill-conditioned targets.%
}

\begin{document}
\pagestyle{plain}
\ifdefined\JRSSBPageAudit\else
  \copyrightyear{}
  \pubyear{}
  \appnotes{}
  \firstpage{1}
\fi
\setcounter{secnumdepth}{3}

\ifdefined\JRSSBPageAudit
  \fontsize{12}{24}\selectfont
\else
  \fontsize{9.9}{13.3}\selectfont
\fi

\ifdefined\JRSSBPageAudit
  \title{\papertitle}
  \author{Sebastiano Grazzi\thanks{Department of Decision Sciences and BIDSA,
    Bocconi University, Via Roentgen 1, 20136 Milan, Italy.}%
    \textsuperscript{\normalfont\hphantom{\textasteriskcentered}\kern0.5pt,\kern1pt}\thanks{Corresponding
    author: \texttt{sebastiano.grazzi@unibocconi.it}.}
    \and Andrea Pandolfi\thanks{CREST, ENSAE, 5 Avenue Henry Le Chatelier,
    91120 Palaiseau, France.}
    \and Giacomo Zanella\footnotemark[1]}
  \date{}
  \maketitle
  \begin{abstract}
    \paperabstract
  \end{abstract}
\else
  \title[Accelerated Gibbs]{\papertitle}
  \author[1,$\ast$]{Sebastiano Grazzi}
  \author[2]{Andrea Pandolfi}
  \author[1]{Giacomo Zanella}
  \address[1]{\orgdiv{Department of Decision Sciences and BIDSA}, \orgname{Bocconi University}, \orgaddress{\street{Via Roentgen 1}, \postcode{20136}, \state{Milan}, \country{Italy}}}
  \address[2]{\orgdiv{CREST}, \orgname{ENSAE}, \orgaddress{\street{5 Avenue Henry Le Chatelier}, \postcode{91120}, \state{Palaiseau}, \country{France}}}
  \corresp[$\ast$]{Address for correspondence: Sebastiano Grazzi, Department of Decision Sciences and BIDSA, Bocconi University, Via Roentgen 1, 20136 Milan, Italy. Email: \href{mailto:sebastiano.grazzi@unibocconi.it}{sebastiano.grazzi@unibocconi.it}}
  \abstract{\paperabstract}
  \maketitle
\fi
\ifdefined\JRSSBPageAudit
  \fontsize{12}{24}\selectfont
  \captionsetup{font=jrssbaudit}
\else
  \fontsize{9.9}{17.2}\selectfont
\fi


\section{Introduction}\label{sec:intro}
The task of sampling from a given probability distribution $\pi$ 
is at the core of many scientific fields, including Bayesian statistics, computational physics and machine learning. This task is computationally challenging when $\pi$ is a high-dimensional and complex distribution for which direct simulation is not possible. A rather flexible and popular approach is given by Markov chain Monte Carlo (MCMC) methods, which simulate a Markov chain $X_0,X_1,\dots$ with invariant distribution $\pi$ so that, under suitable ergodicity conditions, the averages $\frac{1}{N}\sum_{i=1}^N f(X_i)$ converge to $\int f(x) \pi(\dd x)$ for integrable test functions $f$ as $N\to\infty$, see \citet{roberts2004general} for an overview. 

\paragraph{Accelerated methods.}
Classical MCMC methods are based on reversible Markov chains, meaning that their dynamics are indistinguishable when run forward or backward in time. 
The prototypical example is the 
\emph{overdamped Langevin diffusion} (OLD) in $\R^d$, defined by the 
stochastic differential equation (SDE)
\begin{equation}
    \label{eq:old}
    \dd X(t) = -\nabla U(X(t)) \dd t + \sqrt{2}\dd B(t),
\end{equation}
where $U(x) = -\log \pi(x)$ is the potential function and $(B(t))_{t\ge 0}$ is a $d$-dimensional standard Brownian motion.  The reversible nature of \eqref{eq:old} is mathematically convenient, since the associated Markov kernel is self-adjoint in $L^2(\pi)$ and this simplifies its analysis. However, reversible dynamics often produce diffusive trajectories that converge slowly to $\pi$. For example, for log-concave distributions $\pi$ in $\R^d$ with $1$-Lipschitz gradient (i.e.\ smoothness constant $\ell=1$) and condition number $\kappa$, the dynamics in \eqref{eq:old} converge to $\pi$ 
in $\bigo(\kappa)$ time 
as $\kappa \to \infty$ \citep{jordan1998variational, dalalyan2017theoretical}.

This motivates the use of non-reversible dynamics, which introduce \emph{ballistic motions} with persistent momentum and can, in favourable cases, accelerate convergence relative to reversible algorithms. 
For example, the \emph{underdamped Langevin diffusion} (ULD, also known as \emph{kinetic Langevin diffusion}), defined through the $2d$-dimensional SDE
\begin{equation}\label{eq:ULD}
\begin{cases}
    \dd X(t) = V(t) \dd t\,, \\ 
    \dd V(t) = -\nabla U(X(t)) \dd t - \gamma V(t) \dd t +\sqrt{2\gamma} \dd B(t)\,,
\end{cases}
\end{equation}
converges to $\pi\otimes \Nor (0,I)$ in $\bigo(\sqrt{\kappa})$ time as $\kappa\to\infty$ \citep{Cao_2023}, thus accelerating OLD by a factor $\sqrt{\kappa}$.

\paragraph{Gradient-based discretisations.}

In most cases, the continuous-time dynamics in \eqref{eq:old} and \eqref{eq:ULD} cannot be simulated exactly. The most popular and well-understood discretisation approaches use gradient-based numerical integrators \citep{dalalyan2017theoretical, dalalyan2020sampling, chada2023unbiased, monmarche2020high, gouraud2025hmc}, possibly adjusting the discretisation error by introducing a Metropolis acceptance-rejection step \citep{roberts1996exponential, neal2011mcmc, riou2022metropolis}. All these approaches, however, introduce a dependence of the resulting sampling algorithm relative to the dimension $d$, in the sense that the resulting complexity\footnote{Here complexity refers to the number of pointwise evaluations of $\log \pi$ and/or $\nabla \log \pi$ required to produce a sample whose distribution is close to $\pi$ (e.g.\ in total variation distance).} for implementable discretisations of \eqref{eq:ULD} usually scales as $\bigo(\kappa^{\alpha}d^{\beta})$, 
for $\alpha\geq 1/2$ and $\beta>0$. 
The exact values of $\alpha$ and $\beta$ depend on the specific setting considered. 
For example, even for Gaussian distributions, optimally-tuned Metropolised HMC scales as $\bigo(\kappa^{1/2}d^{1/4})$, thus paying a dimensionality price \citep{apers2024hamiltonian}.
See \cite{chewi2024log,gouraud2025hmc} for an overview of the theoretical analysis of accelerated gradient-based samplers
and \cite{oberdorster2026high} for a discussion of recent advances.

 Note the close analogy between sampling algorithms for log-concave targets and optimisation algorithms for strongly convex functions with condition number $\kappa$, where accelerated first-order methods speed up convergence from $\bigo(\kappa)$ to $\bigo(\sqrt{\kappa})$ \citep{nesterov2013introductory}.
 However, one key difference between sampling and optimisation is that for the latter both continuous-time dynamics and their first-order discretisation are unbiased and thus dimension-free \citep{wibisono2018sampling}. 

\paragraph{Coordinate-wise methods.}
Unlike gradient-based methods, which move jointly all coordinates in $\R^d$ at each iteration, coordinate-wise methods update one coordinate at a time while keeping the other coordinates fixed. The canonical example is the \emph{Gibbs sampler} (GS) which recursively updates each coordinate $x_i$ by sampling from its conditional distribution given all other coordinates $x_{-i}$, see Algorithm~\ref{alg:gibbs}.

The computational appeal of coordinate-wise methods relative to gradient-based ones arises whenever updating a single coordinate costs $\bigo(1/d)$ times the evaluation of the full gradient $\nabla U$ or of potential increments $U(y) - U(x)$, for $x,y\in\R^d$ with $x_i \ne y_i$ for all $i$. In this setting, a `sweep' of $d$ coordinate-wise updates has a computational cost comparable to that of a single iteration of a gradient-based method. This situation occurs in many models of practical interest. 
For example, for Gaussian targets with precision matrix $Q$, 
a conditional update of $x_i$ given $x_{-i}$ requires computing only a vector-vector (inner) product, such as $\sum_{j\neq i}Q_{ij}x_j$, while each gradient evaluation requires the full matrix-vector product $Q\,x$. 
Similar computational considerations apply to many hierarchical models and generalised linear models; see \citet{luu2024gibbs} for an in-depth discussion.

GS can enjoy dimension-free convergence: for example, 
in the log-concave setting, 
the number of sweeps required by GS to converge is of order $\bigo(\kappa)$ as both $d$ and $\kappa$ go to $\infty$ \citep{ascolani2024entropy}. 
Thus, GS has better dependence with respect to $d$ relative to gradient-based accelerated samplers, but worse dependence with respect to $\kappa$,
so that neither uniformly dominates the other.

\paragraph{Objective and contributions.}
This motivates our work, which aims to combine 
the advantages of non-reversible kinetic dynamics with those of coordinate-wise methods. In particular, we seek a sampler with ballistic and dimension-free convergence times of $\bigo(\sqrt{\kappa})$, as both $d$ and $\kappa$ increase.
We achieve this through Accelerated Gibbs (AG), a coordinate-wise method that applies to any conditionally-conjugate model and requires only minimal modifications to the standard Gibbs sampler (see Section~\ref{sec:method}). Section~\ref{sec:derivation} derives AG as a coordinate-wise discretisation of ULD and discusses its theoretical properties. In Section~\ref{sec:main_theorem}, we prove dimension-free  and ballistic convergence rates for AG with quadratic potentials (Theorem~\ref{thm:main}). 
This acceleration relies on specific design choices of the algorithm such as the scan order. To clarify this point, Section~\ref{sec:alternatives} presents negative results showing lack of acceleration for alternative and related approaches. 
In each section, we outline the intuition behind the technical proofs and defer their complete derivation to the appendix.
In Section~\ref{sec:applications}, we compare numerically the performance of AG with the standard Gibbs sampler and the No-U-Turn sampler (NUTS) on several models with real and synthetic data. These results indicate that AG can overcome some of the computational limitations of both GS and NUTS associated with high-dimensional and ill-conditioned targets.

\subsection{On Gibbs sampler acceleration}\label{sec:lit_review}
Given the popularity and widespread use of GS, the question whether it can be accelerated has 
been the subject of extensive research. 
While an exhaustive literature review on this is beyond the scope of this section, 
here we list the main approaches and their connections with our proposed approach.

\paragraph{Antithetic sampling and overrelaxation.} 
The high-level idea of overrelaxation is to design a $\pi$-invariant transition kernel for each coordinate such that, conditionally on the other coordinates, the new values are negatively correlated with the previous ones. This idea was introduced by \citet{adler1981over} for Gaussian conditional updates and later extended to conjugate models by \citet{neal1995suppressingrandomwalksmarkov} to improve the convergence of GS. The motivation for introducing overrelaxation is similar to that of non-reversible dynamics, that is to suppress the diffusive behaviour of traditional samplers and create persistent momenta so that the sampler converges faster to the stationary distribution. 
For instance, for a 2-dimensional Gaussian target with positive correlation, AG behaves similarly to overrelaxed GS (see Figure~\ref{fig:illustration_2d} below, left panel). However, unlike overrelaxed GS, the ballistic properties of AG are provably retained in higher dimensions and for arbitrary correlation structures (see Theorem \ref{thm:main}).

\paragraph{Momentum-based acceleration methods.}
The approach used in this article, i.e.\ to combine kinetic Langevin dynamics with coordinate-wise methods, 
is not new. It has been previously considered, for example, in \citet{nishimura2020discontinuous}, which designed a coordinate-wise HMC with Laplace momentum for sampling from discontinuous targets, and in 
\citet{ding2021random2} which developed a coordinate-wise unadjusted discretisation of the underdamped Langevin diffusion. While these algorithms are related to ours and may be of practical interest, their $\bigo(\sqrt{\kappa})$ acceleration was proven neither theoretically nor numerically, and we expect them to fail to exhibit dimension-free and ballistic rates, either for the use of unadjusted discretisations or for the choice of splitting scheme.
See Sections~\ref{sec:derivation} and \ref{sec:alternatives} for more discussion of alternative approaches and their limitations.

\paragraph{Acceleration methods specific to Gaussian distributions.}
In the Gaussian context, sampling is closely related to solving linear systems or computing square roots of the covariance or precision matrix. 
In this context, a square root speed-up can be obtained using 
accelerated linear solvers, such as conjugate gradient \citep{nishimura2023prior,pandolfi2026conjugate}, or matrix polynomial techniques
\citep[][Supp.~B]{fox2018accelerated, chewi2024query}. 
However, these methods are intrinsically restricted to Gaussian distributions and it is not clear how to generalise them to broader classes (e.g.\ generic conditionally-conjugate models).

\paragraph{Preconditioning and reparametrisation methods for Gibbs.}
A different line of work seeks to speed up the convergence of GS by considering alternative parametrisations, marginalisations or collapsing techniques \citep{papaspiliopoulos2007general,papaspiliopoulos2020scalable,papaspiliopoulos2023scalable,zanella2021multilevel,chin2026spectral}. These can be seen as various forms of preconditioning, where one maps the original target into a better-conditioned one (by means of transformations/reparametrisations/marginalisations) in order to reduce the resulting value of $\kappa$. 
These methods are thus complementary to ours, and can be combined with AG if needed. 
Also, effective reparameterisations can be highly model- and data-specific, require detailed understanding of the target's dependence structure and can be hard to find for complex problems.
By contrast, AG can be applied in a black-box fashion to arbitrary conditionally-conjugate models.

\section{The Accelerated Gibbs algorithm}\label{sec:method}
We start by presenting the proposed Accelerated Gibbs (AG) algorithm, in comparison with standard GS, postponing to Section \ref{sec:derivation} its derivation and interpretation as a coordinate-wise splitting of ULD, as well as related discussion, intuition and justification.

\paragraph{Conditionally-conjugate models.}
In this paper, we focus on \emph{conditionally-conjugate} models, i.e.\ models with tractable full-conditional distributions.
Specifically, we assume that $\pi\propto\exp(-U)$ is a target PDF on $\R^d$ for which we can evaluate the conditional CDFs $F_{i,x_{-i}}$ and their (generalised) inverses $F^{-1}_{i,x_{-i}}$.
For each $i\in[d]$ and $x\in\R^d$, $F_{i,x_{-i}}$ is defined as
\[
  F_{i,x_{-i}}(x_i):=P_{X\sim\pi}(X_i\le x_i\mid X_{-i}=x_{-i})
 =\frac{\int_{-\infty}^{x_i}\exp(-U(x_{-i},y_i))\,\dd y_i}{\int_{-\infty}^\infty\exp(-U(x_{-i},y_i))\,\dd y_i} 
  ,
\]
where $U(x_{-i},y_i)$ denotes $U$ evaluated at $(x_1,\dots,x_{i-1},y_i,x_{i+1},\dots,x_d)\in\R^d$. 
This class encompasses many commonly used models, such as Bayesian hierarchical models with conditionally-conjugate priors.
It arguably covers the majority of cases where GS is commonly used, even if in principle one could implement exact GS also for non conditionally-conjugate models, 
e.g.\ by using adaptive rejection sampling (which is applicable to any log-concave distribution, see \citet{gilks1992adaptive, chewi2022query} for details) to draw samples from the full conditional distributions instead of the inverse-CDF used below.

\paragraph{Gibbs sampler and the proposed accelerated version.}
The GS kernel and its accelerated version are described in Algorithms~\ref{alg:gibbs} and~\ref{alg:AG}.
For GS, the algorithm visits coordinates sequentially, scanning $i$ through $[d]:=(1,\dots,d)$, and sampling $x_i$ from its conditional distribution given $x_{-i}$ using the inverse-CDF method.
Here we present GS in its so-called deterministic-scan (or one-way scan) version since this is arguably the most commonly used GS variant. Other variants (e.g.\ random-scan) are also available and often considered.
\begin{algorithm}{Gibbs Sampler  (GS) kernel \label{alg:gibbs}}
\textbf{Required:} inverse conditional CDF 
$F^{-1}_{i, x_{-i}}$\\
\textbf{Input:} current position $x\in\R^d$
\begin{steps}
\item \textbf{For} $i=1,\ldots,d-1,d$: \hfill \emph{(one-way scan)}
\item \ind Sample $u_i\sim \text{Unif}([0,1])$ and set $x_i\gets F^{-1}_{i, x_{-i}}(u_i)$
\item \textbf{End for}
\end{steps}
\textbf{Output:} updated position $x\in\R^d$
\end{algorithm}
For AG, the algorithm augments the state $x \in \R^d$ with a velocity component $v \in \R^d$ and visits paired position-velocity coordinates $\{(x_i,v_i)\}_{i=1,\dots,d}$ in a forward-backward fashion, scanning $i$ through $(1,2,\dots,d-1,d,d,d-1,\dots,1)$.
For each $i$, it performs three steps: 
(i) 
maps $x_i$ to a standardised coordinate $y_i$ 
by the composition $\Phi^{-1} \circ F_{i, x_{-i}}$, where $\Phi(z):=\frac{1}{\sqrt{2\pi}}\int_{-\infty}^z e^{-s^2/2}\,\dd s$ denotes the standard Gaussian CDF; 
(ii) 
runs ULD on the standardised coordinates $(y_i,v_i)$ with $\Nor(0,1)\otimes\Nor(0,1)$ invariant distribution for $h/2$ time;
(iii) maps the new value of $y_i$ back to the original space through $F_{i, x_{-i}}^{-1} \circ \Phi $, obtaining the new value of $x_i$.
See Algorithm~\ref{alg:AG} for pseudo-code.
\begin{algorithm}{Accelerated Gibbs (AG) kernel}
\label{alg:AG}
\textbf{Required:} step size $h>0$; friction $0<\gamma<2$; conditional CDF $F_{i,x_{-i}}$ and its inverse $F^{-1}_{i,x_{-i}}$\\
\textbf{Input:} current position and velocity $(x,v) \in \R^{2d}$
\begin{steps}
\item \textbf{For} $i=1,\ldots,d-1,d,d,d-1,\dots,1$: \hfill \emph{(forward-backward scan)}
\item \ind Set $y_i\gets\Phi^{-1}(F_{i,x_{-i}}(x_i))$
\item \ind Sample $(y_i,v_i)^\transpose\sim\Nor(E_{h/2}(y_i,v_i)^\transpose,I_2-E_{h/2}E_{h/2}^\transpose)$, with $E_{h/2}$ as in \eqref{eq:matrices_uld}
\item \ind Set $x_i\gets F^{-1}_{i,x_{-i}}(\Phi(y_i))$
\item \textbf{End for}
\end{steps}
\textbf{Output:} updated position and velocity $(x,v)\in\R^{2d}$
\end{algorithm}

The two algorithms operate, respectively, on $\R^d$ and $\R^d\times\R^d$ and leave the distributions $\pi$ and $\pi \otimes \Nor (0,I)$ invariant 
(Proposition~\ref{prop:AG_invariance}).
Both require only pointwise evaluations of $F_{i, x_{-i}}$ and/or $F_{i, x_{-i}}^{-1}$, thus being straightforward to implement for conditionally-conjugate models. 
They differ, however, in their sensitivity to the scan order, since the forward-backward (symmetric) order is crucial for AG performance, while the choice of scan order is arguably less critical for GS (see Remark \ref{rmk:scan_GS} for more details).
Moreover, unlike GS, the AG algorithm has two tuning parameters: a step size $h>0$ and a friction parameter $\gamma\in(0,2)$, which enter the algorithm through the matrix $E_{h/2}$ defined as
\begin{equation}\label{eq:matrices_uld}
E_{h/2}:= \exp\left[\frac{h}{2}\begin{pmatrix}
0 & 1\\
-1 &- \gamma
\end{pmatrix}\right] = e^{-\gamma h/4}
\begin{pmatrix}
\cos(\omega \frac{h}{2})+\dfrac{\gamma}{2\omega}\sin(\omega \frac{h}{2})
&
\dfrac{1}{\omega}\sin(\omega \frac{h}{2})
\\
-\dfrac{1}{\omega}\sin(\omega \frac{h}{2})
&
\cos(\omega \frac{h}{2})-\dfrac{\gamma}{2\omega}\sin(\omega \frac{h}{2})
\end{pmatrix},
\end{equation}
where $\omega=\sqrt{1-\gamma^2/4}$.
Our numerical results, together with the invariance of AG under coordinate-wise transformations (Proposition~\ref{prop:invariance_AGS_reparametrization}), suggest that AG can achieve good performance with the default values 
\begin{align}
    \label{eq:rule_thumb}
    h &= \pi\approx 3.14\ ,  &\gamma = 2 \ \hat{\kappa}^{-1/2}\ ,
\end{align}
where \(\hat \kappa \) is a rough estimate or guess of the target's condition number, see Section~\ref{sec:tuning} for more details on the role and sensitivity of these two parameters.

\begin{figure}[h!]
  \centering
  \includegraphics[width=0.9\textwidth]{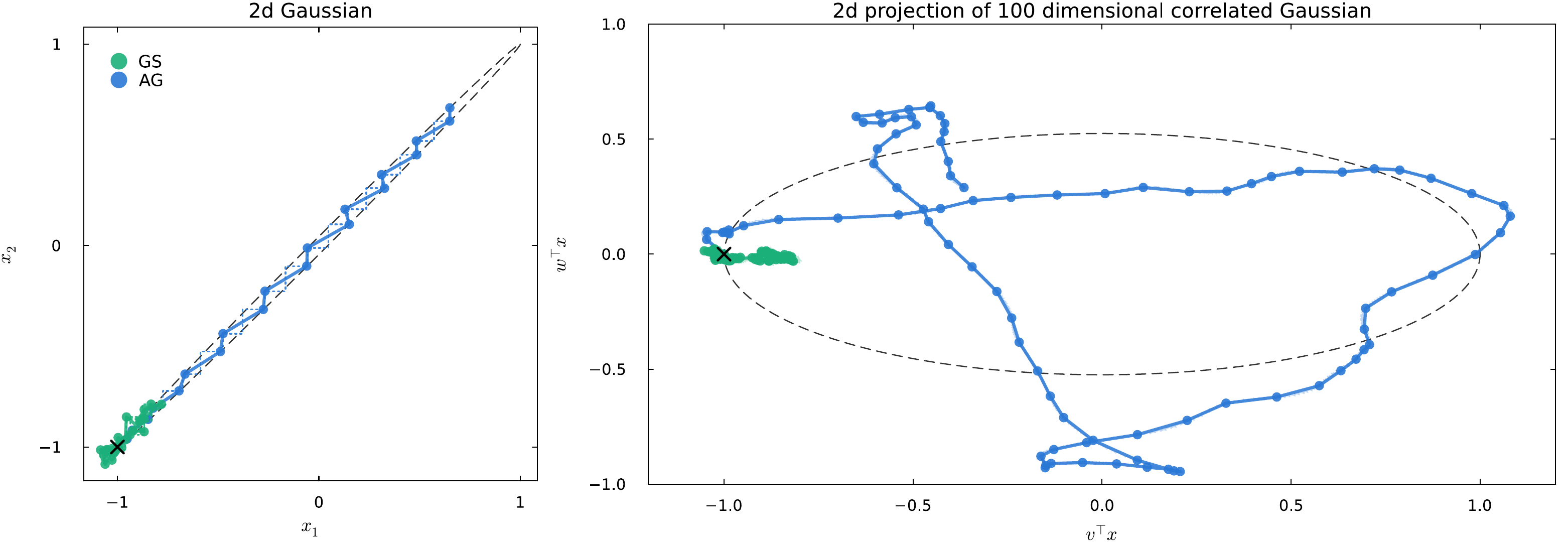}
  \caption{GS and AG traces. Left: bivariate Gaussian with unit variances and correlation $0.999$; Right: target $\Nor(0,Q^{-1})$ with $Q=R\Lambda^{(b)}R^{\transpose}$ of Section~\ref{sec:numerics_quadratic_potential}, $d=100$, $\eta=10^5$, projected on the plane of two linear functions of the state whose autocorrelation under GS decays slowly. Dashed lines for the one-standard-deviation contour of the targets.}
  \label{fig:illustration_2d}
\end{figure}

Figure~\ref{fig:illustration_2d} provides a visual illustration of the behaviour of GS and AG in two examples. 
In the left panel we set $\pi$ to be a bivariate Gaussian with correlation $0.999$. Here GS exhibits diffusive behaviour on the elongated direction, whereas AG keeps the momentum and traverses the space faster. 
In the right panel we set $\pi$ to be a $100$-dimensional Gaussian with $(d-1)$ long directions and one small direction (case~(b) in Section~\ref{sec:numerics_quadratic_potential}, with condition number $\eta = 10^5$) and illustrate dynamics on a two-dimensional projection. Here AG follows a ballistic trajectory that is close to Hamiltonian dynamics, while GS remains close to its starting point.

\section{Coordinate-wise splittings of kinetic Langevin and Accelerated Gibbs}\label{sec:derivation}
We now describe the derivation and interpretation of AG.
Our perspective is to think of 
AG as a \emph{coordinate-wise splitting} of (a scale-invariant
version of) the ULD dynamics in \eqref{eq:ULD}.
In this section, we first quickly review classical discretisations and splittings of ULD, then move into coordinate-wise splittings, highlighting the importance of the scan order chosen in Algorithm~\ref{alg:AG}, and finally introduce the standard Gaussian mapping and the overall AG methodology.

\subsection{Coordinate-wise splittings of kinetic Langevin}\label{sec:splitting_uld}

\paragraph{Classical discretisations of ULD.}
The generator of the ULD in \eqref{eq:ULD} can be written as 
\begin{equation}\label{eq:uld-generator}
\mathcal{L}= \mathcal{L}_A+\mathcal{L}_B+\mathcal{L}_O,\quad
\mathcal{L}_A f
 =\langle  v,\nabla_{x}f\rangle
 \,,\;
 \mathcal{L}_B f=
 -\langle \nabla U,\nabla_{v}f\rangle
  \,,\;
 \mathcal{L}_O f=
-
  \gamma (\langle v,\nabla_{v}f\rangle
  -
  \Delta_{v}f)\,,
\end{equation}
for smooth functions $f:\R^d\times\R^d\to\R$.
When considered individually, the three generators 
$\mathcal{L}_A$, $\mathcal{L}_B$ and $\mathcal{L}_O$
can be integrated exactly, leading to Markov kernels\footnote{Here and throughout, a Markov kernel $P$ on $\R^p$ acts on functions $f \colon \R^p \to \R$ as
$(P f)(z) = \int f(z') P(z, \dd z')$.} $
e^{t\mathcal{L}_A}$, $
e^{t\mathcal{L}_B}$ 
and
$
e^{t\mathcal{L}_O}$ that
can be composed in various ways to approximate the original ULD kernel $P^{\mathrm{ULD}}_t :=e^{t\mathcal{L}}$  \citep{leimkuhler2015molecular}.
Popular examples are Strang splittings, such as the OBABO discretisation $
e^{h\mathcal{L}}\approx
e^{h/2\mathcal{L}_O}
e^{h/2\mathcal{L}_B}
e^{h\mathcal{L}_A}
e^{h/2\mathcal{L}_B}
e^{h/2\mathcal{L}_O}$,
which becomes the popular leapfrog discretisation  of HMC \citep{neal2011mcmc} when $\gamma = 0$; see \citet{blanes2024splitting} for an overview of splitting methods.
Unlike the simpler Euler-Maruyama discretisation, Strang splittings remain stable for larger values of the step size $h>0$, which is key to preserve ballistic acceleration of ULD (at least for Gaussians, see \citet[][Corollary 4.3]{bou2026provable} and discussion therein). On the other hand, the kernels  
$e^{t\mathcal{L}_A}$ and 
$e^{t\mathcal{L}_B}$ are not individually $(\pi \otimes \Nor(0, I_d))$-invariant and, as a result, discretisations based on the A-B-O decomposition introduce bias in the invariant distribution (or otherwise require a Metropolis-Hastings correction). As mentioned in Section~\ref{sec:intro}, this results in dimensionality dependence in the computational complexity of the resulting MCMC schemes.

\paragraph{Coordinate-wise splittings.}
Unlike \eqref{eq:uld-generator}, we decompose 
the ULD generator as
\begin{equation}\label{eq:coordinate-uld-generator}
\mathcal{L} = \sum_{i=1}^d \mathcal{L}_i,\quad 
\mathcal{L}_i f(x,v)
 =v_i\partial_{x_i}f(x,v)
  -\bigl(\partial_i U (x) + \gamma v_i\bigr)\partial_{v_i}f(x,v)
  +\gamma\partial^2_{v_i}f(x,v)\,.
\end{equation}
Each $\mathcal{L}_i$ is a generator that evolves only the $i$th coordinate $(X_i, V_i)$ according to the SDE
\begin{equation}\label{eq:sliced-uld-sde}
\begin{cases}
     \dd X_i(t) = V_i(t)\,\dd t,\\
    \dd V_i(t) = -\partial_i U (X(t))\,\dd t - \gamma \, V_i(t)\,\dd t + \sqrt{2\gamma} \,\dd B_i(t),
\end{cases}
\end{equation}
while keeping $(X_{-i}, V_{-i})$ fixed. 
By construction, the associated Markov kernel $P_i(h) := e^{h \mathcal{L}_i}$ is $(\pi \otimes \Nor(0, I_d))$-invariant for any $h>0$.
By composing the kernels $(P_i(h))_{i \in [d]}$, one can obtain different \emph{coordinate-wise splittings} of ULD, such as
\begin{align}
 P^{\mathrm{D}}(h)
 &=P_1(h)P_{2}(h)\cdots P_{d-1}(h)P_d(h)\,,
 \qquad P^{\mathrm{R}}(h) =\Big(d^{-1}\sum_{i=1}^dP_i(h)\Big)^d\,,
       \label{eq:det__rand_scan}
\\
 P^{\mathrm{S}}(h)
 &=P_1(h/2)P_2(h/2)\cdots P_{d-1}(h/2)P_d(h)
   P_{d-1}(h/2)\cdots P_2(h/2)P_1(h/2),\label{eq:sweepdef}
\end{align}
where the superscripts refer to, respectively, deterministic (D), random (R) and symmetric (S) scan protocols. 
In the terminology of splitting methods, $P^{\mathrm{D}}(h)$ and $P^{\mathrm{S}}(h)$ correspond to Lie-Trotter and Strang splittings, respectively. 
As above, $h>0$ plays the role of a step size parameter, i.e.\ $P^{\mathrm{D}}(h)$, $P^{\mathrm{R}}(h)$ and $P^{\mathrm{S}}(h)$ all approximate $e^{h \mathcal{L}}$ for small values of $h$ (see Proposition \ref{prop:local_error} below).

\paragraph{Accuracy of discretisation and persistence of momentum.}
Similarly to other contexts, different splitting rules lead to different degrees of accuracy in approximating $e^{h \mathcal{L}}$. 
In particular, 
the Strang splitting $P^{\mathrm{S}}(h)$ enjoys higher accuracy
for small values of $h$ 
relative to the two competitors in \eqref{eq:det__rand_scan}, i.e.\ its local weak error is $\bigo(h^3)$ instead of $\bigo(h^2)$, as recalled in the proposition below. 
\begin{proposition}[small step size expansion] \label{prop:local_error} 
For every fixed $f \in C^{\infty}_c(\R^{2d})$  (infinitely differentiable and compactly supported functions), 
as $h \to 0$, $P^{\mathrm{S}}(h)f -   e^{h {\mathcal{L}}} f  = \bigo(h^3)$,
      $P^{\mathrm{R}}(h)f -   e^{h {\mathcal{L}}} f  = \bigo(h^2)$ and 
      $P^{\mathrm{D}}(h)f -   e^{h {\mathcal{L}}} f  = \bigo(h^2)$, in the norm $\|g\|_\infty = \sup_{z \in \R^{2d}} |g(z)|$.
\end{proposition}
Proposition~\ref{prop:local_error} is a standard result for splitting schemes, based on the Baker-Campbell-Hausdorff expansion for semigroups with generators $\mathcal{G}_1,\dots,\mathcal{G}_p$,
\[
        \prod_{i=1}^p e^{h\mathcal{G}_i} - e^{h\sum_{i=1}^p \mathcal{G}_i} = \frac{h^2}{2}\sum_{1 \le i < j \le p}[\mathcal{G}_i, \mathcal{G}_j] + \bigo(h^3),
\]
where $[\mathcal{G}_i, \mathcal{G}_j] = \mathcal{G}_i\mathcal{G}_j - \mathcal{G}_j\mathcal{G}_i$ is the commutator. 
In contrast to $P^{\mathrm{R}}$ and $P^{\mathrm{D}}$, when considering $P^{\mathrm{S}}$ all the terms of order $h^2$ cancel because of the symmetric scan order, see the proof in the appendix for details. 
It turns out that 
higher discretisation accuracy 
is critical
to preserve 
the ballistic acceleration of ULD as opposed to losing it. 
Indeed, below we show that $P^{\mathrm{S}}(h)$ achieves ballistic acceleration for arbitrary quadratic potentials (Section \ref{sec:main_theorem}) while  
$P^{\mathrm{R}}(h)$ never does and $P^{\mathrm{D}}(h)$ does not for some targets (Section \ref{sec:alternatives}). 
Note that, unlike for A-B-O splittings, all three kernels remain stable for any $h>0$ since they always have the correct invariant distribution. Thus, if $h$ is too large, rather than becoming unstable (with diverging dynamics) or having a large bias in their invariant distribution, the way in which these kernels may `fail' is by losing the ballistic rate of ULD (i.e.\ becoming diffusive).

\begin{remark}[Non-reversibility of $P^{\mathrm{S}}$]\label{rem:pal_scan}
Symmetric (or forward-backward) 
scans have been considered in various places in the GS literature \citep{liu1995covariance, roberts1997updating}, but usually for different reasons, e.g.\ making deterministic-scan kernels reversible and easier to analyse. 
Here symmetric scans are instead motivated by achieving a higher-order approximation of ULD and preserving acceleration. 
Indeed, despite using a symmetric scan, the kernel $P^{\mathrm{S}}(h)$ is not reversible since
$(P^{\mathrm{S}}(h))^*
 =P^*_1(h/2)\cdots P^*_{d-1}(h/2)P^*_d(h)
   P^*_{d-1}(h/2)\cdots P^*_1(h/2)$, where $P^*$ denotes the $(\pi\otimes \Nor(0,I_d))$-adjoint of $P$, but $P^*_i(h/2)\neq P_i(h/2)$ due to non-reversibility of \eqref{eq:sliced-uld-sde}.
\end{remark}

\begin{remark}[Role of splittings in the underdamped-vs-overdamped case]
\label{rmk:scan_GS} 
In the gradient-based discretisation context, 
Strang splittings play a more important role when discretising ULD as opposed to OLD, where the difference between higher-order splittings and simpler discretisation schemes such as Euler-Maruyama is less pronounced. 
An analogous distinction holds in the coordinate-wise setting.
For instance,  vanilla random-scan GS converges in $\bigo(\kappa)$ full scans (see e.g.\ results in \citealp{ascolani2024entropy}), which is the optimal rate for reversible (non-accelerated) GS kernels. 
By contrast, Section~\ref{sec:alternatives} shows that 
symmetric scan orders are essential to achieve the accelerated rate.
We refer to \cite{liu1995covariance, roberts1997updating,he2016scan} and references therein for more discussion on the impact of scan protocol in the classical GS context.
\end{remark}
\begin{remark}[Comparison with accelerated coordinate descent]
Setting $\gamma=0$ for simplicity, one may alternatively decompose the generator $\mathcal L$ as
\begin{equation*}
\mathcal L = \sum_{i=1}^d \mathcal A_i,
\qquad
\mathcal A_i f(x,v)
=
\frac{1}{d} v \cdot \nabla_x f(x,v)
-
\partial_i U(x)\partial_{v_i} f(x,v).
\end{equation*}
This splitting mimics the accelerated
coordinate descent algorithm, see \citet{nesterov2012efficiency} and 
\citet[Section~3.4, Algorithm 4]{wright2015coordinate}, whereby a single partial derivative is evaluated
while all position coordinates evolve through momentum. Although such a decomposition leads to provable acceleration in optimisation \citep{nesterov2012efficiency,wright2015coordinate}, from a sampling perspective, 
it has a major flaw: unlike \eqref{eq:coordinate-uld-generator}, each generator $\mathcal{A}_i$ is not $(\pi\otimes \Nor(0,I_d))$-invariant.
\end{remark}

\subsection{AG for conditionally-conjugate models}\label{sec:AG_derivation_general_case}

The dynamics of $P^{\mathrm{S}}(h)$ depend on the way each coordinate is scaled and parametrised, thus losing the robustness of GS that arises from invariance under coordinate-wise reparameterisations (see Proposition \ref{prop:Gibbs_invariance_reparametrization} below). 
Moreover, despite being low-dimensional, the coordinate dynamics in \eqref{eq:sliced-uld-sde} can be hard to simulate exactly, even for conditionally-conjugate models, making $P^{\mathrm{S}}(h)$ potentially hard to implement. 
In our proposed AG methodology (Algorithm~\ref{alg:AG}), we overcome both issues using the availability of $ F_{i, x_{-i}}$ and $ F_{i, x_{-i}}^{-1}$ to standardise conditional CDFs, as discussed below.

\paragraph{Scale-invariant ULD.}
In order to enforce invariance under coordinate-wise transformations, we consider a more robust version of ULD, defined through the following $(\pi\otimes \Nor(0,I_d))$-invariant SDE:
\begin{equation}\label{eq:SDE_ULD_transformed_general}
    \begin{cases}
         \dd X(t)=s(X(t)) V(t)\,\dd t,\\
         \dd V(t)=-y(X(t))\,\dd t-\gamma V(t)\,\dd t + \sqrt{2\gamma}\,\dd B(t),
     \end{cases}
\end{equation}
where $y(x) = (y_1(x),\dots,y_d(x))$ with
$y_i(x) := \Phi^{-1}\!\left(F_{i,x_{-i}}(x_i)\right)$ and 
$s(x) = (s_1(x),\dots,s_d(x))$  with
\begin{equation*}
 s_i(x) := \frac{1}{\partial_{x_i}y_i(x)}
 =\frac{\varphi(y_i(x))}{f_{i,x_{-i}} (x_i)},
\end{equation*}
where $\varphi$ is the standard Gaussian density and  $f_{i,x_{-i}} =(F_{i,x_{-i}})'$ is the conditional PDF of $\pi$.

We can then define the AG Markov kernel as the coordinate-wise Strang splitting of \eqref{eq:SDE_ULD_transformed_general}. Namely, we decompose the generator $\bar{\mathcal{L}}$ of \eqref{eq:SDE_ULD_transformed_general} across coordinates $\{(x_i,v_i)\}_{i=1,\dots,d}$ as
\begin{equation}\label{eq:coordinate-uld-generator-general}
\bar{\mathcal{L}} := \sum_{i=1}^d\bar{\mathcal{L}}_i
\,,\quad \bar{\mathcal{L}}_i f(x,v)
 =s_i(x)v_i\partial_{x_i}f(x,v)
  -\bigl(y_i(x)+\gamma v_i\bigr)\partial_{v_i}f(x,v)
  +\gamma\partial^2_{v_i}f(x,v)\,,
\end{equation}
and define 
\begin{align}\label{eq:P_AG_def}
    P^{\mathrm{AG}}(h)
&=
\bar{P}_1(h/2)
\cdots 
\bar{P}_{d-1}(h/2)
\bar{P}_d(h)
\bar{P}_{d-1}(h/2)\cdots 
\bar{P}_1(h/2)
\,,
\end{align}
where $\bar{P}_i(t):=e^{t\bar{\mathcal{L}}_i}$ 
is a $(\pi\otimes \Nor(0,I_d))$-invariant Markov kernel that evolves each coordinate $(x_i,v_i)$ 
while keeping the others fixed.
By construction, $P^{\mathrm{AG}}(h)$ approximates the dynamics in \eqref{eq:SDE_ULD_transformed_general} with $\bigo(h^3)$  local weak error, as shown by the following proposition whose proof follows from the proof of Proposition~\ref{prop:local_error}.
\begin{proposition}\label{prop:local_error_general_case} For every $f \in C^{\infty}_c(\R^{2d})$, as $h \to 0$,
$     P^{\mathrm{AG}}(h)f -  e^{h \bar{\mathcal{L}}} f = \bigo(h^3) 
$.\end{proposition}

\paragraph{Push-forward interpretation and implementation.}
The Markov kernels $\bar{P}_i$ admit a direct constructive representation, namely mapping the conditional distribution of $x_i$ to a standard Gaussian using $\Phi^{-1}\circ F_{i, x_{-i}}$, running classical ULD in the standardised space, and mapping back to the original space with $F_{i, x_{-i}}^{-1}\circ\Phi$.
Specifically, for fixed $h>0$, denoting $\bar{P}_i(h/2)$ as
$\bar{P}_i$ for notational brevity, we have
\begin{align}\label{eq:push_representation_before}
\bar{P}_i((x,v), (\dd x', \dd v') ) 
&= \delta_{(x_{-i},v_{-i})}
(\dd x'_{-i},\dd v'_{-i})
\bar{P}_{i}^{x_{-i}}((x_i, v_i), (\dd x_i',\dd v_i')),\\
\label{eq:push_representation}
\bar{P}_{i}^{x_{-i}}
&:=(F^{-1}_{i, x_{-i}}\circ\Phi)_\#K,
\end{align}
where 
$
K(z, \cdot) = \Nor(E_{h/2} z, I_2 - E_{h/2} E_{h/2}^\transpose)
$,
with $E_{h/2}$ as in \eqref{eq:matrices_uld}, is the kernel on $\R^2$ that integrates for $h/2$ time the SDE
\begin{align*}
\dd Z(t)
&=FZ(t)\,\dd t+\begin{pmatrix}0\\\sqrt{2\gamma}\end{pmatrix}\dd B(t),
&F=\begin{pmatrix}
0
&
1
\\
-1
&
-\gamma
\end{pmatrix}\,,
\end{align*}
i.e.\ ULD with $d = 1$ and invariant measure $\Nor(0,1)\otimes\Nor(0,1)$.\footnote{The equivalence between $\bar{P}_i(t):=e^{t\bar{\mathcal{L}}_i}$ and $\bar{P}_i(t)$ defined as in 
\eqref{eq:push_representation_before}-\eqref{eq:push_representation} follows by applying the change of variables $(x,v)\mapsto ((x_1,\dots,x_{i-1},y_i(x),x_{i+1},\dots,x_d),v)$ to the SDE with generator $\bar{\mathcal{L}}_i$, and using It\^o's formula to verify that this leads to the SDE with generator $v_i\partial_{y_i}f(y,v)
  -\bigl(y_i+\gamma v_i\bigr)\partial_{v_i}f(y,v)
  +\gamma\partial^2_{v_i}f(y,v)
$.}
Throughout, $(\phi_\#\mu)(A)=\mu(\phi^{-1}(A))$
and
$(\phi_\# P)(z,A)=P(\phi^{-1}(z),\phi^{-1}(A))$ denote the pushforward of a measure $\mu$ and a Markov kernel $P$ under a map $\phi$, respectively. When $P$ is defined on position-velocity pairs $(x,v)$ and $\phi$ acts only on $x$, we identify $\phi$ with the map $(x,v)\mapsto(\phi(x),v)$.
The representation in \eqref{eq:push_representation}, combined with \eqref{eq:P_AG_def}, leads to Algorithm~\ref{alg:AG}, which provides a straightforward and black-box way to sample from  $P^{\mathrm{AG}}(h)$ for conditionally-conjugate models. 

\begin{remark}[Convergence to GS as $h\to\infty$]
Note the analogy with the GS coordinate update (Algorithm~\ref{alg:gibbs}), which can be seen as mapping each coordinate $x_i$ to a uniform random variable on $[0,1]$ through $F_{i, x_{-i}}$, fully refreshing the uniform with a new independent realisation, and mapping it back through $F^{-1}_{i, x_{-i}}$.
Indeed, for fixed $\gamma>0$ and $h\to\infty$, the kernel $K$ converges to a full refresh of $(y_i,v_i)$ and $P^{\mathrm{AG}}(h)$ converges to the forward-backward version of GS.
\end{remark}

The correctness of AG can also be shown directly from the representation in \eqref{eq:push_representation_before}-\eqref{eq:push_representation}, as done in the following proposition.
\begin{proposition}\label{prop:AG_invariance}
    The kernel $P^{\mathrm{AG}}$ is $(\pi \otimes \Nor (0,I_d))$-invariant for all $h$ and $\gamma$.
\end{proposition}

\paragraph{Invariance under coordinate-wise transformations.}
As mentioned above, GS is invariant under coordinate-wise transformations, as formalised in the following proposition.
\begin{proposition}[Scale-invariance of GS]\label{prop:Gibbs_invariance_reparametrization}
Let $P^{\mathrm{GS},\pi}$ denote the GS transition kernel (Algorithm~\ref{alg:gibbs}) with target \(\pi\), where we make the dependence on the target explicit. 
For each $i\in[d]$, let $\phi_i:\R\to\R$ be a bijection and $\phi:\R^d\to\R^d$ be defined as 
$
\phi(x)=(\phi_1(x_1),\ldots,\phi_d(x_d))$.
Then 
$
P^{\mathrm{GS},\pi}
=
(\phi^{-1})_{\#}
P^{\mathrm{GS},\phi_{\#}\pi}
$.
\end{proposition}
In algorithmic terms, Proposition \ref{prop:Gibbs_invariance_reparametrization} states that, for any  coordinate-wise transformation $\phi$, running GS with target $\pi$ or with target $\phi_{\#}\pi $ is fully equivalent (i.e.\ the two lead to the same algorithm up to the change of variables $\phi$).
In other words, the dynamics of GS depend on $\pi$ only through its \emph{copula}.
Such invariance is a desirable property, since it makes the algorithm robust to poor scaling or poor parametrisation of individual coordinates.
For example, when analysing the convergence of GS, it allows us to replace the condition number $\kappa(\pi)$ of $\pi$ with $
\inf_{\phi}\kappa(\phi_{\#}\pi)\leq \kappa(\pi)$, 
where the infimum is over coordinate-wise reparameterisations (see \citealp[Remark~3.3]{ascolani2024entropy} for related discussion). The latter can be much smaller than $\kappa(\pi)$ if $\pi$ features coordinates with very different scales.

AG is also scale-invariant, with the additional assumption of monotonicity of the maps, as shown in the following proposition.
\begin{proposition}[Scale-invariance of AG]\label{prop:invariance_AGS_reparametrization}
Let $P^{\mathrm{AG},\pi}$ denote the AG transition kernel (Algorithm~\ref{alg:AG}) with target \(\pi\), where we highlight the dependence on the target. 
For each $i\in[d]$, let $\phi_i:\R\to\R$ be a strictly increasing bijection 
and $\phi:\R^d\to\R^d$ be defined as
$
\phi(x)=(\phi_1(x_1),\ldots,\phi_d(x_d))$.
Then 
$
P^{\mathrm{AG},\pi}
=
(\phi^{-1})_{\#}
P^{\mathrm{AG},\phi_{\#}\pi}$.
\end{proposition}

\begin{remark}[Comparison of $P^{\mathrm{AG}}(h)$  and $P^{\mathrm{S}}(h)$ in the Gaussian case]\label{rem:gaussian-jacobi}
For a Gaussian target $\pi=\Nor(\mu, Q^{-1})$, the map $\Phi^{-1} \circ F_{i, x_{-i}} = \sqrt{Q_{i,i}}(x_i - \E[X_i \mid x_{-i}])$ is 
an affine transformation that
coincides with the unique strictly increasing map that pushes the distribution with CDF $F_{i,x_{-i}}$ into a standard Gaussian. This implies that running $P^{\mathrm{AG}}(h)$ is equivalent to running $P^{\mathrm{S}}(h)$ on the preconditioned target $\Nor(\mu, \bar{Q}^{-1})$ with $\bar{Q}$ as in \eqref{eq:bar_Q} and below (see Remark \ref{rmk:Jacobi}). 
\end{remark}

\section{Full guarantee for quadratic potentials}\label{sec:main_theorem}

We now provide full guarantees of ballistic acceleration of AG for Gaussian target distributions. 
Throughout the paper, we quantify the convergence time of 
a $\pi$-invariant Markov kernel $P$ through its $L^2$ relaxation time $T_{rel}$, defined as
\begin{equation}
    \label{eq:relaxation_time}
    T_{rel}(P):=\frac{1}{1-\rho(P)},
\end{equation}
where $\rho(P)$ 
is the spectral radius of $P$ on
$
L^2_0(\pi) = \{f \colon \R^p \to \mathbb{C} \colon \int f(x)\pi(\dd x)=0,\;\int |f(x)|^2\pi(\dd x) < \infty\}
$, i.e.\ the largest modulus of the complex numbers $\lambda$ for which $\lambda I-P$ has no bounded inverse on $
L^2_0(\pi)$, with $I$ the identity operator.
The latter controls the convergence rate of $P$ through the so-called Gelfand formula, i.e.\
$\rho(P)=\lim_{n\to\infty}\left\|P^n\right\|_{L^2_0(\pi)}^{1/n}$.
In this section, we restrict our attention to Gaussian targets, as formalised in the following assumption.  
\begin{assumption}\label{ass:Q}
Suppose $\pi = \Nor(\mu, Q^{-1})$ for some $\mu \in \R^d$ and positive definite matrix $Q \in \R^{d\times d}$. 
\end{assumption}
Let $D = \mathrm{diag}(Q_{1,1},Q_{2,2},\dots,Q_{d,d})$, throughout the paper we will work with
\begin{equation}
    \label{eq:bar_Q}
    \bar Q = D^{-1/2}Q D^{-1/2}, \quad \text{with}\quad m = \lambda_{\min}(\bar Q), \quad \ell =  \lambda_{\max}(\bar Q), \quad \kappa= \ell / m
\end{equation}
being respectively the smallest and largest eigenvalues of $\bar Q$ and its condition number. 

\begin{remark}[Jacobi preconditioning]\label{rmk:Jacobi}
    The matrix $\bar Q$ in \eqref{eq:bar_Q} coincides with the so-called symmetric Jacobi preconditioning of $Q$, which standardises each coordinate scale by setting the diagonal elements of $\bar Q$ equal to 1. In our context, it naturally arises from the invariance under
coordinate-wise transformations of AG  discussed in Section \ref{sec:AG_derivation_general_case}.
By construction, the values of $m$ and $\ell$ satisfy $m\leq 1$ and $\ell\in[1,d)$, see e.g.\ \citet[Lemma 1]{nesterov2012efficiency}.
\end{remark}

The following theorem provides sharp lower and upper bounds on $T_{rel}(P^{\mathrm{AG}}(h))$ for Gaussian targets
in the critical damping regime $\gamma=2\sqrt{m}$.

\begin{theorem}[Ballistic relaxation time]\label{thm:main}
Suppose Assumption~\ref{ass:Q} holds and choose
\begin{equation}\label{eq:tuning}
 \gamma=2\sqrt m,\qquad 
  0<h\le\frac{1}{10\sqrt{b_d \ell}},
\end{equation}
with $m, \ell$ as in \eqref{eq:bar_Q} and $b_d = \max\{1,\lceil\log_2d\rceil\}$. 
Then
\begin{equation}\label{eq:main}
 \frac{1}{h\sqrt{m}}
 \le
 T_{rel}(P^{\mathrm{AG}}(h))
 \le
 \frac{20}{9h\sqrt{m}}.
\end{equation}
\end{theorem}
Thus, by setting $h=(10\sqrt{b_d\ell})^{-1}$, we obtain the ballistic relaxation time
\[
 T_{rel}(P^{\mathrm{AG}}(h))\le \frac{200}{9}\sqrt{\kappa(1+\log_2d)} = \bigtheta(\sqrt{\kappa \log d}).
\]
\begin{remark}[Range for $h$]\label{rmk:range_h}
While we believe the dependence of $h$ on $\ell$ in \eqref{eq:tuning} to be sharp, we expect its logarithmic dependence on the dimension through $b_d$ to be an artefact of the proof technique.
More details can be found in Section~\ref{sec:proof_main} of the appendix, which gives a sharper but more implicit version of the theorem. 
See Section \ref{sec:tuning} for more details on practical guidelines to tune $h$, and justification for the rule of thumb proposed in \eqref{eq:rule_thumb}.
\end{remark}
\subsection{Proof strategy for Theorem~\ref{thm:main}}\label{sec:proof_strategy}
We now provide an overview of the proof, whose complete version can be found in Section \ref{sec:proof_main} of the appendix. 
The proof has three parts: (i) a reduction of $\rho(P^{\mathrm{AG}}(h))$ to the spectral radius of a deterministic matrix $A_\gamma(h)$; (ii) a determinant argument for the lower bound in \eqref{eq:main}; (iii) a spectral analysis of $A_\gamma(h)$ for the upper bound.
The first two parts are direct and quite standard (see Proposition \ref{prop:autoregression_for_uld} and Lemma \ref{lem:det-bound} below). The third is more delicate. At a high level, it shows acceleration for AG by controlling the discrepancy between the AG kernel and the exact ULD kernel. To do so, it relies on the symmetric scan order of AG and uses the notion of Cayley transform, see details below. 

\paragraph{Autoregressive representation.}
Take $\mu=0$ and set $Z=[Y;V]$ with $Y=D^{1/2}X$, so that $Y \sim\Nor(0,\bar Q^{-1})$. By Remark~\ref{rem:gaussian-jacobi}, updating coordinate $i$ maps $[Y_i;V_i]$ to $[Y_i;V_i]+(E_{h/2}-I_2)[(\bar QY)_i;V_i]$ plus zero-mean Gaussian noise independent of $Z$, with $E_{h/2}$ as in \eqref{eq:matrices_uld}. 
Thus, each update corresponds to one step of a linear Gaussian autoregression with coefficient matrix
\begin{equation}\label{eq:M_i}
 M_i(h/2)=I_{2d}+J_i(E_{h/2}-I_2)J_i^\transpose\diag(\bar Q,I_d),
 \qquad
 J_i=\begin{pmatrix}e_i&0\\ 0&e_i\end{pmatrix}\in\R^{2d\times2}\,.
\end{equation}
Composing updates across $i=1,\dots,d-1,d,d,d-1,\dots,1$, we obtain that $P^{\mathrm{AG}}(h)$ is a Gaussian autoregression with coefficient 
matrix 
\[
  A_\gamma(h)=M_1(\tfrac h2)\cdots M_{d-1}(\tfrac h2)\,M_d(h)\,M_{d-1}(\tfrac h2)\cdots M_1(\tfrac h2).
\]
Classical theory for Gaussian autoregressive processes 
then implies the following.
\begin{proposition}\label{prop:autoregression_for_uld}
Under Assumption~\ref{ass:Q}, we have 
$\rho(P^{\mathrm{AG}}(h))=\rho(A_\gamma(h))<1$. 
\end{proposition}
Thus, in the Gaussian case, the problem of studying $\rho(P^{\mathrm{AG}}(h))$ simplifies to the one of studying the spectral radius of the $2d\times 2d$ matrix $A_\gamma(h)$.

\paragraph{Lower bound.}
The matrix $A_\gamma(h)$ is a product of $2d$ noncommuting factors, and thus its spectrum is hard to characterise exactly. 
Nonetheless, tight upper bounds to 
$1-\rho(A_\gamma(h))$ can be obtained with a
simple determinant argument, namely combining the inequality 
$\rho(A_\gamma(h))\ge |\det A_\gamma(h)|^{1/2d}$ and
$\det M_i(h)=e^{-\gamma h}$. 
The result for AG reads as follows, and it directly implies the lower bound in \eqref{eq:main}.
\begin{lemma}
\label{lem:det-bound}
It holds 
$T_{rel}(P^{\mathrm{AG}}(h)) \ge 2/h\gamma$.
\end{lemma}

\paragraph{Upper bound.}
The upper bound in \eqref{eq:main} is more delicate to obtain.
To derive it, we work with the Cayley modified generator of $A_\gamma(h)$, defined as
\begin{equation}\label{eq:cayley_transform}
C_h=\frac1h\cay\bigl(A_\gamma(h)\bigr),\qquad \cay(X)=2(X-I)(X+I)^{-1},
\end{equation}
whose eigenvalues are in one-to-one correspondence with those of $A_\gamma(h)$, but which is analytically more tractable. 
The bulk of the proof is about showing that $C_h$ approximates 
(in a suitable spectral sense) the
generator of (the mean part of) the ULD dynamics and thus 
inherits its ballistic acceleration at critical damping $\gamma=2\sqrt m$. 
The eigenvalue correspondence then allows one to transfer the result from $C_h$ to $A_\gamma(h)$.
See Section \ref{sec:proof_main} of the appendix for the complete proof.

\subsection{Numerical illustration of Theorem~\ref{thm:main}}
\label{sec:numerics_quadratic_potential}
Here we numerically compute the exact value of $T_{rel}(P^{\mathrm{AG}})$ in \eqref{eq:relaxation_time} for Gaussian targets with different correlation structures. This allows us to illustrate Theorem~\ref{thm:main}, check the numerical constants, and test the sensitivity of AG with respect to different correlation structures.
Specifically, we consider Gaussian targets $\Nor(0,Q^{-1})$ in dimension $d=100$ with $Q=R\Lambda^{(i)} R^{\transpose}$, where
$R$ is a random rotation matrix drawn from the Haar measure on $\mathrm{SO}(d)$ and
\begin{itemize}[noitemsep, nolistsep,leftmargin=*]
  \item $\Lambda^{(a)}=\mathrm{diag}(1,\dots,1,\eta^{-1})$, corresponding to a single long direction for large values of $\eta$;
  \item $\Lambda^{(b)}=\mathrm{diag}(1,\eta^{-1},\dots,\eta^{-1})$, corresponding to $d-1$ long directions for large values of $\eta$;
  \item $\Lambda^{(c)}=\mathrm{diag}(\lambda_1,\dots,\lambda_d)$ with
        $\lambda_k=1-\frac{(k-1)(\eta-1)}{\eta(d-1)}$, corresponding to an equally spaced grid of values between $1$ and $\eta^{-1}$.
\end{itemize}
Note that in all three cases,  $\eta = \lambda_{\max}(Q)/\lambda_{\min}(Q)$  is the condition number of $Q$ which is not in general equal to $\kappa$, the condition number of $\bar{Q}$ defined in \eqref{eq:bar_Q}. Each experiment is repeated for ten independent rotations $R \sim \mathrm{SO}(d)$.

\begin{figure}[t]
  \centering
\includegraphics[width=\textwidth]{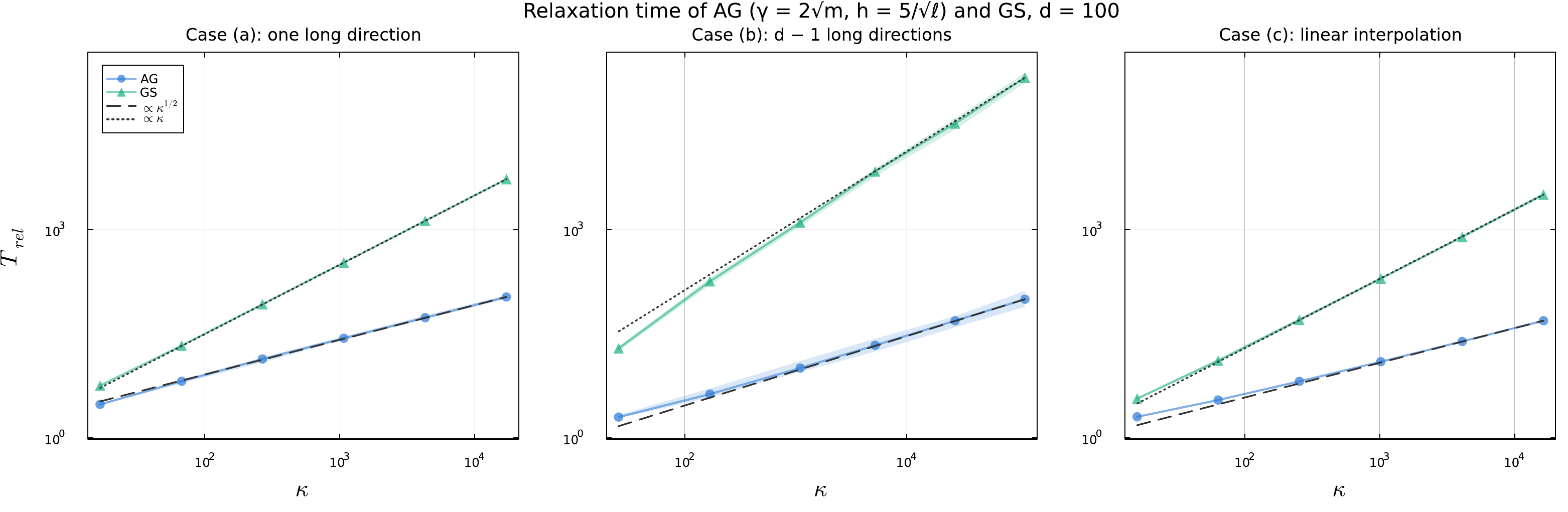}
  \caption{$T_{rel}(P^{\mathrm{AG}})$ ($\gamma=2\sqrt m$,
  $h=5/\sqrt\ell$) and $T_{rel}(P^{\mathrm{GS}})$ against $\kappa$, for the
  three Gaussian test cases with $d=100$. Lines show the mean over ten random
  rotations and shaded bands the min-max range. The grey dashed and dotted lines are proportional to $\kappa^{1/2}$ and $\kappa$.}
  \label{fig:rho_kappa}
\end{figure}

In all experiments we compare AG to classical, non-accelerated GS.  
In order to match computational costs, we use GS with symmetric (or forward-backward) scan order (i.e.\ Algorithm~\ref{alg:gibbs} replacing the one-way scan order with the scan order $1,\dots,d-1,d,d-1,\dots,1$).
The relaxation times of both AG and GS are computed numerically from the spectrum of $A_\gamma(h)$ and the analogous autoregressive matrix for GS. 
Figure~\ref{fig:rho_kappa} shows the resulting values of $T_{rel}(P^{\mathrm{AG}})$ and $T_{rel}(P^{\mathrm{GS}})$ 
for the three Gaussian cases as $\kappa$ increases, taking $\gamma=2\sqrt m$ and  $h=5/\sqrt\ell$ for AG, with $m$ and $\ell$ as in \eqref{eq:bar_Q} and where the constant 5 for the step size $h$ is chosen to be close-to-optimal across the simulations in Section~\ref{sec:tuning} (Figure~\ref{fig:rho_h}, top panels).
As expected from Theorem \ref{thm:main}, $T_{rel}(P^{\mathrm{AG}})$ scales ballistically with rate $\sqrt{\kappa}$,  while  $T_{rel}(P^{\mathrm{GS}})$ scales linearly with $\kappa$ in all cases.

\section{Sensitivity with respect to \texorpdfstring{$h$ and $\gamma$}{h and gamma}}\label{sec:tuning}
Compared with GS, AG has two additional tuning parameters: the step size $h$ and the friction $\gamma$. 
In this section, we discuss their role and how to tune them, leveraging theoretical results (Theorem \ref{thm:main}, Corollary~\ref{cor:kappa-friction} below) and numerical sensitivity analysis.
The high-level message is that the performance of AG is generally robust to the choice of $h$ (which can in most cases be set to a fixed value, e.g.\ $h=\pi$), while it is sensitive to the choice of $\gamma$, which has to be tuned appropriately.

\paragraph{Role of $h$ and $\gamma$.}
The friction parameter $\gamma$ plays a role analogous to the one it plays in classical ULD and its discretisations: it governs the rate at which momentum is refreshed. If $\gamma$ is too small, the Markov chain becomes near-periodic, while if $\gamma$ is too large, the velocity is refreshed too quickly and the Markov chain loses its persistent momentum.  

By contrast, the role of the step size parameter $h$ features some important differences relative to its analogue in classical gradient-based discretisations of ULD.
First, as discussed in Section~\ref{sec:AG_derivation_general_case}, AG is exactly $\pi$-invariant for every $h>0$. Thus there is no stability issue or associated bias related to picking $h$ too large, which can only harm by inducing undesired so-called $U$-turns inside each conditional update. 
Second, the value of $h/2$ corresponds to the integration time of ULD on standardised coordinates, i.e.\ $y_i(x) := \Phi^{-1}\!\left(F_{i,x_{-i}}(x_i)\right)$, whose invariant distribution given $x_{-i}$ is a standard Gaussian. Thus, optimal values of $h/2$ do not relate to the original scale of the target distribution $\pi$; rather, $h$ has a natural interpretation as an angle in radians. For example, when $\gamma=0$, the AG algorithm is exactly equivalent when using $h$ and $h+ 4\pi n$ for every $n\in\N$, which follows by the expression of $E_{h/2}$ in \eqref{eq:matrices_uld}. 
In particular, conditional updates with $h/2=\pi$ integrate for half orbit: for $\gamma=0$ they map $(y_i,v_i)$ to $(-y_i,-v_i)$. 
The default $h=\pi$ proposed in \eqref{eq:rule_thumb} corresponds
to half of that, namely a quarter orbit per conditional update.

\begin{figure}[h!]
  \centering
  \includegraphics[width=\textwidth]{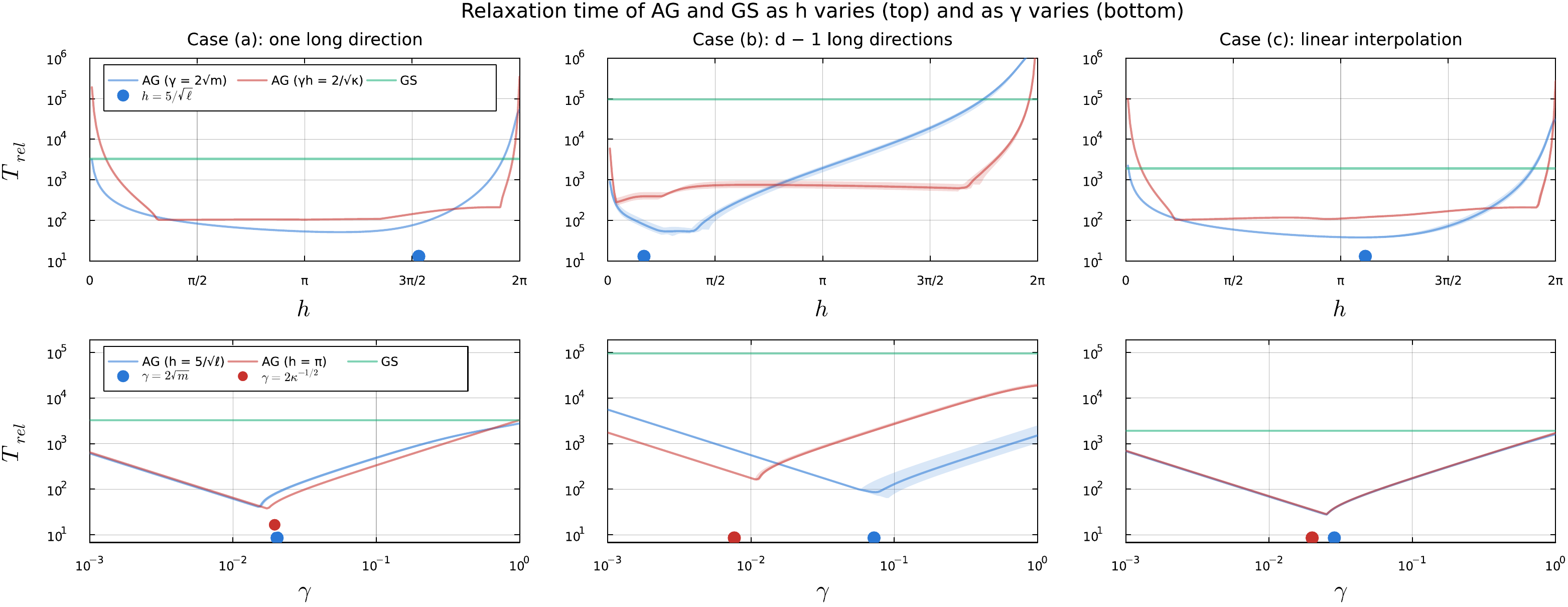}
    \caption{\emph{Sensitivity to $h$ and $\gamma$}. Top row: $T_{rel}(P^{\mathrm{AG}})$ with $\gamma=2\sqrt m$ (blue) and $h\gamma  = 2 \kappa^{-1/2}$ (red) and $T_{rel}(P^{\mathrm{GS}})$ (green horizontal line) against the step size $h \in [0,2\pi]$. 
    Bottom row: $T_{rel}(P^{\mathrm{AG}})$ with $h=5/\sqrt \ell$ (blue) and with $h= \pi$ (red) and $T_{rel}(P^{\mathrm{GS}})$ (green horizontal line) against friction $\gamma \in [10^{-3}, 10^0]$.
    Three columns for the three test cases in Section~\ref{sec:numerics_quadratic_potential} with $\eta = 10^4$. The choices $h = 5/\sqrt{\ell(\bar{Q})}$ and $\gamma = 2\sqrt{m}$ (blue markers) and $\gamma = 2\kappa^{-1/2}$ (red markers) are close to the numerical optima of their respective curves. $T_{rel}(P^{\mathrm{AG}})$ grows as $h$ approaches $2\pi$, due to the resonance of the Hamiltonian part of the dynamics.
  }
  \label{fig:rho_h}
\end{figure}

\paragraph{The theoretically optimal choice.}
For Gaussian targets with precision $Q$, Theorem~\ref{thm:main} suggests the optimal choices
\begin{align}\label{eq:theory_tuning}
&\gamma=2 \sqrt{m}, 
&h = \bigtheta(\ell^{-1/2})\,.
\end{align}
The choices in \eqref{eq:theory_tuning} coincide with the optimal tuning for classical discretisations of ULD based on A-B-O splittings \citep{gouraud2025hmc}, but with the target precision $Q$ replaced by its standardised (i.e.\ Jacobi preconditioned) version $\bar{Q}$.
The dependence on $\bar{Q}$ instead of $Q$ reflects the scale-invariant nature of AG (see Section \ref{sec:AG_derivation_general_case}). 
The tuning in \eqref{eq:theory_tuning} theoretically guarantees acceleration (Theorem~\ref{thm:main}) and its optimality is also confirmed by numerical simulations (see Figure \ref{fig:rho_h}, blue lines and markers).
Note that we ignore the logarithmic term $b_d$ appearing in Theorem \ref{thm:main}, since that is arguably an artefact of the proof technique (Remark \ref{rmk:range_h}).

\paragraph{The \texorpdfstring{$h=\bigtheta(1)$}{h of order one} regime.}
While being theoretically optimal and performing well in practice, the choice in \eqref{eq:theory_tuning} requires separate tuning of $h$ and $\gamma$, or equivalently separate estimation of both $m(\bar{Q})$ and $\ell(\bar{Q})$. 
In practice, however, we most often found tuning of $h$ to be 
unnecessary.
In particular, keeping $h=\bigtheta(1)$ resulted in close-to-optimal performance in almost all our simulations.
This is consistent with the fact that Jacobi preconditioning (i.e.\ transitioning from $Q$ to $\bar{Q}$) imposes a natural control on the size of $\ell(\bar{Q})$ and that coordinate-wise splittings are relatively robust to the value of $h$. This can be formalised as follows. Let $\theta_+=\max\{1,\|L(\bar Q)\|\}$, where  $L(\bar Q)=(\bar Q_{ij}\mathbf 1\{i>j\})_{ij}$ is the strictly lower triangular part of $\bar Q$. 
\begin{corollary}\label{cor:kappa-friction}
Suppose Assumption~\ref{ass:Q} holds, choose $\gamma=\kappa^{-1/2}$, and let $0<h\leq 1$ satisfy $h^2\theta_+\le20\sqrt\ell$. Then 
\[
 \frac{2\sqrt\kappa}{h}\le T_{rel}(P^{\mathrm{AG}}(h))\le\frac{40\sqrt\kappa}{h}.
\]
Moreover, if $d \le 10^5$, $\gamma=\kappa^{-1/2}$ and $h = 1/b_d$ with $b_d = \max\{1,\lceil\log_2d\rceil\}$, then $h^2\theta_+\le20\sqrt\ell$ is satisfied, and $T_{rel}(P^{\mathrm{AG}}(h))\le 40\sqrt{\kappa}(1+\log_2d)$.
\end{corollary}

Thus, motivated by Corollary \ref{cor:kappa-friction} and by the numerics below, in practice we  suggest replacing \eqref{eq:theory_tuning}
with the tuning 
 \begin{align}
    \label{eq:tuning_2}
    h&=\bigtheta(1)\,,
    &\gamma =\bigtheta(\kappa^{-1/2})\,,
\end{align}
such as in the rule of thumb in \eqref{eq:rule_thumb}.
  Relative to \eqref{eq:theory_tuning},
the choice in 
 \eqref{eq:rule_thumb}
 has the practical advantage of requiring the tuning of a single parameter, while preserving near-optimal convergence rates (compare the blue and red lines and markers in Figure~\ref{fig:rho_h}, bottom panels,  where the constant $2$ for the friction in \eqref{eq:rule_thumb} is chosen to be close to optimal in all cases). In practice, in the applications in Section~\ref{sec:sim_study_conditionally_conjugate_models}, we implement this by fixing $h=\pi$ and then running AG with a few different values of $\gamma$.

\begin{remark}[
Discussion of the tuning regimes in \eqref{eq:theory_tuning} and \eqref{eq:tuning_2}]
Under Assumption \ref{ass:Q}, the generator in \eqref{eq:coordinate-uld-generator-general} coincides with the one of ULD applied to a Gaussian with precision $\bar{Q}$, and thus 
satisfies
$T_{rel}\big(e^{h\bar{\mathcal{L}}}\big)=(1-e^{-\gamma h/2})^{-1} \approx 2 ( \gamma h )^{-1}$,
for every $0<\gamma\leq 2\sqrt{m}$ and $h>0$.
Thus, heuristically, every combination of $\gamma$ and $h$ with $\gamma\leq 2\sqrt{m}$, $\gamma h=\bigtheta(\kappa^{-1/2})$ and such that 
$P^{\mathrm{AG}}(h)$ approximates well enough $e^{h\bar{\mathcal{L}}}$, leads to a ballistic relaxation time of $P^{\mathrm{AG}}(h)$ through the approximations
\begin{align}\label{eq:chain_approximations}
T_{rel}(P^{\mathrm{AG}}(h))
\approx 
T_{rel}(e^{h\bar{\mathcal{L}}})\approx2 (\gamma h)^{-1}=\bigtheta(\kappa^{1/2})\,.
\end{align}
Indeed, at a high level, the proofs of both Theorem \ref{thm:main} and Corollary \ref{cor:kappa-friction} follow the route of \eqref{eq:chain_approximations}.
Roughly speaking, the main condition needed in the proofs to guarantee $T_{rel}(P^{\mathrm{AG}}(h))\approx T_{rel}(e^{h\bar{\mathcal{L}}})$ is $h^2\theta_+\le20\sqrt\ell$. The latter condition is milder than the classical stability threshold $h<2/\sqrt{\ell}$ of gradient-based discretisations of ULD and in particular it allows one to consider, beyond the classical tuning regime \eqref{eq:theory_tuning}, also the $h=\bigtheta(1)$ regime of \eqref{eq:tuning_2}, at least for $d\leq 10^5$.
See also Figure \ref{fig:rho_h}, top panels for numerical simulations illustrating the behaviour of $T_{rel}(P^{\mathrm{AG}}(h))$ for varying $h$ and $h\gamma \propto \kappa^{-1/2}$. These results suggest that keeping  $h\gamma$ fixed and varying $h$ leads to roughly constant $T_{rel}(P^{\mathrm{AG}}(h))$ up to a threshold (which we interpret as the point where $P^{\mathrm{AG}}(h)$ stops approximating $e^{h\bar{\mathcal{L}}}$ well enough).
\end{remark}

\section{Alternatives: why they do not accelerate}\label{sec:alternatives}

\begin{figure}
    \centering
    \includegraphics[width=0.32\linewidth]{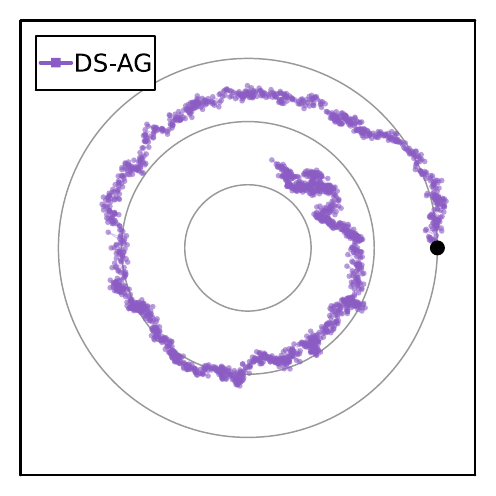}\hfill
    \includegraphics[width=0.32\linewidth]{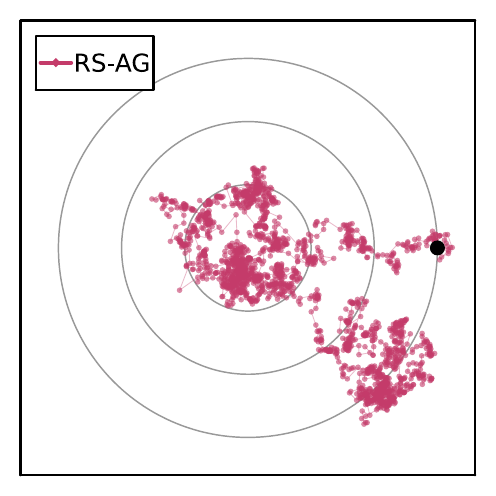}\hfill
    \includegraphics[width=0.32\linewidth]{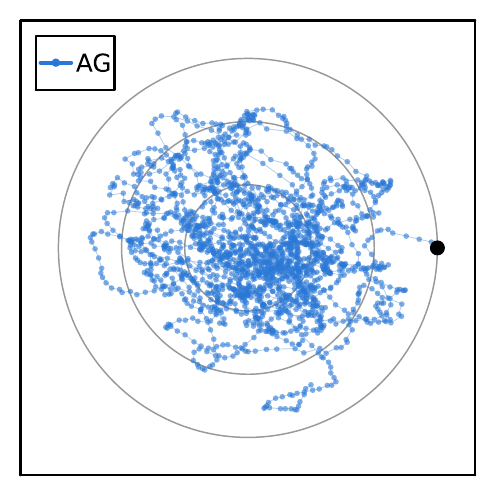}
    \caption{DS-AG (left), RS-AG (centre) and AG (right) on the exchangeable target in Section~\ref{sec:DS_fails}, case~(b) with $d=3$ and $m=10^{-3}$ ($\kappa\approx3000$), with $h=5/\sqrt\ell$ and $\gamma=2\sqrt m$: position after each of $2000$ sweeps, projected on the plane $\mathbf 1^\perp$ of the long directions, from the same starting point (black dot) and initial velocity. The grey circles are the contours at $1$, $2$ and $3$ standard deviations.
    }
    \label{fig:scan_orders_3d}
\end{figure}

We now compare AG with the other two coordinate-wise splittings of Section~\ref{sec:splitting_uld}, the one-way deterministic scan  
and the random scan  
in \eqref{eq:det__rand_scan}, where we replace the updates $P_i$ by the scale-invariant updates $\bar P_i$ of AG (Algorithm~\ref{alg:AG}, lines 2-4), leading to:
\begin{equation*}
 \bar P^{\mathrm{D}}=\bar P_1(h)\cdots\bar P_{d-1}(h)\bar P_d(h),
 \qquad
 \bar P^{\mathrm{R}}=\bigl(\bar P^{\mathrm{R}}_1\bigr)^d,
 \qquad
 \bar P^{\mathrm{R}}_1=\frac1d\sum_{i=1}^d\bar P_i(h).
\end{equation*}
We refer to the corresponding algorithms as DS-AG and RS-AG. In one sweep, every coordinate moves for a time $h$ (on average, for RS-AG), as in AG. Perhaps surprisingly, these differences in scan order have a critical impact on the behaviour and convergence of the corresponding algorithms, see Figure~\ref{fig:scan_orders_3d} for an illustration. The next sections provide results and intuition on why and how RS-AG and DS-AG fail to accelerate, see Section~\ref{sec:supp_alternatives} in the appendix for proofs and additional numerical results.

\subsection{Random scan never accelerates}\label{sec:RS_fails}

For Gaussian targets, one can prove the following lower bound on the relaxation time of RS-AG.
\begin{proposition}[Diffusive lower bound for random-scan AG]
\label{prop:rs-diffusive}
Suppose Assumption~\ref{ass:Q} holds. Then, for every $h>0$ and $\gamma>0$,
\begin{equation}\label{eq:rs-diffusive}
 T_{rel}\bigl(\bar P^{\mathrm{R}}_1\bigr)\ge \frac{d}{4m}.
\end{equation}
\end{proposition}

\begin{remark}[Comparison with random-scan GS]
Under Assumption~\ref{ass:Q}, 
the classic random-scan GS kernel $P^{\mathrm{GS}, \mathrm{R}}_{1}$, i.e.\ the kernel that selects one index $i\in[d]$ uniformly at random and updates $x_i$ from its full-conditional, satisfies  $T_{rel}(P^{\mathrm{GS}, \mathrm{R}}_{1})=d/m$, see e.g.\ \citet[Lemma~3.10]{ascolani2024entropy}.
Hence, by \eqref{eq:rs-diffusive}, whatever $h$ and $\gamma$, $\bar P^{\mathrm{R}}_1$ is at most four times faster than $P^{\mathrm{GS}, \mathrm{R}}_{1}$, i.e.\ it is never ballistic. Thus, perhaps surprisingly, endowing the random-scan version of GS with momentum
always fails to accelerate its convergence. 
\end{remark}

\subsection{Deterministic scan accelerates only sometimes}\label{sec:DS_fails}
While RS-AG always fails to accelerate, DS-AG sometimes does and sometimes does not. 
We now provide an example of this. 
We consider $d$-dimensional targets $\pi = \Nor(\mu, \bar Q^{-1})$ with arbitrary $\mu\in\R^d$ and exchangeable precision matrix 
$\bar Q=(1-r)I_d+r\mathbf 1\mathbf 1^\transpose$, with $r\in(-1/(d-1),1)$. The matrix $\bar Q$ has one eigenvector equal to $\mathbf 1$ and $d-1$ eigenvectors in $\mathbf 1^\perp$ with equal eigenvalues. 
Its condition number diverges at both extreme values of $r$, as follows:
\begin{itemize}[noitemsep, nolistsep,leftmargin=*]
\item  one long direction: $r\downarrow-\frac1{d-1}$, with $m=1+(d-1)r$ and $\ell=1-r$, with multiplicity $d-1$;
\item $d-1$ long directions: $r\uparrow1$, with $m=1-r$, with multiplicity $d-1$, and $\ell=1+(d-1)r$.
\end{itemize}
In both cases $m\to0$ and $\kappa \to \infty$. These examples are instances of cases (a) and (b) of Section~\ref{sec:numerics_quadratic_potential} with a specific rotation.
For fixed $d\ge3$ and $h\in(0,2\pi)$, with $\gamma=2\sqrt m$, one obtains, as $\kappa\to\infty$,
\begin{align}
 &\text{case (a): } T_{rel}(\bar P^{\mathrm D})= \bigtheta(\sqrt{\kappa}),
 &\text{case (b): }  T_{rel}(\bar P^{\mathrm D})\gtrsim \kappa^{3/2}.\label{eq:Trel_DS}
\end{align}
A formal result for $d=3$ can be found in Proposition~\ref{prop:exchangeable_DS_d3} in the appendix.

\subsection{Intuition for the loss of acceleration}
Under Assumption~\ref{ass:Q}, the different behaviour of the three scans can be read off the dynamics of their means.
In the coordinates $Z=[Y;V]$ of Section~\ref{sec:proof_strategy}, updating coordinate $i$ for a time $h$ multiplies the mean by $M_i(h)$ in \eqref{eq:M_i}, so that one sweep of DS-AG and RS-AG satisfies $\E[Z_{n+1}\mid Z_n=z]=Az$, where $A$ is respectively $A^{\mathrm D}(h)=M_d(h)\cdots M_2(h)M_1(h)$ and $A^{\mathrm R}(h)=\big(\frac1d\sum_{i=1}^dM_i(h)\big)^d$.
Let $\bar y(t)$ and $\bar v(t)$ be the means of position and velocity.
For ULD, they satisfy the linear ODE $\dot{\bar y}=\bar v$ and $\dot{\bar v}=-\bar Q\bar y-\gamma\bar v$.
For DS-AG and RS-AG, expanding $A^{\mathrm D}$ and $A^{\mathrm R}$ in $h$, as in Proposition~\ref{prop:local_error}, gives
\begin{align*}
 &\text{DS-AG:}&
 \dot{\bar y}&=\bar v,&
 \dot{\bar v}&=-\bar Q\bar y-\gamma\bar v-\tfrac h2S\bar v,\\
 &\text{RS-AG:}&
 \dot{\bar y}&=\bar v-\tfrac h2\bigl(1-\tfrac1d\bigr)\bar Q\bar y,&
 \dot{\bar v}&=-\bar Q\bar y-\gamma\bar v-\tfrac h2\bigl(I_d-\tfrac1d\bar Q\bigr)\bar v,
\end{align*}
up to terms of order $h\gamma$ and $h^2$. Here, $S=L(\bar Q)-L(\bar Q)^\transpose$, and $L(\bar Q)$ is the strictly lower triangular part of $\bar Q$. 
Let the columns of $W\in\R^{d\times k}$ be an orthonormal basis of the eigenspace (with dimension $k<d$) for the eigenvalue $m$, and let $u=W^\transpose\bar y$ be the mean position along these directions. Then, for all the scan orders considered, $u$ solves, up to the leading order in $h, \gamma$ and $m$, the damped harmonic oscillator equation
\begin{equation*}
 \ddot{u}+\Gamma\,\dot{u}+m\, u=0,
 \qquad
 \Gamma=
 \begin{cases}
 \gamma I_k&\text{for ULD and AG,}\\
 \bigl(\gamma+\frac h2\bigr)I_k&\text{for RS-AG,}\\
 \gamma I_k+\frac h2\,W^\transpose SW&\text{for DS-AG.}
 \end{cases}
\end{equation*}
Thus, the scan order affects only the value of $\Gamma$. In particular, AG and ULD with $\gamma = 2\sqrt{m}$ are critically damped and decay at the ballistic rate $\sqrt{m}$, as in Theorem~\ref{thm:main}.
For RS-AG, instead, $\gamma+\frac h2$ does not vanish as $m\to0$. Thus, for fixed $h$, RS-AG is overdamped whatever $\gamma$. Taking both $\gamma$ and $h$ of order $\sqrt m$ restores critical damping, but a sweep then covers a time of order $\sqrt m$ only, and the contraction per sweep is again of order $m$, in agreement with Proposition~\ref{prop:rs-diffusive}.
Finally, for DS-AG, $W^\transpose SW$ is a skew-symmetric matrix acting as a rotation that turns the velocity without changing its norm. With a single long direction 
($k = 1$), $W^\transpose SW=0$ and DS-AG behaves as ULD, in accordance with \eqref{eq:Trel_DS}. With several long directions 
($k > 1$), $W^\transpose SW$  is a rotation around the mode, as one can see in Figure~\ref{fig:scan_orders_3d}, leading to a slow convergence of order $\kappa^{3/2}$ in accordance with \eqref{eq:Trel_DS}.

\section{Numerical illustrations and applications}\label{sec:applications}
 
We compare AG (Algorithm~\ref{alg:AG}) with GS on classical and popular conjugate models fitted on both synthetic and real data. 
In all cases, the full conditionals $F_{i,x_{-i}}$ and their inverses are available so that both AG and GS are straightforward to apply. 
In all simulations, AG and GS use the same forward-backward scan order so that the computational cost of one sweep is similar. 
For each experiment and algorithm, we run 5 independent chains for $N$ iterations and compute the rank-normalised $\hat R_f(n)$ \citep{vehtari2021rank}  for every monitored quantity $f$, computed with the second half of each chain at iterations $\lfloor n/2 \rfloor,\dots,n$. We report the convergence times $\hat i_{1.01}$, that is the first index $n < N$ by which every monitored quantity $f$ has reached $\hat R_f(n) < 1.01$.  We also set a burn-in of $N/3$ and compute the Effective Sample Size (ESS), estimated with overlapping batch means. We also monitor the Integrated Autocorrelation Time (IACT), defined as the number of samples (used to compute the ESS) divided by the ESS.
 Code to reproduce all the simulations is available at \texttt{https://github.com/SebaGraz/AcceleratedGibbs}.

\subsection{Simulation studies on synthetic data}\label{sec:synthetic_data}
\begin{figure}[t]
  \centering
  \includegraphics[width=0.45\textwidth]{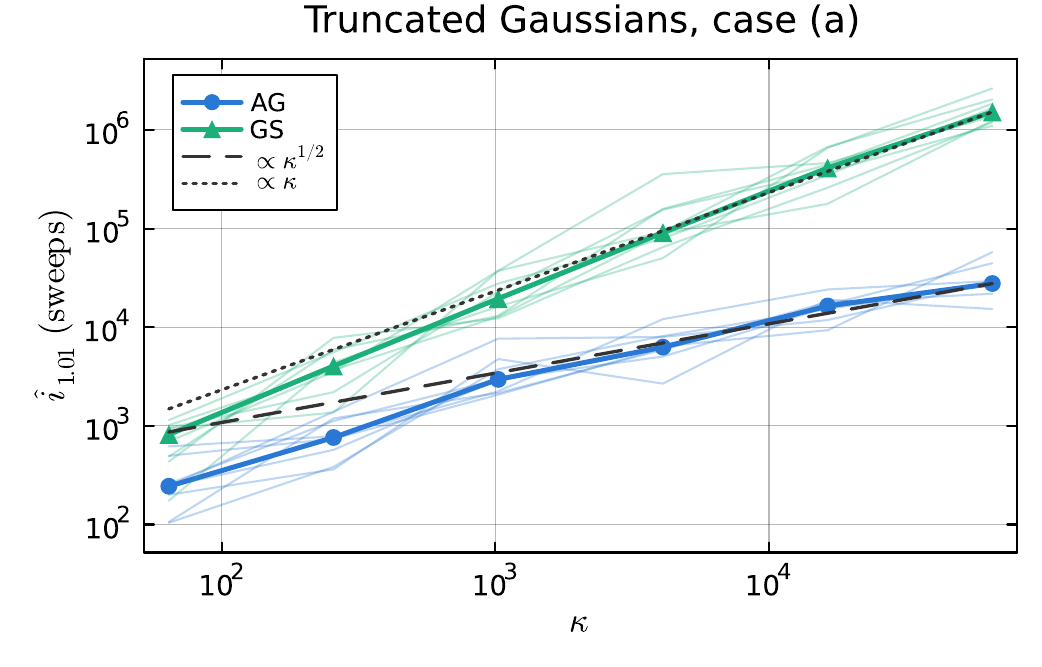}
  \includegraphics[width=0.45\textwidth]{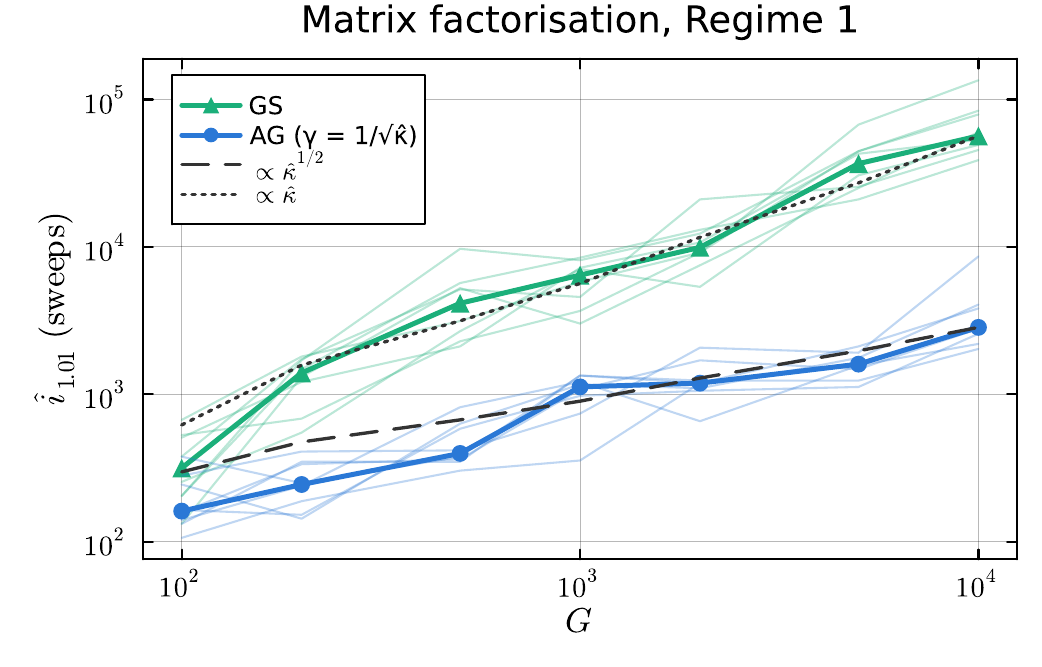}
  \caption{Convergence times $\hat i_{1.01}$ of GS (green) and AG (blue). Left: truncated Gaussian targets in the case with a single long direction, as a function of $\kappa$, with $\gamma=2\sqrt m$ and $h=5/\sqrt\ell$ for AG. Right: rank-one matrix factorisation on simulated data in Regime~1, against $G_1=G_2=G$, with $h=\pi$ and $\gamma=\hat\kappa^{-1/2}$ for AG. The median values across independent simulations are highlighted. The grey dashed and dotted lines are proportional to $\kappa^{1/2}$ and $\kappa$ (left) and to $\hat\kappa^{1/2}$ and $\hat\kappa$ (right).}
  \label{fig:simulations}
\end{figure}

We compare AG and GS on two families of targets with varying complexity (e.g.\ condition number): truncated Gaussians and targets given by a matrix factorisation model. In these simulations, AG always outperforms GS, with speedups that grow with the target complexity, suggesting that AG can accelerate GS and retain ballistic convergence rates beyond the Gaussian settings of Section~\ref{sec:main_theorem}. In each experiment of this section, we set the number of sweeps $N = 3\hat i_{1.01}$ and repeat each experiment 8 times to remove Monte Carlo noise.
\paragraph{Truncated Gaussians.}
We restrict the Gaussian targets considered in Section~\ref{sec:numerics_quadratic_potential} to the positive orthant, which naturally appears in many applications such as probit regression (see Section~\ref{sec:probit} below).
We set
$\pi(x)\propto\exp\bigl(-\tfrac12x^\transpose \bar Qx\bigr)\,\mathbbm 1\{x_i\ge0,\ i=1,\dots,d\},
$ $d = 48$
and consider three choices of 
$\bar Q$, each one with unit diagonal, condition number $\kappa\in \{4^3, 4^4,\dots,4^8\}$ and an eigenvector $\mathbf 1$ with eigenvalue $m$, so that the longest direction of the Gaussian lies inside the orthant. The three cases mimic those considered in Section~\ref{sec:numerics_quadratic_potential} (one case with a single long direction, one case with $d-1$ long directions and one case with equally spaced eigenvalues between $m$ and $\ell$), see Section \ref{app:full_details_truncated_orthant} of the appendix for full details. For AG, we keep the tuning of the untruncated targets: $\gamma=2\sqrt m$ and $h=5/\sqrt\ell$, with $m$ and $\ell$ the smallest and largest eigenvalues of $\bar Q$. For each case, we set the starting point $x=\mathbf 1$ and compute $\hat i_{1.01}$ and the worst IACT between the linear function $\mathbf{1}^\transpose x$ and the quadratic function $x^\transpose\bar Qx$. Figure~\ref{fig:simulations} shows $\hat i_{1.01}$ in the case with a single long direction. Similar results and scaling are obtained for $\hat i_{1.01}$ and worst IACT in the other cases, see Figure~\ref{fig:truncated} in the appendix.

\paragraph{Matrix factorisation.}
 Similarly to \citet[][Section 7]{ceriani2024linear}, we consider the Bayesian matrix factorisation model in \eqref{eq:mf_1} below with $K=1$, $G_1=G_2=G$, $\mu=a=b=0$, $\tau_F=1$ fixed, and a Gamma prior on $\tau_0$. We perform a simulation study on simulated data to illustrate how the model size $G$ and the sparsity of the data affect the convergence of GS and AG. This allows us to test numerically whether there is empirical evidence of acceleration as the posterior becomes increasingly worse conditioned. We assume that each user-item pair is rated once with probability $\varpi$, independently, under two regimes. In Regime~1, $\varpi=0.1$, so that the data size is $n\approx0.1\,G^2$ and the number of ratings per user and per item grows linearly in $G$. In Regime~2, $\varpi=10/\sqrt G$, so that $n\approx10\,G^{3/2}$ and there are about $10\sqrt G$ ratings per user and per item. For each regime and each $G$, we simulate one dataset from the model with $\tau_0=1$ and $u_j,v_{j'}\sim\Nor(0,1)$, and we start each chain from the true $u$ and $v$ and at $\tau_0=1$.

We compare GS with AG with $h= \pi$. Since we expect that the condition number of the target changes across regimes and values of $G$, we set $\gamma = \hat \kappa^{-1/2}$, where $\hat \kappa$ is chosen in each simulation as the largest IACT of GS over the monitored quantities. For each dataset, we monitor $\tau_0$, $\|u\|^2/G$ and $\|v\|^2/G$, which are invariant under the sign flip $(u,v)\mapsto(-u,-v)$ that leaves the posterior unchanged. Figure~\ref{fig:simulations} only shows $\hat i_{1.01}$ for Regime 1. Similar results and scaling are obtained for Regime 2 and the worst IACT, see Figure~\ref{fig:mf_sim} in the appendix.  

\subsection{Examples on conditionally-conjugate models with real data}
\label{sec:sim_study_conditionally_conjugate_models}

\begin{figure}[h!]
  \centering
\includegraphics[width=0.99\textwidth]{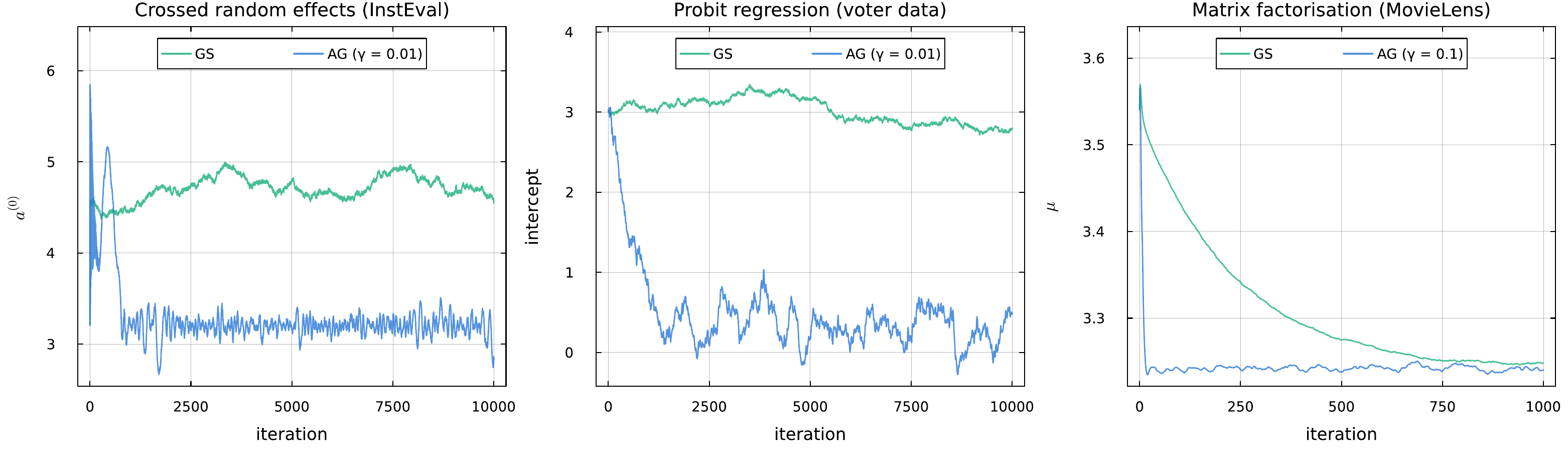}
  \caption{Trace plots of the slowest monitored quantity for GS and AG for the three applications of Section~\ref{sec:sim_study_conditionally_conjugate_models}. Left: $a^{(0)}$ in the crossed random effects model on InstEval. Centre: intercept of the probit model on the voter data. Right: $\mu$ in the matrix factorisation on MovieLens 32M. All traces start out of stationarity.}
  \label{fig:applications_traces}
\end{figure}

We now test samplers on posterior distributions of popular conditionally-conjugate models with real data. Together with GS and AG, we also run the No-U-Turn sampler (NUTS) of \citet{hoffman2014no} with the generalised U-turn criterion of \citet{betancourt2017conceptual}, as implemented in the Julia package AdvancedHMC. The latter serves as a state-of-the-art benchmark for gradient-based samplers.
Overall, AG is consistently faster than both GS and NUTS across all models considered, both in number of iterations and computing time, see Table~\ref{tab:applications} for a summary of all results. In the crossed random effects model in Section~\ref{sec:crossed}, AG achieves speedups relative to both GS and NUTS of about 60 and 20 times, respectively, measured through worst-case ESS per second. 
Moreover, AG quickly converges within the burn-in period in models where GS (probit model, Section~\ref{sec:probit}) and NUTS (high-dimensional matrix factorisation, Section~\ref{sec:mf}) fail to converge within their computational budgets (more than 24 hours in each case). Figure~\ref{fig:applications_traces} illustrates these speedups with trace plots of chains started out of stationarity.
\begin{table}[t]
\centering\footnotesize\setlength{\tabcolsep}{3pt}

\begin{tabular}{llrrrrrrrr}
\toprule
 &  & \multicolumn{2}{c}{Convergence time} & \multicolumn{3}{c}{ESS per $10^3$ iterations} & \multicolumn{3}{c}{ESS per second} \\
\cmidrule(lr){3-4}\cmidrule(lr){5-7}\cmidrule(lr){8-10}
Model & Scheme & $\hat i_{1.01}$ & time & worst & median & median $\sigma$ & worst & median & median $\sigma$ \\
\midrule
\textbf{Crossed} & GS & 298{,}174 & 503.2\,s & 0.45 & 3.8 & 128.7 & 0.27 & 2.3 & 76.3 \\
  & NUTS & 149{,}095 & 177.6\,s & 1.0 & 2.4 & 6.4 & 0.85 & 2.0 & 5.4 \\
  & AG ($\gamma=0.01$) & 6{,}526 & 11.3\,s & 29.1 & 428.6 & 65.1 & 16.8 & 247.0 & 37.5 \\
\hline
\addlinespace 
\textbf{Probit} & GS & $(>8 \times 10^6)$ & $(>24\text{ h})$ & \multicolumn{6}{c}{NaN} \\
  & NUTS & 316{,}424 & 28.5\,min & 0.57 & 2.9 & 0.68 & 0.11 & 0.53 & 0.13 \\
 & AG ($\gamma=0.01$) & 56{,}501 & 22.4\,min & 2.1 & 938.9 & 27.0 & 0.089 & 39.5 & 1.1 \\
\hline
\addlinespace
\textbf{MF} & GS & 41{,}981 & 15.1\,h & \multicolumn{6}{c}{NaN} \\
& NUTS & $(>1.5 \times 10^5)$ & $( > 24\text{ h})$ & \multicolumn{6}{c}{NaN} \\
  & AG ($\gamma=0.1$) & 4{,}392 & 1.6\,h & 27.5 & 56.2 & 530.9 & 0.020 & 0.042 & 0.39 \\
\bottomrule
\end{tabular}
  \caption{Convergence times $\hat i_{1.01}$ and ESS of GS, NUTS and AG ($h=\pi$) for the crossed random effects model on InstEval (Crossed, $d = 4131$), the probit model on the voter data (Probit, with target dimension being $d=796$ for NUTS and $d+n=79{,}944$ for AG and GS) and the matrix factorisation on MovieLens 32M (MF, $d=1,\,712,\,285$). Worst: smallest ESS over all monitored quantities.  Median: over $\bar a^{(1)},\dots,\bar a^{(5)}$ (Crossed), $\theta_1,\dots,\theta_p$ (Probit) and $\mu,\bar a,\bar b,\bar u^\transpose\bar v,\|UV^\transpose\|_{\mathrm{rms}}$ (MF). NaN when the chain has not converged within the burn-in ($\hat i_{1.01}>N/3$). 
  }
  \label{tab:applications}
\end{table}

All simulations of this section follow the same simulation protocol. 
Each algorithm is run for 
$N$ iterations, where one iteration is one sweep of GS and AG and one gradient evaluation for NUTS. All reported quantities are normalised per iteration and per second/hour. NUTS uses a diagonal mass matrix and a maximum tree depth of $10$. Its warm-up is the windowed adaptation of Stan \citep{carpenter2017stan} with $10^3$ transitions, with target acceptance probability $0.8$. The warm-up of NUTS is not counted in the computational budget, which favours NUTS. If $\hat i_{1.01}$ is larger than the burn-in $N/3$, we say the Markov chain has not reached convergence and we report a NaN value for the ESS, otherwise we report the rank-normalised bulk ESS \citep{vehtari2021rank}. If $\hat i_{1.01} > N$, we run the corresponding algorithms for longer durations, up to a computational budget cap of about 24 hours.
Since in the models considered in this section the values of $m$, $\ell$ and $\kappa$ are not directly available, we run 3 versions of AG, all of them with step size $h=\pi$ and different friction $\gamma\in \{0.1, \ 0.01, \ 0.001\}$. 
Table~\ref{tab:applications} reports only the version of AG with the smallest convergence time (choosing the version with the largest friction in case of multiple close-to-optimal choices of $\gamma$). Sections~\ref{app:full_conditionals}-\ref{app:extended_results} in the appendix give detailed results for all samplers and all models, as well as expressions for the full conditional distributions of all models.

\subsubsection{Crossed random effects}\label{sec:crossed}

We consider a crossed random effects model with $K$ categorical factors, where factor $k$ has $G_k$ levels. We assume $n$ observations and denote by $j_k(i)$ the level of factor $k \in [K]$ for observation $i\in [n]$. The model then reads
\begin{align*}
 y_i\mid a,\tau_0&\sim\Nor\Bigl(a^{(0)}+\sum_{k=1}^Ka^{(k)}_{j_k(i)},\,\tau_0^{-1}\Bigr),
 &a^{(k)}_j\mid\tau_k&\sim\Nor(0,\tau_k^{-1}),\quad j\in[G_k],\ k\in[K],
\end{align*}
with flat priors for $a^{(0)}$ and $\tau^{-1/2}_k, k = 0,1,\dots,K$.
The unknown parameter is $x=(a^{(0)},a^{(1)},\dots,a^{(K)},\tau_0,\dots,\tau_K)$ with dimension $d=1+\sum_k G_k+K+1$.

We fit this model to the InstEval data (University Lecture/Instructor Evaluations by Students at ETH Z\"urich) \citep{bates2015lme4}. The dataset contains $n=73{,}421$ ratings of lectures on a scale from 1 to 5, with $K=5$ factors, namely student, lecturer, student age, lecture age and department, with $(G_1,\dots,G_5)=(2972,1128,4,6,14)$, so that $d=4131$. The same dataset and model were previously considered in \citet{papaspiliopoulos2020scalable}. Each chain is started at $a^{(0)}=\bar y$, $\tau_k=1$ and $a^{(k)}_j\sim\Nor(0,10^{-2})$ and run for $N = 10^6$ iterations. We monitor $a^{(0)}$, the means $\bar a^{(k)}=G_k^{-1}\sum_ja^{(k)}_j$ and $\sigma_k = \tau_k^{-1/2}, k = 0,1,\dots,K$. NUTS targets the joint $d$-dimensional posterior of $(a^{(0)},a^{(1)},\dots,a^{(K)},\log\sigma_0,\dots,\log\sigma_K)$. 

Table~\ref{tab:applications} reports corresponding convergence times
and ESS estimates and Figure~\ref{fig:applications_traces} shows a trace of $a^{(0)}$, the slowest quantity for both GS and AG, started outside stationarity. AG ($\gamma = 0.01$) generally improves on both GS and NUTS, speeding up GS and NUTS convergence times per second by factors of about 45 and 16 respectively and improving their worst ESS per second by factors of about 63 and 20 respectively, see also Table~\ref{tab:crossed_insteval_supp} in the appendix for more details.

\subsubsection{Probit regression with Albert-Chib data augmentation}\label{sec:probit}
Let $y_i\in\{0,1\}$, $i\in[n]$ be binary responses with 
design matrix $V^\transpose = (v_1, v_2,\dots, v_n) \in\R^{p\times n}$ and  $P(y_i=1\mid\theta)=\Phi(v_i^\transpose\theta)$, where the 
coefficients $\theta = (\beta, a^{(1)}, a^{(2)},\dots, a^{(K)}) \in \R^p$ consist of fixed effects $\beta \in \R^{p_0}$ and $K$ categorical factors, where factor $k$ has $G_k$ levels. We assume the priors $\beta_j \sim \Nor (0, \lambda^{-1}_0)$, for $j \in [p_0]$, $a^{(k)}_j \mid \tau_k \sim \Nor(0, \tau_k^{-1})$ for $j \in [G_k], k \in [K]$ and independent Gamma priors on $\tau_{k}, k \in [K]$ with shape and rate parameters equal to $\nu = 0.01$.  The data augmentation of \citet{albert1993bayesian} introduces independent latent variables $z_i\mid\theta\sim\Nor(v_i^\transpose\theta,1)$ with $y_i=\mathbf 1\{z_i>0\}$. Writing $s_i=2y_i-1$, $\tau=(\tau_1,\dots,\tau_K)$ and $\Lambda_\tau$ for the diagonal prior precision with entries $\lambda_0$ and $\tau_k$ for the fixed and random effects, 
the joint posterior of $x=(z,\theta,\tau)\in\R^{n+p+K}$ is
\begin{equation*}
 \pi(z,\theta,\tau)\propto\prod_{k=1}^K\tau_k^{G_k/2+\nu-1}e^{-\nu\tau_k}\,\exp\Bigl(-\tfrac12\Norm{z-V\theta}^2-\tfrac12\theta^\transpose\Lambda_\tau\theta\Bigr)\prod_{i=1}^n\mathbf 1\{s_iz_i>0\},
\end{equation*}
that is, given $\tau$, a Gaussian restricted to an orthant.

We fit the Bayesian probit model to the voter data from a survey of the 2004 US presidential election \citep{ghitza2013deep}, with $n=79{,}148$ binary responses. The fixed effects are an intercept and three standardised covariates (individual income, state income and previous turnout), with $\lambda_0=10^{-2}$. The random effects are intercepts for age (4 levels), ethnicity (4), state (51) and income (5) and for their six pairwise interactions, with one level for each observed combination of two factors (between 16 and 255 levels). Thus $K=10$ and $p=786$, the model has $d=p+K=796$ parameters, and both AG and GS move in dimension $n+d = 79{,}944$.
Each chain is started at the prior means $\beta=0$ and $\tau_k=1$, with $a^{(k)}_j\sim\Nor(0,\tau_k^{-1})$ independently and $z$ drawn from its full conditional, and run for $N = 10^6$ iterations. We monitor $\theta_j$, $j\in[p]$, and the standard deviations $\sigma_k = \tau_k^{-1/2}$, $k\in[K]$. Since it does not require conditional conjugacy, NUTS targets the $d$-dimensional marginal posterior of $(\theta,\log\tau_1^{-1/2},\dots,\log\tau_K^{-1/2})$, i.e.\ it operates in a much lower-dimensional space ($d=796$) than GS and AG in this example.

Table~\ref{tab:applications} reports convergence times and ESS estimates and Figure~\ref{fig:applications_traces} (centre) shows a trace of the intercept, the slowest quantity for both GS and AG, started outside stationarity. 
GS does not reach convergence within the allocated computational budget ($\hat i_{1.01} > 8\times 10^6$, corresponding to more than 24 hours of computation), while AG reaches convergence in about 20 minutes. AG improves on NUTS on the median ESS value over $\theta$ by about 330 times per iteration and 75 times per second (see Table~\ref{tab:probit_voter_supp} in the appendix for more details), while the worst ESS values of the two samplers are comparable.

\subsubsection{Matrix factorisation on MovieLens}\label{sec:mf}

Let $y_i$, $i\in[n]$, be the rating given by user $j(i)\in[G_1]$ to item $j'(i)\in[G_2]$, each user-item pair being rated at most once. We consider the Bayesian matrix factorisation of rank $K$ with user and item biases
\begin{align}
y_i\mid\cdot&\sim\Nor\bigl(\mu+a_{j(i)}+b_{j'(i)}+u_{j(i)}^\transpose v_{j'(i)},\,\tau_0^{-1}\bigr),
 & u_j,v_{j'}&\sim\Nor\bigl(0,\tau_F^{-1}I_K\bigr), \label{eq:mf_1}
\end{align}
with $a_j\sim\Nor(0,\tau_a^{-1})$, $b_{j'}\sim\Nor(0,\tau_b^{-1})$ and flat uniform priors on $\mu$, $\tau_0^{-1/2}, \tau^{-1/2}_a,\tau^{-1/2}_b,\tau^{-1/2}_F$, where $u_j,v_{j'}\in\R^K$ are the factors of user $j$ and item $j'$.

We fit the Bayesian matrix factorisation model to the MovieLens 32M data \citep{harper2015movielens}, which contain $n=32{,}000{,}204$ discrete ratings from $0.5$ to $5$ in steps of $0.5$, given by $G_1=200{,}948$ users to $G_2=84{,}432$ movies.
We set the model's rank to $K=5$. The resulting samplers target a posterior distribution of dimension $d=1+(K+1)(G_1+G_2)+4=1{,}712{,}285$.

Each chain is started at $\mu=\bar y$, $\tau_0=\tau_a=\tau_b=\tau_F=1$, with the biases and the entries of the factors drawn from $\Nor(0,10^{-2})$, and run for $N= 4.5 \cdot 10^4$ iterations. We monitor $\mu$, the means $\bar a$ and $\bar b$ of the biases, $\bar u^\transpose\bar v$ with $\bar u$ and $\bar v$ the means of the user and movie factors, the root mean square $\|UV^\transpose\|_{\mathrm{rms}}=(G_1G_2)^{-1/2}\|UV^\transpose\|_F$ of the interaction over all user-movie pairs, where $U^\transpose = (u_1,u_2,\dots,u_{G_1})\in\R^{K\times G_1}$ and $V^{\transpose} = (v_1,\dots,v_{G_2})\in\R^{K\times G_2}$, and $\sigma_0,\sigma_a,\sigma_b,\sigma_F$. NUTS targets the joint posterior of $(\mu,a,b,U,V,\log\sigma_0,\log\sigma_a,\log\sigma_b,\log\sigma_F)$.

Table~\ref{tab:applications} reports convergence times and ESS estimates of AG ($\gamma = 0.1, h = \pi$) which is the only sampler converging within the burn-in period. GS converges only towards the end of the run, about 10 times later than AG, so that its ESS values cannot be estimated. In this example NUTS takes more than 30 hours for the warm-up (not counted in the computational budget) and selects small step sizes to control the acceptance rate, leading to slow mixing and failing to reach convergence within the allocated computational budget. Figure~\ref{fig:applications_traces} (right) shows a trace of $\mu$, the slowest quantity for both GS and AG, started  outside stationarity.

\subsubsection*{Acknowledgements}
{\ifdefined\JRSSBPageAudit\fontsize{12}{14.4}\else\fontsize{9.9}{11.88}\fi\selectfont
GZ and SG acknowledge support from the European Research Council (ERC), through the Starting grant ‘PrSc-HDBayLe’, project number 101076564. The authors also acknowledge the use of GPT-6 and Claude-5 to assist with code writing, proofreading, and exploring proof strategies. The authors retain full responsibility for the content of the paper.
\par}

\bibliographystyle{abbrvnat}
\bibliography{main}

\ifdefined\JRSSBPageAudit
  \appendix
\else
  \begin{appendices}
\fi
\section{Proofs of Section~\ref{sec:derivation}}
\subsection{Proof of Proposition~\ref{prop:local_error}}
The result follows from classical error analysis of Lie-Trotter and Strang splittings \citep{blanes2024splitting}. For two operators $F,L$, let $[F,L] = FL - LF$ be the commutator. Let $s = (1,2,\dots,d-1,d,d,d-1,\dots,1)$ be the ordered index vector of the palindromic scan in \eqref{eq:sweepdef}, so that $P^{\mathrm{S}}(h) = \prod_{k=1}^{2d} e^{\frac h2 \mathcal{L}_{s_k}}$ and $e^{h\sum_i \mathcal{L}_i} = e^{\frac h2\sum_{k=1}^{2d} \mathcal{L}_{s_k}}$. By expanding the semigroups (Baker-Campbell-Hausdorff formula),
    \begin{equation}
        P^{\mathrm{S}}(h) - e^{h \sum_i \mathcal{L}_i} = \frac{h^2}{8}\sum_{1 \le k < l \le 2d}[\mathcal{L}_{s_k}, \mathcal{L}_{s_l}] + \bigo(h^3).\label{eq:expansion_commutators}
    \end{equation}
    Since the scan is palindromic, $s_{2d+1-k} = s_k$ for $k=1,\dots,2d$. Hence the map $(k,l)\mapsto(2d+1-l,2d+1-k)$ is an involution of the pairs $k<l$ that changes the sign of the commutator, $[\mathcal{L}_{s_{2d+1-l}}, \mathcal{L}_{s_{2d+1-k}}] = [\mathcal{L}_{s_l}, \mathcal{L}_{s_k}] = -[\mathcal{L}_{s_k}, \mathcal{L}_{s_l}]$. All the commutators in \eqref{eq:expansion_commutators} thus cancel, proving the first result in Proposition~\ref{prop:local_error}. 
    Similar computations can be made for  $P^{\mathrm{D}}(h)$. However, composing the sliced updates \eqref{eq:sliced-uld-sde} through the one-way index order $(1,2,\dots,d)$ would leave an extra error term of order $h^2$ on the right-hand side of \eqref{eq:expansion_commutators}, since the double sum in \eqref{eq:expansion_commutators} would not simplify (unless the generators commute). This proves the third result in Proposition~\ref{prop:local_error}. Finally, a generator expansion gives
$
P^{\mathrm R}(h)-e^{h\mathcal L} = \frac{h^2}{2d}\sum_{i<j}(\mathcal L_i-\mathcal L_j)^2+\bigo(h^3),
$ proving the second result in Proposition~\ref{prop:local_error}.

\subsection{Proof of Proposition~\ref{prop:AG_invariance}}
Write $\mu = \pi \otimes \Nor(0,I_d)$. $P^{\mathrm{AG}}$ preserves $\mu$ if each $\bar{P}_i$ does so. By \eqref{eq:push_representation_before}, $\bar{P}_i$ leaves $(x_{-i},v_{-i})$ fixed and updates $(x_i,v_i)$ with $\bar{P}_i^{x_{-i}}$. Hence it suffices to show that $\bar{P}_i^{x_{-i}}$ preserves the conditional distribution of $(x_i,v_i)$ given $(x_{-i},v_{-i})$ under $\mu$, which is $(F^{-1}_{i,x_{-i}}\circ\Phi)_{\#}\Nor(0,I_2)$ by definition of $F_{i,x_{-i}}$. Since $K$ leaves $\Nor(0,I_2)$ invariant, \eqref{eq:push_representation} gives
\[
\bigl((F^{-1}_{i,x_{-i}}\circ\Phi)_{\#}\Nor(0,I_2)\bigr)\bar{P}_i^{x_{-i}}
=(F^{-1}_{i,x_{-i}}\circ\Phi)_{\#}\bigl(\Nor(0,I_2)K\bigr)
=(F^{-1}_{i,x_{-i}}\circ\Phi)_{\#}\Nor(0,I_2)\,,
\]
as desired.

\subsection{Proof of Proposition~\ref{prop:invariance_AGS_reparametrization}}
Fix $x \in \R^d$ and let $\tilde x = \phi(x)$ and $\tilde \pi = \phi_\# \pi$. Let $\tilde F_{i, \tilde x_{-i}}$ be the conditional CDF under $\tilde \pi$ and $\tilde{P}_i^{\tilde x_{-i}} = (\tilde F^{-1}_{i, \tilde x_{-i}} \circ \Phi)_{\#} K$. By \eqref{eq:push_representation}, $
P^{\mathrm{AG},\pi}
=
(\phi^{-1})_{\#}
P^{\mathrm{AG},\phi_{\#}\pi}$ holds if $(\phi^{-1})_{\#} \tilde{P}_i^{\tilde x_{-i}} = {\bar P}_i^{x_{-i}}$ for all $i$. By monotonicity of each $\phi_i$, we have that $F_{i, x_{-i}} = (\phi^{-1}_{i})_{\#} \tilde F_{i, \tilde x_{-i}}$. Thus 
$$(\phi^{-1})_{\#} \tilde{ P}_i^{\tilde x_{-i}} = (\phi^{-1})_{\#} (\tilde F^{-1}_{i, \tilde x_{-i}} \circ \Phi)_{\#} K = ( F^{-1}_{i,  x_{-i}} \circ \Phi)_{\#} K = {\bar P}_i^{x_{-i}}.$$

\section{Proofs of Section~\ref{sec:main_theorem}}\label{sec:proof_main}
\providecommand{\coronly}{\textcolor{orange!75!black}{\textbf{[Only for Corollary~\ref{cor:kappa-friction}.]}}}
\providecommand{\Hess}{\mathcal Q} 

\subsection{Proof of Proposition \ref{prop:autoregression_for_uld}}
We use the fact that, under Assumption~\ref{ass:Q}, in the coordinates $Z=[D^{1/2}(X-\mu);V]$, $P^{\mathrm{AG}}(h)$ is the transition kernel of the Gaussian autoregression
$Z_{n+1}|Z_n  = A_\gamma(h)Z_n+\xi_n$, where $\xi_n\sim\Nor\bigl(0,\Sigma-A_\gamma(h)\Sigma A_\gamma(h)^\transpose\bigr)$,
with $\Sigma=\diag(\bar Q^{-1},I_d)$. 
The argument to obtain the noise covariance is well-known and follows from the $\pi\otimes\Nor(0,I_d)= \Nor (0, \Sigma)$ invariance of $P^{\mathrm{AG}}(h)$ (Proposition~\ref{prop:AG_invariance}). Taking $Z_n\sim\Nor(0,\Sigma)$, so that $Z_{n+1}\sim\Nor(0,\Sigma)$, and computing covariances gives $\Sigma=A_\gamma(h)\Sigma A_\gamma(h)^\transpose+\operatorname{Cov}(\xi_n)$. The identity $\rho(P^{\mathrm{AG}}(h))=\rho(A_\gamma(h))$ is the classical result for Gaussian autoregressions \citep[Theorem~1]{roberts1997updating}.

To show $\rho(A_\gamma(h))<1$, write $A=A_\gamma(h)$ and $z=[y;v]$, and consider the energy
\[
 \mathcal H(z)=\tfrac12y^\transpose\bar Qy+\tfrac12|v|^2=\tfrac12|\Gamma z|^2,\qquad \Gamma=\diag(\bar Q^{1/2},I_d).
\]
Since $\bar Q_{ii}=1$, $M_i(t)$ is the time-$t$ flow of the linear ODE
$\dot y_i=v_i,\ \dot v_i=-(\bar Qy)_i-\gamma v_i$,
with all other coordinates of $z$ held fixed. Along this flow,
\[
 \tfrac{\dd}{\dd t}\mathcal H(z)=(\bar Qy)_i\,\dot y_i+v_i\,\dot v_i=-\gamma v_i^2\le0.
\]
Hence each factor of $A$ does not increase $\mathcal H$, and $\mathcal H(Az)\le\mathcal H(z)$. Suppose that $\mathcal H(Az)=\mathcal H(z)$. Then $\mathcal H$ is constant along each of the $2d-1$ flows and $v_i = 0$ for every $i$. This forces $\dot v_i=0$ and $(\bar Qy)_i=0$, and leaves the state unchanged. Now, since $\bar Q\succ0$, this also gives $y=0$ and $z=0$. Thus $\mathcal H(Az)<\mathcal H(z)$ for every $z\ne0$. By continuity and compactness of $\{\mathcal H=1\}$, $q=\max_{\mathcal H(z)=1}\mathcal H(Az)<1$, that is, $\|\Gamma A\Gamma^{-1}\|=\sqrt q<1$. Since $\Gamma A\Gamma^{-1}$ is similar to $A$, $\rho(A)\le\sqrt q<1$.
\subsection{Proof of Lemma \ref{lem:det-bound}}
By \eqref{eq:M_i} and Sylvester's determinant identity, $\det M_i(t)=\det\bigl(I_2+(E_t-I_2)J_i^\transpose\diag(\bar Q,I_d)J_i\bigr)=\det E_t=e^{-\gamma t}$. Each coordinate is updated for a total time $h$ in one sweep, so $\det A_\gamma(h)=e^{-\gamma hd}$. Since $A_\gamma(h)$ is $2d$-dimensional,
$\rho(A_\gamma(h))\ge|\det A_\gamma(h)|^{1/(2d)}=e^{-\gamma h/2}$. The claim follows from $1-e^{-x}\le x$.

\subsection{\texorpdfstring{Proof of Theorem~\ref{thm:main}}{Proof of the main theorem}}

We prove the following sharper but more implicit version of Theorem~\ref{thm:main}.
\begin{theorem}\label{thm:main-theta}
Suppose Assumption~\ref{ass:Q} holds and choose
\begin{equation}\label{eq:tuning-theta}
 \gamma=2\sqrt m,\qquad
 0<h\le\frac1{10\sqrt{\theta_+}},
\end{equation}
where $\theta_+=\max\{1,\|L(\bar Q)\|\}$ and $L(\bar Q)$ is the strictly lower triangular part of $\bar Q$. Then
\begin{equation}\label{eq:main-theta}
 \frac1{h\sqrt m}\le T_{rel}(P^{\mathrm{AG}}(h))\le\frac{20}{9h\sqrt m}.
\end{equation}
In particular, $h=(10\sqrt{\theta_+})^{-1}$ gives $T_{rel}(P^{\mathrm{AG}}(h))\le\frac{200}9\sqrt{\theta_+/m}$.
\end{theorem}
Theorem~\ref{thm:main} follows from Theorem~\ref{thm:main-theta} and the following classical bound \citep[Proposition 1.1]{kwapien1970main}.
\begin{lemma}\label{lem:theta}
      Under Assumption~\ref{ass:Q}, $\theta_+\le b_d\ell$, with $b_d=\max\{1,\lceil\log_2d\rceil\}$.
\end{lemma}
Indeed, $\theta_+\le b_d\ell$ and the condition \eqref{eq:tuning} imply \eqref{eq:tuning-theta}. 
Note, however, that at the largest admissible step size the bound in Theorem~\ref{thm:main-theta} scales as $\sqrt{\theta_+/m}$, which does not necessarily pay the extra logarithmic factor $b_d$, as pointed out in Remark \ref{rmk:range_h}.

\subsubsection{Outline of the proof}

\paragraph{The Cayley modified generator.}
By Proposition~\ref{prop:autoregression_for_uld}, $\rho(P^{\mathrm{AG}}(h))=\rho(A_h)$ with $A_h=A_\gamma(h)$, so the noise plays no role. We use the Cayley modified generator $C_h=h^{-1}\cay(A_h)$ of \eqref{eq:cayley_transform}, with $\cay(X)=2(X-I)(X+I)^{-1}$ for $-1\notin\spec(X)$, and two elementary properties of $\cay$:
\begin{enumerate}[label=(C\arabic*),leftmargin=3em]
\item\label{cay:spectrum} $X=\bigl(I+\frac12\cay(X)\bigr)\bigl(I-\frac12\cay(X)\bigr)^{-1}$, hence $\spec(\cay(X))=\{2\frac{\mu-1}{\mu+1}:\mu\in\spec(X)\}$;
\item\label{cay:inverse-shift} if also $1\notin\spec(X)$, then $\cay(X)^{-1}=(X-I)^{-1}+\frac12I$.
\end{enumerate}

Property \ref{cay:spectrum} gives the correspondence between $\spec(A_h)$ and $\spec(C_h)$.
In particular, it implies
\begin{equation}\label{eq:mu-from-lambda}
 1-|\mu|^2=\frac{-2h\Repart\lambda}{|1-\frac h2\lambda|^2}\,,
\end{equation}
so that a decay rate $-\Repart\lambda$ of the linear dynamics $\dot z=C_hz$ gives a contraction $1-|\mu|$ of the sweep. 
If $A_h$ were an exact flow $e^{hY}$, then $C_h=Y+\bigo(h^2)$.

\paragraph{Steps of the proof.}
The lower bound in \eqref{eq:main-theta} is Lemma~\ref{lem:det-bound}. For the upper bound we show that $-\Repart\lambda\ge\frac35\sqrt m$ for every $\lambda\in\spec(C_h)$, in four steps.
\begin{enumerate}[label=(\arabic*)]
\item \emph{Exact form of $C_h$} (Lemmas~\ref{lem:cayley-midpoint}, \ref{lem:local-midpoint} and~\ref{lem:palindrome-identity}). We derive a closed formula $C_h=\mathcal W^{-1}\diag(\bar Q,I)$, with $\mathcal W$ an explicit position-velocity block matrix, by writing an increment-midpoint identity for the whole sweep, which characterises $C_h$ by Lemma~\ref{lem:cayley-midpoint}. It is assembled from the corresponding identities for the single coordinate updates.
\item \emph{Reduction to a scalar oscillator} (Lemma~\ref{lem:cayley_coefficients}(a)). Every $\lambda\in\spec(C_h)$ solves $a\lambda^2+b\lambda+c=0$, where $a$, $b$ are Rayleigh quotients of an effective mass, an effective friction and $c=x^*\bar Qx$.
\item \emph{Closeness to ULD} (Lemma~\ref{lem:global-bounds} and Lemma~\ref{lem:cayley_coefficients}(b)). If $h^2\theta_+\le\frac1{100}$, then $a$ and $b/\gamma$ lie in $[\frac9{10},\frac{11}{10}]$ and $c\in[m,\ell]$, which approximates, up to $10\%$, the ULD oscillator $\lambda^2+\gamma\lambda+c=0$.
\item \emph{Decay and contraction} (Lemma~\ref{lem:oscillator-contraction}). With $\gamma=2\sqrt m$, every such root satisfies $-\Repart\lambda\ge\frac35\sqrt m$ and $h^2|\lambda|^2\le\frac3{50}$, and \eqref{eq:mu-from-lambda} gives $1-|\mu|\ge\frac9{20}h\sqrt m$ for every $\mu\in\spec(A_h)$.
\end{enumerate}
Steps~1 and~2 are exact identities, valid for all $0<\gamma\le2$ and $0<h\le1$. The step size condition enters only in Step~3, and the critical friction $\gamma=2\sqrt m$ only in Step~4.

\subsubsection{Notation}

We work in the Jacobi-normalised coordinates $z=[y;v]\in\R^{2d}$ of Proposition~\ref{prop:autoregression_for_uld}, where $\bar Q$ has unit diagonal and $mI\preceq\bar Q\preceq\ell I$. We write $\Hess=\diag(\bar Q,I)$ for the Hessian of the energy $\frac12z^\transpose\Hess z$, and $w_{[i]}=[w^y_i;w^v_i]\in\mathbb C^2$ for the position-velocity pair of coordinate $i$ of $w\in\mathbb C^{2d}$.

With $\tau=h/2$, the sweep matrix is
\begin{equation}\label{eq:sweep-product}
 A_h=e^{\tau G_1}\cdots e^{\tau G_{d-1}}\,e^{hG_d}\,e^{\tau G_{d-1}}\cdots e^{\tau G_1}.
\end{equation}
Note that $e^{tG_i}=M_i(t)$ in \eqref{eq:M_i}, since $\bar Q$ has unit diagonal. The vector $G_iz$ has pair $i$ equal to $F(\Hess z)_{[i]}$, with 
\[
 F=\begin{pmatrix}0&1\\-1&-\gamma\end{pmatrix},
\] 
and all other pairs equal to zero.

Finally, let $T=L(\bar Q)+\frac12I$. The unit diagonal of $\bar Q$ gives
\begin{equation}\label{eq:unit-diagonal-facts}
 \begin{gathered}
 \bar Q=T+T^\transpose,\qquad
 m\le1\le\ell,\qquad
 \|\bar Q\|\le3\theta_+,\qquad
 \|T\|\le\tfrac32\theta_+.
 \end{gathered}
\end{equation}

\subsubsection{Derivation of the Cayley transform}

\begin{lemma}[Cayley transform as an exact midpoint generator]\label{lem:cayley-midpoint}
Let $X,C\in\R^{2d\times2d}$ with $-1\notin\spec(X)$, and let $h>0$. The increment-midpoint identity 
\begin{equation}\label{eq:midpoint-identity}
 \frac{z_1-z_0}{h}=C\,\frac{z_1+z_0}{2},\qquad z_1=Xz_0,
\end{equation}
holds for every $z_0\in\R^{2d}$ if and only if $C=h^{-1}\cay(X)$.
\end{lemma}
\begin{proof}
For a given $z_0$, \eqref{eq:midpoint-identity} reads $(X-I)z_0=\frac h2C(X+I)z_0$. This holds for every $z_0$ if and only if $X-I=\frac h2C(X+I)$, that is, $C=\frac2h(X-I)(X+I)^{-1}=h^{-1}\cay(X)$.
\end{proof}

Lemma~\ref{lem:cayley-midpoint} dictates the strategy of the next two lemmas. We never multiply the coordinate-update matrices $e^{\tau G_i}$. Instead, we derive, for an arbitrary initial state, a linear equation relating the total increment of the sweep to the midpoint of its initial and final states. 

\begin{lemma}[Local Cayley generator of one coordinate update]
\label{lem:local-midpoint}
Let $0<\gamma\le2$ and $0<\tau\le\frac12$, let $F$ be as in \eqref{eq:sweep-product}, and let $E_\tau=e^{\tau F}$. Then $\pm1\notin\spec(E_\tau)$, so the \emph{local Cayley generator}
\[
 \widehat F=\frac1\tau\cay(E_\tau)=\frac2\tau(E_\tau-I)(E_\tau+I)^{-1}
\]
is well defined. Let $\omega=\sqrt{1-\gamma^2/4}$, $\vartheta=\omega\tau$, $\eta=\gamma\tau/2$ and $k=\cosh\eta+\cos\vartheta$. Then
\begin{equation}\label{eq:local-coefficients}
 \widehat F=\alpha F-\beta I
 =\begin{pmatrix}-\beta&\alpha\\-\alpha&-r\end{pmatrix},
 \qquad r=\gamma\alpha+\beta,
\end{equation}
where
\begin{equation}\label{eq:explicit-alpha-beta}
 \alpha=\frac{2}{k}\frac{\sin\vartheta}{\vartheta}>0,\qquad
 \beta=\frac{\gamma}{k}
             \left(\frac{\sinh\eta}{\eta}-\frac{\sin\vartheta}{\vartheta}\right)\ge0 ,
\end{equation}
(with $\sin\vartheta/\vartheta=1$, when $\gamma=2$). Finally, we denote $\delta=\det\widehat F=\alpha^2+\beta r>0$.
\end{lemma}
\begin{proof}
The matrix $K=F+\frac\gamma2I$ satisfies $K^2=-\omega^2I$. Hence, using $\sin(\omega\tau)/\omega=\tau\sin\vartheta/\vartheta$,
\[
 E_\tau=e^{-\eta}e^{\tau K}=e^{-\eta}\bigl[\cos\vartheta\,I+s_\vartheta K\bigr],\qquad s_\vartheta=\tau\frac{\sin\vartheta}{\vartheta}.
\]
The eigenvalues of $E_\tau$ are $e^{-\eta\pm i\vartheta}$, of modulus $e^{-\eta}<1$, so $\pm1\notin\spec(E_\tau)$. Next, use $(pI+qK)^{-1}=(pI-qK)/(p^2+q^2\omega^2)$ for $p\ne0$, together with $\omega^2s_\vartheta^2=\sin^2\vartheta$; a direct computation gives
\[
 (E_\tau-I)(E_\tau+I)^{-1}=\frac{s_\vartheta K-\sinh\eta\,I}{k}.
\]
Multiplying by $2/\tau$ and substituting $K=F+\frac\gamma2I$ and $\gamma\tau/2=\eta$ gives \eqref{eq:local-coefficients} with $\alpha,\beta$ as in \eqref{eq:explicit-alpha-beta}. Since $\vartheta,\eta\le\tau\le\frac12$, we have $k>0$, $\sin\vartheta/\vartheta>0$ and $\sinh\eta/\eta\ge1\ge\sin\vartheta/\vartheta$, so $\alpha>0$ and $\beta\ge0$. Finally, $\det(\alpha F-\beta I)=\beta(\gamma\alpha+\beta)+\alpha^2$.
\end{proof}

As an asymptotic interpretation, $\alpha=1+\bigo(\tau^2)$ and $\beta=\bigo(\gamma\tau^2)$, so $\widehat F=F+\bigo(\tau^2)$. This is made quantitative in Lemma~\ref{lem:global-bounds}.

\begin{lemma}[Exact modified generator of one palindromic sweep]
\label{lem:palindrome-identity}
Let $0<\gamma\le2$ and $0<h\le1$, set $\tau=h/2$, let $\alpha,\beta,r,\delta$ be as in Lemma~\ref{lem:local-midpoint}, and define
\[
 \mathcal T=\diag\bigl(T,\tfrac12I\bigr),\qquad
 \widehat{\mathcal F}=\begin{pmatrix}-\beta I&\alpha I\\-\alpha I&-rI\end{pmatrix}, \qquad
 \mathcal W=\widehat{\mathcal F}^{-1}+\tau^2\mathcal T\widehat{\mathcal F}\mathcal T^\transpose.
\]
Then $\mathcal W$ is invertible, and
\begin{equation*}
 C_h=\mathcal W^{-1}\Hess,\qquad
 \mathcal W=\begin{pmatrix}-D&-H\\H^\transpose&-fI\end{pmatrix},
\end{equation*}
where
\begin{equation}\label{eq:N-blocks}
 D=\frac r\delta I+\tau^2\beta TT^\transpose,\qquad
 H=\frac\alpha\delta I-\frac{\tau^2\alpha}{2}T,\qquad
 f=\frac\beta\delta+\frac{\tau^2r}{4}.
\end{equation}
Moreover, $H$ is lower triangular with diagonal entries $\alpha(\frac1\delta-\frac{\tau^2}4)>0$, hence invertible.
\end{lemma}
\begin{proof}
To identify the Cayley modified generator, it is enough to derive, for every initial state, an equation expressing the total increment of the sweep as a linear function of the initial-final midpoint. We therefore work directly with the increments of the forward and backward half-sweeps. Let $z_0$ be the state before the forward half-sweep (coordinates $1,\dots,d$, each for time $\tau$), $z_1$ the state between the two half-sweeps, and $z_2=A_hz_0$ the state after the backward half-sweep (coordinates $d,\dots,1$, each for time $\tau$). Write
\[
 \Delta_1=z_1-z_0,\qquad\Delta_2=z_2-z_1,\qquad\Delta=\Delta_1+\Delta_2=z_2-z_0.
\]

\emph{Step 1: one coordinate update.} Since $\bar Q_{ii}=1$, the update $z'=e^{\tau G_i}z$ of coordinate $i$ in \eqref{eq:M_i} can be written as
\[
 z'_{[i]}-z_{[i]}=(E_\tau-I)\,(\Hess z)_{[i]},
\]
where $(\Hess z)_{[i]}=[(\bar Qy)_i;v_i]$ is the gradient of the energy with respect to $[y_i;v_i]$; the other pairs do not move.

\emph{Step 2: the gradient seen by coordinate $i$.} In the forward half-sweep, when coordinate $i$ starts its update, the pairs $j<i$ have already moved by $(\Delta_1)_{[j]}$, while the pairs $j\ge i$ are still at their initial values. The only entries of $\Hess=\diag(\bar Q,I)$ coupling pair $i$ to other pairs are the off-diagonal entries of $\bar Q$, and those coupling it to earlier pairs form $L(\bar Q)$. Hence the gradient seen by coordinate $i$ is
\[
 (\Hess z_0)_{[i]}+\bigl(\diag\bigl(L(\bar Q),0\bigr)\Delta_1\bigr)_{[i]}.
\]
Using $\diag\bigl(L(\bar Q),0\bigr) =\mathcal T-\tfrac12I$ and Step~1, we have
\[
(E_\tau-I)^{-1}(\Delta_1)_{[i]}=(\Hess z_0)_{[i]}+((\mathcal T-\frac12I)\Delta_1)_{[i]}.\]

\emph{Step 3: midpoint form.} Add $\frac12(\Delta_1)_{[i]}$ to both sides. By \ref{cay:inverse-shift} and Lemma~\ref{lem:local-midpoint}, $(E_\tau-I)^{-1}+\frac12I=\cay(E_\tau)^{-1}=(\tau\widehat F)^{-1}$, so
\[
 (\Delta_1)_{[i]}=\tau\widehat F\bigl(\Hess z_0+\mathcal T\Delta_1\bigr)_{[i]}.
\]
Using $\bar Q_{ii}=1$ once more, $(\Hess z_0+\mathcal T\Delta_1)_{[i]}$ is the energy gradient at the state in which the pairs $j<i$ have completed their move and pair $i$ is halfway through its own.

\emph{Step 4: stacking.} The matrix $\widehat F$ acts in the same way on every pair, and in block form this action is $\widehat{\mathcal F}$, which is invertible because each of its $2\times2$ blocks has determinant $\delta>0$. Stacking Step~3 over $i\in[d]$, and repeating Steps~1-3 for the backward half-sweep, in which coordinate $i$ sees the already-moved pairs $j>i$ through $\diag(L(\bar Q)^\transpose,0)$, gives
\begin{equation}\label{eq:half-increments}
 \begin{aligned}
 \widehat{\mathcal F}^{-1}\Delta_1&=\tau(\Hess z_0+\mathcal T\Delta_1),\\
 \widehat{\mathcal F}^{-1}\Delta_2&=\tau(\Hess z_1+\mathcal T^\transpose\Delta_2).
 \end{aligned}
\end{equation}

\emph{Step 5: forward-backward symmetry.} By definition,
\begin{equation}\label{eq:T-symmetry}
 \mathcal T+\mathcal T^\transpose=\diag(\bar Q,I)=\Hess .
\end{equation}
Subtracting the two equations in \eqref{eq:half-increments}, and using $z_1-z_0=\Delta_1$ and $\Hess-\mathcal T=\mathcal T^\transpose$,
\[
 \widehat{\mathcal F}^{-1}(\Delta_2-\Delta_1)
 =\tau\bigl(\Hess\Delta_1-\mathcal T\Delta_1+\mathcal T^\transpose\Delta_2\bigr)
 =\tau\mathcal T^\transpose(\Delta_1+\Delta_2),
 \qquad\text{that is,}\qquad
 \Delta_2-\Delta_1=\tau\widehat{\mathcal F}\mathcal T^\transpose\Delta.
\]
Adding them instead, and using successively $z_1=z_0+\Delta_1$, \eqref{eq:T-symmetry}, $2z_0+\Delta=z_0+z_2$ and the difference just computed,
\[
 \begin{aligned}
 \widehat{\mathcal F}^{-1}\Delta
 &=\tau\bigl(2\Hess z_0+\Hess\Delta_1+\mathcal T\Delta_1+\mathcal T^\transpose\Delta_2\bigr)\\
 &=\tau\bigl(2\Hess z_0+(\mathcal T+\mathcal T^\transpose)(\Delta_1+\Delta_2)-\mathcal T(\Delta_2-\Delta_1)\bigr)\\
 &=\tau\Hess(z_0+z_2)-\tau\mathcal T(\Delta_2-\Delta_1)\\
 &=\tau\Hess(z_0+z_2)-\tau^2\mathcal T\widehat{\mathcal F}\mathcal T^\transpose\Delta.
 \end{aligned}
\]
Moving the last term to the left-hand side,
\begin{equation}\label{eq:N-identity}
 \mathcal W(z_2-z_0)=\tau\Hess(z_2+z_0).
\end{equation}

\emph{Step 6: identification of the Cayley modified generator.} Since $z_2=A_hz_0$, \eqref{eq:N-identity} is an increment-midpoint identity valid for every initial state, so Lemma~\ref{lem:cayley-midpoint} (with $X=A_h$) identifies $C_h=h^{-1}\cay(A_h)=\mathcal W^{-1}\Hess$. Everything is well defined since $\rho(A_h)<1$.

\emph{Step 7: block structure.} Since $\widehat{F}$ has determinant $\delta$,
\[
 \widehat{\mathcal F}^{-1}=\frac1\delta\begin{pmatrix}-rI&-\alpha I\\\alpha I&-\beta I\end{pmatrix},
 \qquad
 \mathcal T\widehat{\mathcal F}\mathcal T^\transpose=\begin{pmatrix}-\beta TT^\transpose&\frac\alpha2T\\-\frac\alpha2T^\transpose&-\frac r4I\end{pmatrix},
\]
which gives \eqref{eq:N-blocks}. The matrix $H$ is lower triangular because $T$ is, and its diagonal entries are $\alpha \left(\frac1\delta-\frac{\tau^2}4\right)$ because $T_{ii}=\frac12$. To see that they are positive, note that $\vartheta,\eta\le\tau\le\frac12$ in \eqref{eq:explicit-alpha-beta}.
Hence $\alpha\le2/k<2$ and $\beta<\gamma\le2$, so $r<6$ and $\delta=\alpha^2+\beta r<16\le4/\tau^2$.
\end{proof}

Lemma~\ref{lem:palindrome-identity} gives the exact form for one sweep of the implicit-midpoint step of size $h$ for the modified linear dynamics $\dot z=C_hz=\mathcal W^{-1}\Hess z$, which approximates the ULD $\dot z=Gz$, where $G=\sum_iG_i=\mathcal F\Hess$ and $\mathcal F$ acts as $F$ on every pair.
As an asymptotic interpretation, $\alpha,\delta=1+\bigo(\tau^2)$ and $\beta=\bigo(\gamma\tau^2)$, so that $\mathcal W=\mathcal F^{-1}+\bigo(h^2\theta_+)$ and $C_h=G+\bigo(h^2\theta_+)$; Lemma~\ref{lem:global-bounds} makes this quantitative.

\subsubsection{Connection to a damped oscillator}

\begin{lemma}[Damped-oscillator equation for a structured Cayley generator]
\label{lem:cayley_coefficients}
Let
\[
 \mathcal W=\begin{pmatrix}-D&-H\\H^\transpose&-fI\end{pmatrix}
\]
be invertible, with $D\in\R^{d\times d}$ symmetric, $H\in\R^{d\times d}$ invertible and $f\in\R$. Put
\begin{equation}\label{eq:quadratic-matrices}
 \mathcal M=HH^\transpose+fD,\qquad \mathcal R=D+f\bar Q.
\end{equation}
\begin{enumerate}[label=(\alph*)]
\item (Exact reduction.) For every eigenvalue $\lambda$ of $\mathcal W^{-1}\Hess$ there is $x\in\mathbb C^d$ with $|x|=1$ such that $\bigl(\lambda^2\mathcal M+\lambda\mathcal R+\bar Q\bigr)x=0$, and therefore
\begin{equation}\label{eq:scalar-quadratic}
 a\lambda^2+b\lambda+c=0,\qquad
 a=x^*\mathcal Mx,\quad b=x^*\mathcal Rx,\quad c=x^*\bar Qx,
\end{equation}
with $a,b,c\in\R$.
\item (Closeness to ULD.) If, for some $\gamma>0$,
\begin{equation}\label{eq:sufficient-conditions}
 \|\mathcal M-I\|\le\frac1{10},\qquad
 \Bigl\|\frac{\mathcal R}{\gamma}-I\Bigr\|\le\frac1{10},\qquad
 mI\preceq\bar Q\preceq\ell I,
\end{equation}
then
\begin{equation}\label{eq:scalar-quadratic-bounds}
 \frac9{10}\le a\le\frac{11}{10},\qquad
 \frac9{10}\gamma\le b\le\frac{11}{10}\gamma,\qquad
 m\le c\le\ell.
\end{equation}
\end{enumerate}
\end{lemma}
\begin{proof}
(a) Let $[x;v]$ be an eigenvector of $\mathcal W^{-1}\Hess$ with eigenvalue $\lambda$; then $\lambda\ne0$, because $\mathcal W^{-1}\Hess$ is invertible. The equation $\mathcal W^{-1}\Hess[x;v]=\lambda[x;v]$ is equivalent to $\Hess[x;v]=\lambda\mathcal W[x;v]$, that is, to the position-velocity block system
\begin{equation*}
 (\bar Q+\lambda D)x=-\lambda Hv,\qquad
 (1+f\lambda)v=\lambda H^\transpose x.
\end{equation*}
Here $x\ne0$: otherwise $\lambda Hv=0$, so $v=0$ because $H$ is invertible, and $[x;v]=0$. We can obtain the velocity from the second equation and substitute it into the first; this gives $(1+f\lambda)(\bar Q+\lambda D)x=-\lambda^2HH^\transpose x$, which rearranges to
\begin{equation*}
 \bigl[\lambda^2\mathcal M+\lambda\mathcal R+\bar Q\bigr]x=0.
\end{equation*}
Normalise $|x|=1$ and multiply by $x^*$ to obtain \eqref{eq:scalar-quadratic}; $a$, $b$ and $c$ are real because $\mathcal M$, $\mathcal R$ and $\bar Q$ are real symmetric. 

(b) Since $|x|=1$, we have $|a-1|\le\|\mathcal M-I\|$, $|b/\gamma-1|\le\|\mathcal R/\gamma-I\|$ and $m\le x^*\bar Qx\le\ell$.
\end{proof}

The next lemma shows that the perturbation inequalities \eqref{eq:sufficient-conditions} hold.

\begin{lemma}[Local Cayley bounds imply global modified-generator bounds]
\label{lem:global-bounds}
Let $0<\gamma\le2$ and $h>0$ with $\varepsilon=h^2\theta_+\le\frac1{100}$, and set $\tau=h/2$. Let $\alpha,\beta,r,\delta$ be as in Lemma~\ref{lem:local-midpoint}, $D,H,f$ as in Lemma~\ref{lem:palindrome-identity}, and $\mathcal M,\mathcal R$ as in Lemma~\ref{lem:cayley_coefficients}. Then 
the following hold.
\begin{enumerate}[label=(\roman*)]
\item (Local Cayley coefficients.)
\begin{equation}\label{eq:local-inverse-bounds}
 \delta\ge\frac78,\qquad
 \left|\frac\alpha\delta-1\right|\le6\tau^2,\qquad
 0\le\frac\beta\delta\le2\gamma\tau^2, \qquad
 \left|\frac r\delta-\gamma\right|\le7\gamma\tau^2.
\end{equation}
\item (Palindromic block bounds.)
\begin{equation*}
 \Bigl\|\frac D\gamma-I\Bigr\|\le2\varepsilon,\qquad
 \|H-I\|\le2\varepsilon,\qquad
 0\le f\le\gamma h^2.
\end{equation*}
\item (Effective mass and friction.)
\begin{equation*}
 \|\mathcal M-I\|<\frac1{10},\qquad
 \Bigl\|\frac{\mathcal R}{\gamma}-I\Bigr\|<\frac1{10}.
\end{equation*}
\end{enumerate}
\end{lemma}
\begin{proof}
Since $\theta_+\ge1$, we have $h^2\le\varepsilon\le\frac1{100}$, hence $h\le\frac1{10}$, $\tau\le\frac1{20}$ and $\tau^2\le\varepsilon/4$. In particular, Lemmas~\ref{lem:local-midpoint} and~\ref{lem:palindrome-identity} apply.

(i) For $0\le t\le\frac12$ we use the elementary bounds
\[
 1-t^2/6\le\sin t/t\le1,\quad
 1\le\sinh t/t\le1+t^2/5,\quad
 1-t^2/2\le\cos t\le1,\quad 1\le\cosh t\le1+t^2.
\]
With $\vartheta,\eta,k$ from Lemma~\ref{lem:local-midpoint}, which satisfy $\vartheta^2+\eta^2=\tau^2$, they give $k\ge\frac32$ and
\[
 |\alpha-1|=\frac{|2\sin\vartheta/\vartheta-k|}{k}\le\frac{\vartheta^2/3+\eta^2+\vartheta^2/2}{k}\le\tau^2,
 \qquad
 0\le\beta\le\frac{\gamma(\eta^2/5+\vartheta^2/6)}{k}\le\frac{2}{15}\gamma\tau^2.
\]
Hence $|r-\gamma|\le\gamma|\alpha-1|+\beta\le2\gamma\tau^2$ and $r\le\gamma(1+2\tau^2)$, so, as $\gamma\le2$ and $\tau^2\le\frac1{16}$, $\beta r\le\frac8{15}(1+2\tau^2)\tau^2\le\frac35\tau^2$. Therefore $|\delta-1|\le|\alpha^2-1|+\beta r\le(2+\tau^2)\tau^2+\frac35\tau^2\le4\tau^2$, while $\delta\ge\alpha^2\ge(1-\tau^2)^2\ge\frac78$. Writing
\[
 \frac\alpha\delta-1=\frac{(\alpha-1)+(1-\delta)}\delta,\qquad
 \frac\beta\delta\le\frac87\cdot\frac2{15}\gamma\tau^2,
 \qquad
 \frac r\delta-\gamma=\frac{(r-\gamma)+\gamma(1-\delta)}\delta,
\]
and using $\delta\ge\frac78$, we obtain \eqref{eq:local-inverse-bounds}.

(ii) By \eqref{eq:unit-diagonal-facts}, $\|T\|\le\frac32\theta_+$, so $\tau^2\|T\|\le\frac38\varepsilon$ and $\tau^4\|T\|^2\le\frac9{64}\varepsilon^2$. Inserting (i) into \eqref{eq:N-blocks}, together with $\beta/\gamma\le\tau^2$ and $\alpha\le2$ from its proof,
\[
 \begin{aligned}
 \Bigl\|\frac D\gamma-I\Bigr\|&\le\Bigl|\frac{r}{\gamma\delta}-1\Bigr|+\tau^2\frac\beta\gamma\|T\|^2\le7\tau^2+\tau^4\|T\|^2
       \le\tfrac74\varepsilon+\tfrac9{64}\varepsilon^2
       \le2\varepsilon,\\
 \|H-I\|&\le\Bigl|\frac\alpha\delta-1\Bigr|+\frac{\tau^2\alpha}2\|T\|\le6\tau^2+\tau^2\|T\|
       \le\tfrac32\varepsilon+\tfrac38\varepsilon\le2\varepsilon,\\
 0\le f&\le2\gamma\tau^2+\tfrac{\tau^2}{4}\gamma(1+2\tau^2)
       \le3\gamma\tau^2\le\gamma h^2.
 \end{aligned}
\]

(iii) We use $HH^\transpose-I=(H-I)(H-I)^\transpose+(H-I)+(H-I)^\transpose$, $\|D\|\le\gamma(1+2\varepsilon)$, $\gamma\le2$, $h^2\le\varepsilon$ and $\|\bar Q\|\le3\theta_+$ from \eqref{eq:unit-diagonal-facts}:
\[
 \begin{aligned}
 \|\mathcal M-I\|
 &\le2\|H-I\|+\|H-I\|^2+f\|D\|
 \le4\varepsilon+4\varepsilon^2+4\varepsilon(1+2\varepsilon)
 <\tfrac1{10},\\
 \Bigl\|\frac{\mathcal R}{\gamma}-I\Bigr\|
 &\le\Bigl\|\frac D\gamma-I\Bigr\|+\frac f\gamma\|\bar Q\|
 \le2\varepsilon+3h^2\theta_+=5\varepsilon<\tfrac1{10}.
 \end{aligned}
\]
\end{proof}

In short, $\mathcal M=I+\bigo(h^2\theta_+)$ and $\mathcal R=\gamma I+\bigo(\gamma h^2\theta_+)$: the modified dynamics is a ULD whose mass and friction are perturbed at relative order $h^2\theta_+$.

\subsubsection{From oscillator decay to contraction of the sweep}

\begin{lemma}[From modified-oscillator decay to contraction of the sweep]
\label{lem:oscillator-contraction}
Let $0<m\le\ell$, $\gamma=2\sqrt m$, and $h>0$ with $h^2m\le\frac1{100}$ and $h^2\ell\le\frac3{100}$. Let $\lambda\in\mathbb C$ be a root of $a\lambda^2+b\lambda+c=0$, where $a,b,c$ satisfy \eqref{eq:scalar-quadratic-bounds}. Then
\begin{equation}\label{eq:mode-decay}
 -\Repart\lambda\ge\frac35\sqrt m,\qquad h^2|\lambda|^2\le\frac3{50},
\end{equation}
and $\mu=(1+\frac h2\lambda)/(1-\frac h2\lambda)$ satisfies
\begin{equation*}
 1-|\mu|\ge\frac9{20}h\sqrt m.
\end{equation*}
\end{lemma}
\begin{proof}
With $\gamma=2\sqrt m$, \eqref{eq:scalar-quadratic-bounds} reads
\[
 \frac9{10}\le a\le\frac{11}{10},\qquad
 \frac95\sqrt m\le b\le\frac{11}5\sqrt m,\qquad m\le c\le\ell.
\]

\emph{Nonreal roots.} For a nonreal conjugate pair, $-\Repart\lambda=b/(2a)\ge\frac9{11}\sqrt m$ and $h^2|\lambda|^2=h^2c/a\le\frac{10}9h^2\ell\le\frac1{30}$.

\emph{Real roots.} Both roots are negative, since $a,b,c>0$. Their moduli add up to $b/a$, so each is at most $b/a\le\frac{22}9\sqrt m$, and $h^2|\lambda|^2\le\frac{484}{81}h^2m\le\frac3{50}$. For the lower bound, the root closest to zero has modulus
\[
 |\lambda_{+}| = \left|\frac{-b + \sqrt{b ^2 - 4ac}}{2a}\right|=\frac{2c}{b+\sqrt{b^2-4ac}}.
\]
On the region $\{b^2\ge4ac\}$, $|\lambda_{+}|$ decreases as $a$ and $c$ decrease and $b$ increases, which keeps $b^2\ge4ac$. Hence its minimum is attained at $a=\frac9{10}$, $b=\frac{11}5\sqrt m$, $c=m$, which gives
\[
 |\lambda_{+}|=\frac{10\sqrt m}{11+\sqrt{31}}\ge\frac35\sqrt m.
\]

\emph{Transfer to the sweep.} By \eqref{eq:mode-decay}, $\Repart\lambda<0$, so $|\mu|<1$, and $|1-\frac h2\lambda|^2\le(1+\frac h2|\lambda|)^2\le(1+\frac12\sqrt{3/50})^2\le\frac43$. The identity \eqref{eq:mu-from-lambda} then gives
\[
 1-|\mu|^2=\frac{-2h\Repart\lambda}{|1-\frac h2\lambda|^2}\ge\frac34\cdot2h\cdot\frac35\sqrt m=\frac9{10}h\sqrt m,
\]
and $1-|\mu|\ge\frac12(1-|\mu|^2)\ge\frac9{20}h\sqrt m$.
\end{proof}

\begin{proof}[Proof of Theorem~\ref{thm:main-theta}]
Since $\rho(P^{\mathrm{AG}}(h))=\rho(A_h)$, the bounds in \eqref{eq:main-theta} are equivalent to $\frac9{20}h\sqrt m\le1-\rho(A_h)\le h\sqrt m$.

\emph{Lower bound.} Lemma~\ref{lem:det-bound} gives $1-\rho(A_h)\le h\gamma/2=h\sqrt m$.

\emph{Upper bound.} Neither \eqref{eq:tuning-theta} nor \eqref{eq:main-theta} involves $\ell$, so we may assume $\ell=\|\bar Q\|$. By \eqref{eq:unit-diagonal-facts}, $m\le1\le\theta_+$ and $\ell\le3\theta_+$, so the step size condition \eqref{eq:tuning-theta}, that is, $h^2\theta_+\le\frac1{100}$, gives $h^2m\le\frac1{100}$ and $h^2\ell\le\frac3{100}$; also $\gamma=2\sqrt m\le2$. 
By Lemmas~\ref{lem:palindrome-identity}, \ref{lem:global-bounds} and~\ref{lem:cayley_coefficients}, every eigenvalue $\lambda$ of $C_h=\mathcal W^{-1}\Hess$ is a root of a quadratic whose coefficients satisfy \eqref{eq:scalar-quadratic-bounds}. Every eigenvalue of $A_h$ is $\mu=(1+\frac h2\lambda)/(1-\frac h2\lambda)$ for such a $\lambda$, so Lemma~\ref{lem:oscillator-contraction} gives 
\[
 1-\rho(A_h)\ge\frac9{20}h\sqrt m.
\]
\end{proof}

\subsection{\texorpdfstring{Proof of Corollary~\ref{cor:kappa-friction}}{Proof of the corollary}} 
The proof follows the four steps of the proof of Theorem~\ref{thm:main}, in the same notation. Steps~1 and~2 apply unchanged. Steps~3 and~4 are adapted, with different constants. In particular, Lemma~\ref{lem:global-bounds-cor} replaces Lemmas~\ref{lem:global-bounds} and~\ref{lem:cayley_coefficients}(b), while Lemma~\ref{lem:oscillator-contraction-cor} replaces Lemma~\ref{lem:oscillator-contraction}.

\begin{lemma}
\label{lem:global-bounds-cor}
Suppose Assumption~\ref{ass:Q} holds, let $\gamma=\kappa^{-1/2}$ and $0<h\le1$ with $h^2\theta_+\le20\sqrt\ell$, and set $\tau=h/2$. Let $\alpha,\beta,r,\delta$ be as in Lemma~\ref{lem:local-midpoint}, $D,H,f$ as in Lemma~\ref{lem:palindrome-identity}, and $\mathcal M,\mathcal R$ as in Lemma~\ref{lem:cayley_coefficients}. Let $x\in\mathbb C^d$ with $|x|=1$, and write $a=x^*\mathcal Mx$, $b=x^*\mathcal Rx$, $c=x^*\bar Qx$ and $p=|T^\transpose x|^2$. Then the following hold.
\begin{enumerate}[label=(\roman*)]
\item (Local Cayley coefficients.)
\begin{equation*}
 \begin{gathered}
 \frac9{10}\le\alpha\le\frac{11}{10},\qquad
 \frac{\gamma\tau^2}{13}\le\beta\le\frac{\gamma\tau^2}{9},\qquad
 \gamma\alpha\le r\le\frac65\gamma,\\
 \frac\alpha\delta\le\frac{10}{9},\qquad
 0\le\frac\beta\delta\le\frac{\gamma\tau^2}7,\qquad
 \frac{7}{10}\gamma\le\frac r\delta\le\frac{3}{2}\gamma.
 \end{gathered}
\end{equation*}
\item (Palindromic block bounds.)
\begin{equation}\label{eq:global-bounds-cor}
 \begin{gathered}
 \gamma\Bigl(\frac7{10}+\frac{\tau^4p}{13}\Bigr)\le x^*Dx\le\gamma\Bigl(\frac32+\frac{\tau^4p}{9}\Bigr),\qquad
 |H^\transpose x|^2\le\frac{100}{81}+\frac{\tau^4p}{3},\\
 \frac{\gamma\tau^2}5\le f\le\frac{\gamma\tau^2}2,\qquad
 \frac{c^2}4\le p\le\frac94\theta_+^2.
 \end{gathered}
\end{equation}
\item (Effective mass and friction.) We have $a,b,c>0$ and
\begin{equation}\label{eq:scalar-quadratic-bounds-cor}
 \frac{\gamma h^2}{40}\le\frac ab\le\frac5\gamma,\qquad
 \frac{\gamma h^2}{20}\le\frac bc\le\frac8\gamma.
\end{equation}
\end{enumerate}
\end{lemma}

\begin{proof}
We follow the proof of Lemma~\ref{lem:global-bounds} and only indicate the changes. Since $\kappa\ge1$, we have $\gamma\le1$, and $\tau\le\frac12$. Hence Lemmas~\ref{lem:local-midpoint} and~\ref{lem:palindrome-identity} apply, with $\vartheta\le\frac12$ and $\eta\le\frac14$.

(i) Let $k$ be as in Lemma~\ref{lem:local-midpoint}. The bounds in the proof of Lemma~\ref{lem:global-bounds} give $\frac{15}8\le k\le\frac{33}{16}$ and, inserted in \eqref{eq:explicit-alpha-beta}, the bounds on $\alpha$ and the upper bound on $\beta$. The lower bound on $\beta$ follows from $\sinh t/t\ge1+t^2/6$ and $\sin t/t\le1-t^2/6+t^4/120$, the bracket in \eqref{eq:explicit-alpha-beta} is at least $\frac{79}{80}\cdot\frac{\tau^2}6$. The remaining bounds follow from $r=\gamma\alpha+\beta$ and $\frac{81}{100}\le\alpha^2\le\delta=\alpha^2+\beta r\le\frac54$; we omit the arithmetic.

(ii) By \eqref{eq:N-blocks}, and since $2\Repart(x^*T^\transpose x)=x^*(T+T^\transpose)x=c$ by \eqref{eq:unit-diagonal-facts},
\[
 x^*Dx=\frac r\delta+\tau^2\beta p,\qquad
 |H^\transpose x|^2=\frac{\alpha^2}{\delta^2}-\frac{\tau^2\alpha^2}{2\delta}\,c+\frac{\tau^4\alpha^2}4\,p,\qquad
 f=\frac\beta\delta+\frac{\tau^2r}4 .
\]
Inserting (i) gives the first three bounds in \eqref{eq:global-bounds-cor}. The last one follows from $\frac c2\le|x^*T^\transpose x|\le|T^\transpose x|=\sqrt p\le\|T\|\le\frac32\theta_+$.

(iii) Let $e=x^*Dx$. By \eqref{eq:quadratic-matrices}, $a=|H^\transpose x|^2+fe$ and $b=e+fc$, and $a,b,c>0$ because $e,f>0$ by (ii) and $c\ge m>0$. From (ii), $\gamma\le1$ and $\tau\le\frac12$, one checks that
\[
 \gamma|H^\transpose x|^2\le\frac{13}3e,\qquad
 \frac{\gamma\tau^2}5\le f\le\frac1{8\gamma},\qquad
 e\ge\frac{\gamma\tau^2}5c,\qquad
 \gamma e\le\frac{31}4c .
\]
The third bound uses $p\ge c^2/4$ and $\frac7{10}+\frac{u^2}{52}\ge\frac u5$ with $u=\tau^2c$. The fourth uses $\tau^4p\le\frac9{64}h^4\theta_+^2\le\frac{225}4\ell$ and $\gamma^2=m/\ell\le c/\ell\le c$. Therefore
\[
 \gamma a\le\Bigl(\frac{13}3+\frac18\Bigr)e\le5b,\quad
 b\ge fc\ge\frac{\gamma h^2}{20}c,\quad
 \gamma\tau^2b\le5fe+5fe\le10a,\quad
 \gamma b\le\Bigl(\frac{31}4+\frac18\Bigr)c\le8c,
\]
which is \eqref{eq:scalar-quadratic-bounds-cor}, since $\tau^2=h^2/4$.
\end{proof}

\begin{lemma}
\label{lem:oscillator-contraction-cor}
Let $0<\gamma\le1$ and $0<h\le1$. Let $\lambda\in\mathbb C$ be a root of $a\lambda^2+b\lambda+c=0$, where $a,b,c>0$ satisfy \eqref{eq:scalar-quadratic-bounds-cor}. Then
\begin{equation}\label{eq:mode-decay-cor}
 -\Repart\lambda\ge\frac\gamma{10},\qquad h^2|\lambda|^2\le\frac{40}\gamma\,(-\Repart\lambda),
\end{equation}
and $\mu=(1+\frac h2\lambda)/(1-\frac h2\lambda)$ satisfies
\begin{equation}\label{eq:mode-contraction-cor}
 1-|\mu|\ge\frac{h\gamma}{21}.
\end{equation}
\end{lemma}

\begin{proof}
As in the proof of Lemma~\ref{lem:oscillator-contraction}, a nonreal root has $-\Repart\lambda=\frac b{2a}$ and $|\lambda|^2=\frac ca$, and a real root is negative, with $\frac cb\le|\lambda|\le\frac ba$ because the moduli of the two real roots have sum $\frac ba$ and product $\frac ca$. Hence $|\lambda|^2=\frac{2c}b(-\Repart\lambda)$ in the first case and $|\lambda|^2\le\frac ba(-\Repart\lambda)$ in the second, and \eqref{eq:scalar-quadratic-bounds-cor} gives \eqref{eq:mode-decay-cor} in both. Next, by \eqref{eq:mode-decay-cor} and $h\le1\le1/\gamma$,
\[
 \Bigl|1-\frac h2\lambda\Bigr|^2=1-h\Repart\lambda+\frac{h^2}4|\lambda|^2
 \le\Bigl(\frac{10}\gamma+\frac1\gamma+\frac{10}\gamma\Bigr)(-\Repart\lambda)
 =\frac{21}\gamma(-\Repart\lambda),
\]
so \eqref{eq:mu-from-lambda} gives $1-|\mu|^2\ge\frac{2h\gamma}{21}$, and \eqref{eq:mode-contraction-cor} follows from $1-|\mu|\ge\frac12(1-|\mu|^2)$.
\end{proof}

\begin{proof}[Proof of Corollary~\ref{cor:kappa-friction}]
Since $\rho(P^{\mathrm{AG}}(h))=\rho(A_h)$ by Proposition~\ref{prop:autoregression_for_uld}, and $\gamma=\kappa^{-1/2}$, the bounds of the corollary are equivalent to $\frac1{40}h\gamma\le1-\rho(A_h)\le\frac12h\gamma$.

\emph{Lower bound.} Lemma~\ref{lem:det-bound} gives $1-\rho(A_h)\le h\gamma/2$.

\emph{Upper bound.} Since $\kappa\ge1$, we have $\gamma\le1$. By Lemmas~\ref{lem:palindrome-identity} and~\ref{lem:cayley_coefficients}(a), every eigenvalue $\lambda$ of $C_h=\mathcal W^{-1}\Hess$ is a root of $a\lambda^2+b\lambda+c=0$, with $a=x^*\mathcal Mx$, $b=x^*\mathcal Rx$ and $c=x^*\bar Qx$ for some unit vector $x$. By Lemma~\ref{lem:global-bounds-cor}, these coefficients are positive and satisfy \eqref{eq:scalar-quadratic-bounds-cor}. Every eigenvalue of $A_h$ is $\mu=(1+\frac h2\lambda)/(1-\frac h2\lambda)$ for such a $\lambda$, so Lemma~\ref{lem:oscillator-contraction-cor} gives
\[
 1-\rho(A_h)\ge\frac{h\gamma}{21}\ge\frac{h\gamma}{40}.
\]

\emph{The case $h\le1/b_d$.} Let now $d\le10^5$ and $h\le1/b_d$, so that $h\le1$. Lemma~\ref{lem:theta}, applied with $\|\bar Q\|$ in place of $\ell$, gives $\theta_+\le b_d\|\bar Q\|$, hence
\[
 h^2\theta_+\le\frac{\|\bar Q\|}{b_d}\le20\sqrt{\|\bar Q\|}\le20\sqrt\ell,
\]
where the middle inequality is $\|\bar Q\|\le400b_d^2$. This holds because $\|\bar Q\|\le\operatorname{Tr}(\bar Q)=d$ and $d\le400b_d^2$ for every $d\le10^5$. Finally, for $h=1/b_d$ the upper bound is $40\sqrt\kappa\,b_d\le40\sqrt\kappa(1+\log_2d)$.
\end{proof}

\section{Additional results and proofs of Section~\ref{sec:alternatives}}\label{sec:supp_alternatives}
\subsection{Numerics for Gaussian targets}
Figure~\ref{fig:scan_orders_trel} computes numerically the relaxation times for AG, RS-AG and DS-AG on the rotated test targets of Section~\ref{sec:numerics_quadratic_potential}, with $d=20$. For RS-AG, the relaxation time is always of order  $\kappa$, while for DS-AG, it is of order $\sqrt\kappa$ in cases~(a) and~(c) and grows like $\kappa^{3/2}$ in case~(b).

\begin{figure}[ht]
    \centering
    \includegraphics[width=\linewidth]{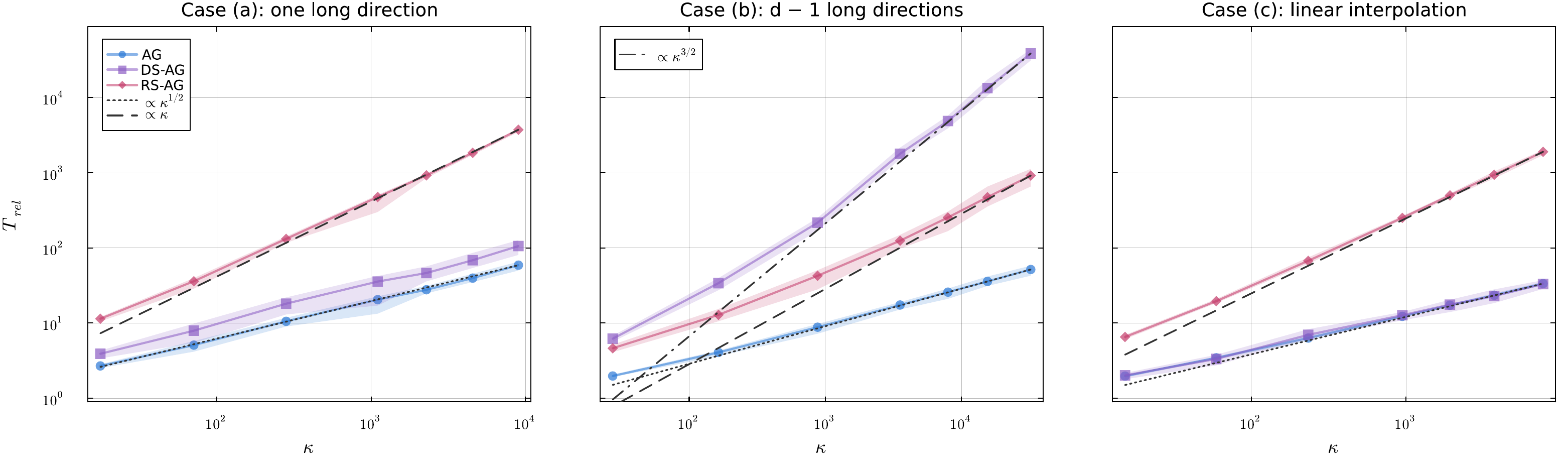}
    \caption{Relaxation time $T_{rel}$, in sweeps, of AG (palindromic scan), DS-AG (one-way scan) and RS-AG (random scan), against $\kappa$, for the three test cases with $d = 20$, $h=5/\sqrt\ell$ and $\gamma=2\sqrt m$. 
    For RS-AG, the line is the lower bound $1/(1-\rho(A^{\mathrm{R}}_1)^d)$ on $T_{rel}(\bar P^{\mathrm{R}})$, where $A^{\mathrm{R}}_1$ is the matrix of the conditional mean $\E[Z_{n+1}\mid Z_n]$ (see the proof of Proposition~\ref{prop:rs-diffusive}). Lines show the mean over ten random rotations and shaded bands the min-max range. 
    }
    \label{fig:scan_orders_trel}
\end{figure}
\subsection{\texorpdfstring{Proof of Proposition~\ref{prop:rs-diffusive}}{Proof of the random-scan lower bound}}\label{sec:proof_rs_diffusive}

We use the notation of the proof of Theorem~\ref{thm:main}: the Jacobi-normalised coordinates $z=[y;v]\in\R^{2d}$, $\Hess=\diag(\bar Q,I_d)$, the pairs $w_{[i]}$, and the matrices $G_i$ and $F$ of \eqref{eq:sweep-product}. Moreover, $E_t=e^{tF}$ for $t>0$, so that $E_{h/2}$ is the matrix in \eqref{eq:matrices_uld}. The key technical step of the proof is the following $2\times2$ estimate.

\begin{lemma}
\label{lem:rs-slow-block}
Let $h,\gamma,q>0$. Then the matrix
\[
 B(q)=(E_h-I_2)\begin{pmatrix}q&0\\0&1\end{pmatrix}
\]
has an eigenvalue $\lambda$ with $|\lambda|\le4q$.
\end{lemma}

\begin{proof}
By the energy argument in the proof of Proposition~\ref{prop:autoregression_for_uld}, applied with $d=1$, we have $\|E_h\|<1$. As in the proof of Lemma~\ref{lem:local-midpoint}, write $E_h=e^{-\gamma h/2}e^{hK}$ with $K=F+\frac\gamma2I_2$. Since $K^2=(\frac{\gamma^2}4-1)I_2$, the matrix $e^{hK}$ is a linear combination of $I_2$ and $K$, and $K_{12}=-K_{21}$; hence the off-diagonal entries of $E_h$ are opposite. Since the diagonal entries of $E_h$ are at most $\|E_h\|<1$, it follows that
\begin{equation*}
 E_h-I_2=\begin{pmatrix}-u_1&s\\-s&-u_2\end{pmatrix},\qquad
 B(q)=\begin{pmatrix}-u_1q&s\\-sq&-u_2\end{pmatrix},
\end{equation*}
for some $s\in\R$ and $u_1,u_2>0$. In particular, $\chi=\det(I_2-E_h)=u_1u_2+s^2>0$.

Finally, let $\lambda_1,\lambda_2$ be the eigenvalues of $B(q)$, ordered so that $|\lambda_1|\le|\lambda_2|$. They are the roots of
\begin{equation*}
 \lambda^2+(u_1q+u_2)\lambda+q\chi=0,
\end{equation*}
so $\lambda_1+\lambda_2=-(u_1q+u_2)$ and $\lambda_1\lambda_2=q\chi>0$. The triangle inequality gives $u_1q+u_2\le2|\lambda_2|$, and therefore
\[
 |\lambda_1|=\frac{q\chi}{|\lambda_2|}\le\frac{2q\chi}{u_1q+u_2}\le\frac{4qu_2}{u_1q+u_2}\le4q.
\]

The second inequality follows from $\chi\le2u_2$, and it can be proved as follows. Let $z=(u_2,-s)^\transpose$, then $(I_2-E_h)z=(\chi,0)^\transpose$, so $E_hz=(u_2-\chi,-s)^\transpose$ and, since $\|E_h\|\le1$,
\[
 (u_2-\chi)^2+s^2=|E_hz|^2\le|z|^2=u_2^2+s^2.
\]
Thus $\chi^2\le2u_2\chi$, that is, $\chi\le2u_2$.
\end{proof}

\begin{proof}[Proof of Proposition~\ref{prop:rs-diffusive}]
In the Jacobi-normalised coordinates the extended target is $\Nor(0,\Sigma)$ with $\Sigma=\diag(\bar Q^{-1},I_d)$. This change of variables is affine and invertible, so it does not affect the spectral radius of $\bar P^{\mathrm{R}}_1$ on $L^2_0$. Let $(Z_n)_{n\ge0}$ be the random-scan chain in these coordinates. One iteration applies the update \eqref{eq:M_i} of a uniformly chosen coordinate, so that $\E[Z_{n+1}\mid Z_n=z]=A^{\mathrm{R}}_1z$, with
\begin{equation}\label{eq:A_RS}
 A^{\mathrm{R}}_1=\frac1d\sum_{i=1}^dM_i(h).
\end{equation}

\emph{Step 1: $\rho(\bar P^{\mathrm{R}}_1|_{L^2_0})\ge\rho(A^{\mathrm{R}}_1)$.} For $w\in\mathbb C^{2d}$, let $f_w(z)=w^\transpose z$. Since $\Nor(0,\Sigma)$ is centred and $\Sigma\succ0$, the map $w\mapsto f_w$ is injective from $\mathbb C^{2d}$ into $L^2_0(\Nor(0,\Sigma))$, and by \eqref{eq:A_RS}
\[
 \bar P^{\mathrm{R}}_1f_w(z)=w^\transpose A^{\mathrm{R}}_1z=f_{(A^{\mathrm{R}}_1)^\transpose w}(z).
\]
Thus, if $(A^{\mathrm{R}}_1)^\transpose w=\mu w$ with $w\ne0$, then $f_w\ne0$ is an eigenfunction of $\bar P^{\mathrm{R}}_1$ in $L^2_0$ with eigenvalue $\mu$. Since $\spec((A^{\mathrm{R}}_1)^\transpose)=\spec(A^{\mathrm{R}}_1)$, this gives the desired inequality. Note that the identity $\rho(P)=\rho(A)$ for Gaussian autoregressions (see Proposition \ref{prop:autoregression_for_uld}) does not apply here, since $\bar P^{\mathrm{R}}_1$ is a mixture of $d$ Gaussian autoregressions with different autoregressive matrices.

\emph{Step 2: reduction to $2\times2$ blocks.}
Since $\bar Q_{ii}=1$, the vector $M_i(h)z-z$ has pair $i$ equal to $(E_h-I_2)(\Hess z)_{[i]}$ and all other pairs equal to zero (Step~1 in the proof of Lemma~\ref{lem:palindrome-identity}). Writing $E_h-I_2=(e_{jk})_{j,k=1,2}$ and summing over $i$ in \eqref{eq:A_RS},
\begin{equation*}
 A^{\mathrm{R}}_1=I_{2d}+\frac1d\mathcal B_h,\qquad
 \mathcal B_h=\begin{pmatrix}e_{11}I_d&e_{12}I_d\\e_{21}I_d&e_{22}I_d\end{pmatrix}\Hess
 =\begin{pmatrix}e_{11}\bar Q&e_{12}I_d\\e_{21}\bar Q&e_{22}I_d\end{pmatrix}.
\end{equation*}
Hence $\spec(A^{\mathrm{R}}_1)=\{1+\lambda/d:\lambda\in\spec(\mathcal B_h)\}$.

If $\bar Qx=qx$ with $x\ne0$, the two-dimensional subspace $\mathcal V_x=\operatorname{span}\{[x;0],[0;x]\}$ is invariant under $\mathcal B_h$, and in this basis the restriction of $\mathcal B_h$ to $\mathcal V_x$ is the matrix $\begin{pmatrix}e_{11}q&e_{12}\\e_{21}q&e_{22}\end{pmatrix}=B(q)$ of Lemma~\ref{lem:rs-slow-block}. An orthonormal eigenbasis of $\bar Q$ therefore reduces $\mathcal B_h$ to the direct sum of the blocks $B(q)$, $q\in\spec(\bar Q)$, and $\spec(\mathcal B_h)=\bigcup_{q\in\spec(\bar Q)}\spec(B(q))$.

\emph{Step 3: the slowest block.} By Lemma~\ref{lem:rs-slow-block} with $q=m\in\spec(\bar Q)$, there is $\lambda\in\spec(B(m))\subseteq\spec(\mathcal B_h)$ with $|\lambda|\le4m$. By Step~2, $1+\lambda/d\in\spec(A^{\mathrm{R}}_1)$, hence
\[
 \rho(A^{\mathrm{R}}_1)\ge\Bigl|1+\frac{\lambda}d\Bigr|\ge1-\frac{|\lambda|}d\ge1-\frac{4m}d\,.
\]
Together with Step~1, this gives $1-\rho(\bar P^{\mathrm{R}}_1|_{L^2_0})\le4m/d$, which is \eqref{eq:rs-diffusive} by the definition \eqref{eq:relaxation_time} of $T_{rel}$.
\end{proof}

\subsection{DS-AG on exchangeable targets}\label{sec:aux_alternatives}

For Gaussian targets, one sweep of DS-AG is a Gaussian autoregression with matrix
\begin{equation}\label{eq:A_DS}
 A^{\mathrm D}=M_d(h)\cdots M_2(h)M_1(h),
\end{equation}
with $M_i(h)$ as in \eqref{eq:M_i}, and $\rho(\bar P^{\mathrm D})=\rho(A^{\mathrm D})<1$ by the same argument as in Proposition~\ref{prop:autoregression_for_uld}, so that $T_{rel}(\bar P^{\mathrm D})=1/(1-\rho(A^{\mathrm D}))$. As in Lemma~\ref{lem:det-bound}, $\det A^{\mathrm D}=e^{-\gamma hd}$, hence $\rho(A^{\mathrm D})\ge e^{-\gamma h/2}\ge1-\gamma h/2$ and, for $\gamma=2\sqrt m$, $T_{rel}(\bar P^{\mathrm D})\ge1/(h\sqrt m)$ for every target. For $d=3$, the following result shows that, on the exchangeable targets of Section~\ref{sec:DS_fails}, this order is attained in case~(a) but not in case~(b).

\begin{proposition}[DS-AG on exchangeable targets, $d=3$]\label{prop:exchangeable_DS_d3}
Let $d=3$, let $\bar Q$ be as in case (a) or case (b) of Section~\ref{sec:DS_fails}, let $h\in(0,2\pi)$ be fixed and $\gamma=2\sqrt m$. Then, as $m\to0$:
\begin{enumerate}[label=(\alph*)]
\item[] in case (a), $T_{rel}(\bar P^{\mathrm D})=\bigo(m^{-1/2})$;
\item[] in case (b), $T_{rel}(\bar P^{\mathrm D})\ge\bigl(1+o(1)\bigr)\,\dfrac{\sin^2(h/2)}{3(h+\sin h)}\,m^{-3/2}$.
\end{enumerate}
\end{proposition}

The proof of (a) uses the following lemma, which holds for any family of targets, exchangeable or not: the eigenvalues of $A^{\mathrm D}$ that stay away from $1$ contract at a rate of order at least $\gamma$.

\begin{lemma}\label{lem:DS_away_from_one}
Let $h>0$ and, for $\varepsilon\in[0,\varepsilon_0]$, let $\bar Q(\varepsilon)$ be symmetric positive semidefinite matrices with unit diagonal, positive definite for $\varepsilon>0$, and $\gamma(\varepsilon)\in[0,2)$, with $\gamma(0)=0<\gamma(\varepsilon)$ for $\varepsilon>0$, both continuous in $\varepsilon$. Let $A(\varepsilon)$ be the matrix $A^{\mathrm D}$ in \eqref{eq:A_DS} for $\bar Q(\varepsilon)$ and $\gamma(\varepsilon)$. Then, for every $\delta>0$, there are $c,\varepsilon_1>0$ such that, for every $\varepsilon\in(0,\varepsilon_1]$, every eigenvalue $\mu$ of $A(\varepsilon)$ with $|\mu-1|\ge\delta$ satisfies $1-|\mu|^2\ge c\,\gamma(\varepsilon)$.
\end{lemma}

\begin{proof}
For $z=[y;v]\in\mathbb C^{2d}$, let $\mathcal H_\varepsilon(z)=\frac12z^*\diag(\bar Q(\varepsilon),I_d)z\ge0$. As in the proof of Proposition~\ref{prop:autoregression_for_uld}, $M_i(h)$ is the time-$h$ flow of $\dot y_i=v_i$, $\dot v_i=-(\bar Qy)_i-\gamma v_i$, with all other coordinates fixed, along which $\frac{\dd}{\dd t}\mathcal H_\varepsilon=-\gamma|v_i|^2$. Summing over the $d$ updates of a sweep gives
\[
 \mathcal H_\varepsilon\bigl(A(\varepsilon)z\bigr)=\mathcal H_\varepsilon(z)-\gamma(\varepsilon)\,\mathcal D_\varepsilon(z),
 \qquad
 \mathcal D_\varepsilon(z)=\sum_{i=1}^d\int_0^h|v_i^{(i)}(t)|^2\,\dd t,
\]
where $v_i^{(i)}(t)$ is the velocity of coordinate $i$ during its update, started from $M_{i-1}(h)\cdots M_1(h)z$. Hence, if $A(\varepsilon)z=\mu z$ with $z\ne0$, then $(1-|\mu|^2)\,\mathcal H_\varepsilon(z)=\gamma(\varepsilon)\,\mathcal D_\varepsilon(z)$.

Suppose that the claim fails for some $\delta>0$. Then there are $\varepsilon_k\to0$ and eigenpairs $A(\varepsilon_k)z_k=\mu_kz_k$, with $|z_k|=1$ and $|\mu_k-1|\ge\delta$, such that $(1-|\mu_k|^2)/\gamma(\varepsilon_k)\to0$. Since $\mathcal H_{\varepsilon}(z)\le\frac12\max\{\|\bar Q(\varepsilon)\|,1\}|z|^2$ is bounded uniformly in $\varepsilon$, this gives $\mathcal D_{\varepsilon_k}(z_k)\to0$. By the Bolzano-Weierstrass theorem, we can extract a subsequence, $z_k\to z_*$ and $\mu_k\to\mu_*$, with $|z_*|=1$, $|\mu_*-1|\ge\delta$ and $A(0)z_*=\mu_*z_*$. By continuity of the flows in $(\varepsilon,z)$, $\mathcal D_0(z_*)=0$, that is, during each update of the sweep with $\gamma=0$ started from $z_*$, the velocity $v_i^{(i)}$ vanishes identically. Then $y_i$ is constant as well, so that every update leaves the state unchanged and $A(0)z_*=z_*$. This gives $\mu_*=1$, a contradiction.
\end{proof}

\begin{proof}[Proof of Proposition~\ref{prop:exchangeable_DS_d3}]
We use the notation of the proof of Theorem~\ref{thm:main}: $z=[y;v]$, $\Hess=\diag(\bar Q,I_3)$, and $z_{[i]}=[y_i;v_i]$ is the position-velocity pair of coordinate $i$. Let $E=E_h$ be the matrix in \eqref{eq:matrices_uld} with $h$ in place of $h/2$, let $R=(I_2-E)^{-1}$, and let $L$ be the strictly lower triangular part of $\bar Q$.

\emph{Step 1: exact eigenvalue equation.} We show that, for every $\lambda\in\mathbb C$ with $|\lambda|\,\|R\|<1$, the number $\mu=1+\lambda$ is an eigenvalue of $A^{\mathrm D}$ if and only if
\begin{equation}\label{eq:eig_DS}
 \det\bigl(\bar Q+\lambda L+\theta(\lambda)I_3\bigr)=0,
 \qquad\text{where}\quad
 \theta(\lambda):=\frac{\lambda\,(R_{11}+\lambda\det R)}{1+\lambda R_{22}} .
\end{equation}
Let $z'=A^{\mathrm D}z$, with $z'=[y';v']$. When coordinate $i$ is updated, the pairs $j<i$ already have their final values $z'_{[j]}$, while the pairs $j>i$ still have their initial values $z_{[j]}$. Since $\bar Q_{ii}=1$, the gradient $(\Hess\,\cdot\,)_{[i]}$ seen by coordinate $i$ is $z_{[i]}-b_ie_1$, with $b_i$ given below, so that, by \eqref{eq:M_i},
\begin{equation}\label{eq:DS_pair_update}
 z'_{[i]}-z_{[i]}=(E-I_2)\bigl(z_{[i]}-b_ie_1\bigr),
 \qquad
 b_i=-\sum_{j<i}\bar Q_{ij}y'_j-\sum_{j>i}\bar Q_{ij}y_j ,
\end{equation}
that is, $b=-(Ly'+L^\transpose y)$. Now let $z\ne0$ be an eigenvector, $z'=A^{\mathrm D}z=\mu z$. Then $y'=\mu y$, so that $b=-(\mu L+L^\transpose)y$, and \eqref{eq:DS_pair_update} reads $(\mu I_2-E)z_{[i]}=b_i(I_2-E)e_1$. Since $\mu I_2-E=(I_2-E)(I_2+\lambda R)$,
\[
 z_{[i]}=b_i\,(I_2+\lambda R)^{-1}e_1,
 \qquad\text{so that}\qquad
 y_i=g\,b_i,
 \quad
 g:=e_1^\transpose(I_2+\lambda R)^{-1}e_1=\frac{1+\lambda R_{22}}{\det(I_2+\lambda R)}\ne0 .
\]
Hence $y=-g(\mu L+L^\transpose)y$, and $y\ne0$, as otherwise $b=0$ and $z=0$. Since $\mu L+L^\transpose=\bar Q-I_3+\lambda L$, dividing by $g$ gives $(\bar Q+\lambda L+\theta I_3)y=0$ with $\theta=1/g-1$, and this is the function $\theta(\lambda)$ in \eqref{eq:eig_DS}, because $\det(I_2+\lambda R)=1+\lambda(R_{11}+R_{22})+\lambda^2\det R$. 
Conversely, if $y\ne0$ solves this system, then the pairs $z_{[i]}=b_i(I_2+\lambda R)^{-1}e_1$, with $b=-(\mu L+L^\transpose)y$, satisfy \eqref{eq:DS_pair_update} with $z'=\mu z$, that is, $A^{\mathrm D}z=\mu z$.

For the exchangeable $\bar Q=(1-r)I_3+r\mathbf 1\mathbf 1^\transpose$, the matrix in \eqref{eq:eig_DS} has $a+r$ on the diagonal, where $a=1-r+\theta(\lambda)$, $r$ above the diagonal and $r\mu$ below it. Computing its determinant, \eqref{eq:eig_DS} becomes
\begin{equation}\label{eq:G_d3}
 G(\lambda):=a^3+3ra^2-3r^2\lambda\,a+r^3\lambda^2=0,
 \qquad
 a=1-r+\theta(\lambda).
\end{equation}

\emph{Step 2: expansions for small friction.} As $m\to0$, $\gamma=2\sqrt m\to0$ and $E$ tends to the rotation by the angle $h$. Hence $R$ stays bounded, Step~1 applies for $|\lambda|\le\delta_0$, with $\delta_0>0$ independent of $m$, and, uniformly in $m$,
\begin{equation}\label{eq:theta_expansion}
 \theta(\lambda)=R_{11}\lambda-R_{12}R_{21}\lambda^2+\bigo(\lambda^3).
\end{equation}
Moreover, with $\sigma_1:=\frac{h+\sin h}{4\sin^2(h/2)}>0$,
\begin{equation}\label{eq:R_entries}
 R_{11}=\tfrac12+\sigma_1\sqrt m+\bigo(m),
 \qquad
 R_{12}R_{21}=-\tfrac14\cot^2(h/2)+\bigo(\sqrt m).
\end{equation}
Indeed, $R_{11}=(1-E_{22})/\det(I_2-E)$ and $R_{12}R_{21}=E_{12}E_{21}/\det(I_2-E)^2$, and \eqref{eq:matrices_uld} gives, as $\gamma\to0$,
\begin{gather*}
 E_{22}=\cos h-\tfrac\gamma2(h\cos h+\sin h)+\bigo(\gamma^2),
 \qquad
 E_{12}=-E_{21}=\sin h+\bigo(\gamma),\\
 \det(I_2-E)=(1-\cos h)(2-\gamma h)+\bigo(\gamma^2),
\end{gather*}
so that $R_{11}=\frac12+\frac\gamma4\,\frac{h+\sin h}{1-\cos h}+\bigo(\gamma^2)$ and $R_{12}R_{21}=-\frac{\sin^2h}{4(1-\cos h)^2}+\bigo(\gamma)$, which is \eqref{eq:R_entries}.

\emph{Step 3: case (b).} Here $r=1-m$, so that $r^k=1+\bigo(m)$ and $a=m+R_{11}\lambda+\bigo(\lambda^2)$. \eqref{eq:G_d3} reads
\[
 G(\lambda)=3a^2-3\lambda a+\lambda^2+\bigo\bigl(|a|^3+m(|a|+|\lambda|)^2\bigr),
\]
that is, $G$ is a quadratic form in $(a,\lambda)$ up to higher-order terms. If $|\lambda|\ll m$, then $a\approx m$ and $G\approx3m^2\neq0$. If $m\ll|\lambda|\ll1$, then $a\approx R_{11}\lambda\approx\frac12\lambda$ and $G\approx\frac14\lambda^2\neq0$. Hence $G$ can vanish only when $\lambda$ is of order $m$. We therefore write $\lambda=m\xi$, then $a=m(1+R_{11}\xi)+\bigo(m^2)$, so that $G(m\xi)$ equals a quadratic expression in $\xi$ of order $m^2$, up to an error $\bigo(m^3)$. Dividing by $m^2$ gives an equation of order one in $\xi$, a quadratic polynomial plus a small perturbation, and we locate its zeros by Rouch\'e's theorem: if $f,g$ are holomorphic on a closed disc and $|g|<|f|$ on its boundary, then $f$ and $f+g$ have the same number of zeros in the disc. By \eqref{eq:R_entries}, uniformly for $|\xi|\le4$,
\[
 \frac{G(m\xi)}{m^2}=3(1+R_{11}\xi)^2-3\xi(1+R_{11}\xi)+\xi^2+\bigo(m)=f(\xi)+\bigo(m),
 \qquad
 f(\xi)=\tfrac14\xi^2+6\sigma_1\sqrt m\,\xi+3 .
\]
The roots of $f$ are $\xi_\pm=\pm2\sqrt3\,i-12\sigma_1\sqrt m+\bigo(m)$. We let $f$ and $g=G(m\,\cdot)/m^2-f$.
Note that $|g|\le C_0m$ on $\{|\xi|\le4\}$, with $C_0$ independent of $m$.
If we consider the disc $|\xi-\xi_+|\le 2 C_0 m$, which lies in $\{|\xi|\le4\}$ for $m$ small, we can show that Rouch\'e's theorem applies. 
On the boundary, $|\xi-\xi_-|\ge |\xi_+-\xi_-|-|\xi_+-\xi|= |\xi_+-\xi_-|-2C_0m\ge4$ for $m$ small, so that 
\[
 |f(\xi)| =\frac14|\xi-\xi_+|\,|\xi-\xi_-| =  2C_0 m\, \frac14|\xi-\xi_-| \ge 2C_0m > |g(\xi)|\,.
\]
Since $f$ has exactly one zero in the disc, namely $\xi_+$,  $G(m\,\cdot)$ has a zero $\xi=\xi_++\bigo(m)$, and by Step~1 $\mu=1+m\xi$ is an eigenvalue of $A^{\mathrm D}$. It satisfies
\[
 |\mu|^2=1+2m\Repart\xi+m^2|\xi|^2=1-24\sigma_1m^{3/2}+\bigo(m^2),
\]
so that $\rho(A^{\mathrm D})\ge|\mu|=1-12\sigma_1m^{3/2}+\bigo(m^2)$ and $T_{rel}(\bar P^{\mathrm D})\ge(1+o(1))/(12\sigma_1m^{3/2})$, which is (b).

\emph{Step 4: case (a).} Here $r=-\frac{1-m}2$, so that $a+3r=m+\theta(\lambda)$ and \eqref{eq:G_d3} reads $G(\lambda)=a^2\bigl(m+\theta(\lambda)\bigr)-3r^2\lambda\,a+r^3\lambda^2$. We expand $G$ in powers of $\lambda$ using \eqref{eq:theta_expansion}. The constant term is $\frac94m+\bigo(m^2)$, the coefficient of $\lambda$ is $\frac98(2R_{11}-1)+\bigo(m)$ and the coefficient of $\lambda^2$ is $-\frac94R_{12}R_{21}+3R_{11}^2-\frac34R_{11}-\frac18+\bigo(m)$. By \eqref{eq:R_entries}, with $K:=\frac19+\frac14\cot^2(h/2)>0$,
\begin{equation}\label{eq:G_case1}
 G(\lambda)=\tfrac94\bigl(m+\sigma_1\sqrt m\,\lambda+K\lambda^2\bigr)+\bigo\bigl(m^2+m|\lambda|+\sqrt m\,|\lambda|^2+|\lambda|^3\bigr).
\end{equation}
We now show that every eigenvalue $\mu$ of $A^{\mathrm D}$ satisfies $1-|\mu|\ge c\sqrt m$ for $m$ small, with $c>0$ depending only on $h$. Fix $\delta\in(0,\delta_0]$ small, and consider first an eigenvalue with $|\lambda|<\delta$. By Step~1, $G(\lambda)=0$. If $\delta$ and $m$ are small enough, the remainder terms $\sqrt m\,|\lambda|^2$ and $|\lambda|^3$ in \eqref{eq:G_case1} are absorbed by $K|\lambda|^2$, so that $|\lambda|^2\le C(m+\sqrt m\,|\lambda|)$ and thus $|\lambda|\le C'\sqrt m$. Writing $\lambda=\sqrt m\,\xi$ with $|\xi|\le C'$ and dividing \eqref{eq:G_case1} by $\frac94m$, we get
\[
 K\xi^2+\sigma_1\xi+1=\bigo(\sqrt m).
\]
Since $K,\sigma_1>0$, the two roots of the polynomial on the left-hand side have negative real part, and $\xi$ is within $\bigo(m^{1/4})$ of one of them. Hence $\Repart\xi\le-2c_1<0$ for $m$ small, and $|\mu|^2=1+2\sqrt m\Repart\xi+m|\xi|^2\le1-2c_1\sqrt m$, which gives $1-|\mu|\ge c_1\sqrt m$. The other eigenvalues satisfy $|\mu-1|\ge\delta$, and Lemma~\ref{lem:DS_away_from_one}, applied with $\varepsilon=\sqrt m$ and $\bar Q(\varepsilon)$ as in case~(a), gives $1-|\mu|^2\ge c_2\gamma=2c_2\sqrt m$ for them, so that $1-|\mu|\ge c_2\sqrt m$. Therefore $1-\rho(A^{\mathrm D})\ge c\sqrt m$ with $c=\min\{c_1,c_2\}$, and $T_{rel}(\bar P^{\mathrm D})=1/(1-\rho(A^{\mathrm D}))\le1/(c\sqrt m)$, which is (a).
\end{proof}

\section{Additional results of Section~\ref{sec:applications}}\label{app:all_tables}
\subsection{Truncated Gaussian targets}\label{app:full_details_truncated_orthant}
This section defines the three matrices $\bar Q$ of the truncated Gaussians in Section~\ref{sec:synthetic_data} and provides the detailed results of the corresponding simulation study. All precision matrices are of the form
\[
 \bar Q=\frac1d\sum_{k=1}^d\bar\lambda_k\,h_kh_k^\transpose,
\]
where $h_1=\mathbf 1,h_2,\dots,h_d\in\{-1,1\}^d$ are the columns of a Hadamard matrix of order $d$, that is, they are mutually orthogonal. Given the condition number $\kappa$ and writing $\ell=\kappa m$, the three cases are as follows:
\begin{itemize}
\item  (one long direction): $(\bar\lambda_1,\dots,\bar\lambda_d)=(m,\ell,\dots,\ell)$, that is, $\bar Q=\ell I_d-\frac{\ell-m}d\mathbf 1\mathbf 1^\transpose$, with $m=\frac d{(d-1)\kappa+1}$. This is the exchangeable matrix of Section~\ref{sec:DS_fails} with $r=-(\ell-m)/d$;
\item  ($d-1$ long directions): $(\bar\lambda_1,\dots,\bar\lambda_d)=(m,\dots,m,\ell)$, that is, $\bar Q=mI_d+\frac{\ell-m}dh_dh_d^\transpose$, with $m=\frac d{\kappa+d-1}$;
\item (equally spaced eigenvalues): $\bar\lambda_k=m\bigl(1+\frac{(k-1)(\kappa-1)}{d-1}\bigr)$ for $k=1,\dots,d$, with $m=\frac2{\kappa+1}$.
\end{itemize}
In all three cases $\mathbf{1}$ is an eigenvector with eigenvalue $m$, so that the longest direction of $\Nor(0,\bar Q^{-1})$ lies inside the positive orthant. Up to a multiplicative constant, the three spectra are $\Lambda^{(a)}$, $\Lambda^{(b)}$ and $\Lambda^{(c)}$ of Section~\ref{sec:numerics_quadratic_potential} with $\eta=\kappa$.  Figure~\ref{fig:truncated} shows $\hat i_{1.01}$ and the worst Integrated Autocorrelation Time (IACT), between the linear function $\mathbf{1}^\transpose x$ and the quadratic function $x^\transpose \bar Qx$. 
\begin{figure}[t]
  \centering
  \includegraphics[width=\textwidth]{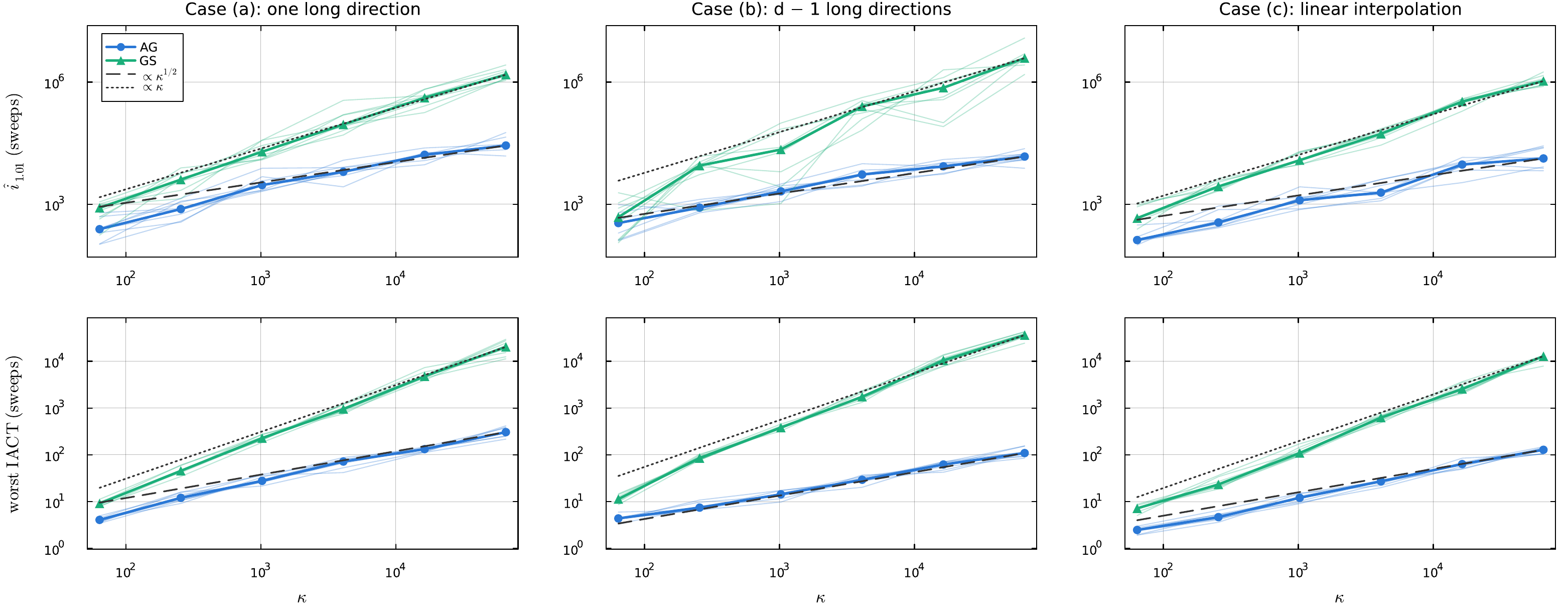}
\caption{Truncated Gaussian targets. Convergence times $\hat i_{1.01}$ (top) and worst IACT (bottom)  between test functions $\mathbf{1}^\transpose x$ and $x^\transpose \bar Qx$  as a function of $\kappa$. Blue lines for AG ($\gamma=2\sqrt m$, $h=5/\sqrt\ell$) and green lines for GS. The median values across independent simulations are highlighted. The grey dashed and dotted lines are proportional to $\kappa^{1/2}$ and $\kappa$.}
  \label{fig:truncated}
\end{figure}

\subsection{Matrix factorisation on simulated data}
Figure~\ref{fig:mf_sim} reports the convergence times $\hat i_{1.01}$ and the worst IACT of GS and AG in the two regimes of the matrix factorisation model in the simulation study of Section~\ref{sec:synthetic_data}. AG is faster than GS for every $G$ in both regimes, and the improvement increases with $G$. In both regimes the integrated autocorrelation times of AG grow like $\sqrt{\hat \kappa}$. 

\begin{figure}[t]
  \centering
  \includegraphics[width=0.66\textwidth]{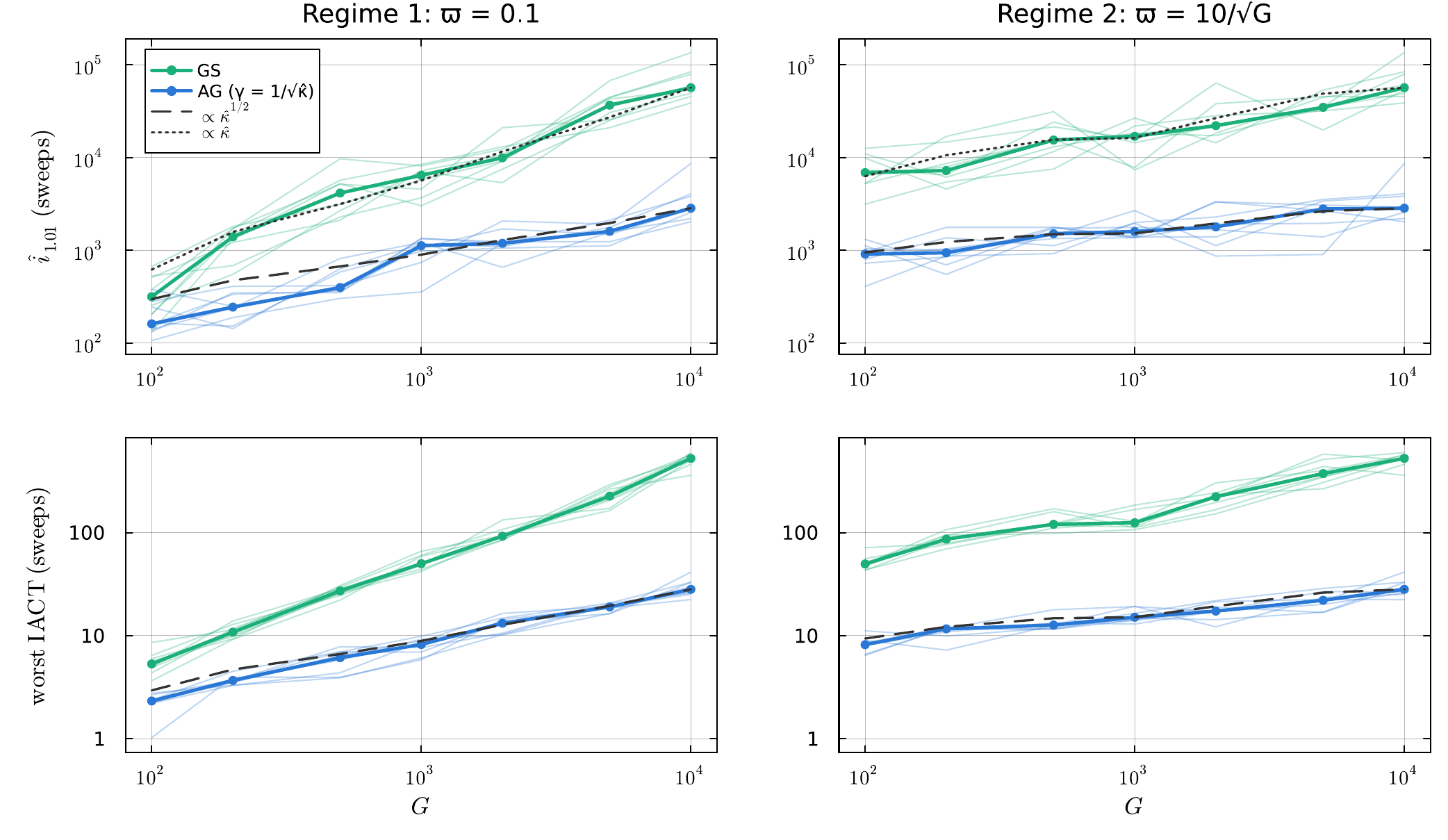}
  \caption{Rank-one matrix factorisation on simulated data. Convergence times $\hat i_{1.01}$ (top) and worst IACT (bottom) across the test functions  $\|u\|^2/G$, $\|v\|^2/G$ and $\tau_0$, against $G_1=G_2=G$ on a log-log scale, for GS (green) and for AG ($h=\pi$, $\gamma=\hat\kappa^{-1/2}$, blue lines), in Regime~1 (left) and Regime~2 (right). The median values across independent simulations are highlighted. The grey dashed and dotted lines are proportional to $\hat \kappa^{1/2}$ and $\hat \kappa$.}
  \label{fig:mf_sim}
\end{figure}

\subsection{Full conditionals}\label{app:full_conditionals}

This section reports the full conditional distributions of the models of Sections~\ref{sec:crossed}, \ref{sec:probit} and~\ref{sec:mf}, with the notation of those sections.

\paragraph{Crossed random effects (Section~\ref{sec:crossed}).}
Let $r_i=y_i-a^{(0)}-\sum_ka^{(k)}_{j_k(i)}$ and $n^{(k)}_j$ be the residuals and the number of observations at level $j$ of factor $k$, then the full conditionals are
\begin{align*}
  a^{(k)}_j\mid\cdot&\sim\Nor\bigl(m,q^{-1}\bigr),\qquad q=\tau_0n^{(k)}_j+\tau_k,\qquad m=a^{(k)}_j+\frac1q\Bigl(\tau_0\sum_{i:\,j_k(i)=j}r_i-\tau_ka^{(k)}_j\Bigr),\\
  a^{(0)}\mid\cdot&\sim\Nor\bigl(a^{(0)}+n^{-1}\sum_ir_i,(\tau_0n)^{-1}\bigr),\\
 \tau_0\mid\cdot&\sim\mathrm{Gamma}\Bigl(\tfrac{n-1}2,\tfrac12\textstyle\sum_ir_i^2\Bigr),\qquad
 \tau_k\mid\cdot\sim\mathrm{Gamma}\Bigl(\tfrac{G_k-1}2,\tfrac12\Norm{a^{(k)}}^2\Bigr),\quad k\in[K].
\end{align*}

\paragraph{Probit regression (Section~\ref{sec:probit}).}
With the residual $r=z-V\theta$, the linear predictor $\eta_i=v_i^\transpose\theta$ and $\lambda_j=(\Lambda_\tau)_{jj}$, that is $\lambda_j=\lambda_0$ if $\theta_j$ is a fixed effect and $\lambda_j=\tau_k$ if $\theta_j$ is a level of factor $k$,
\[
 \theta_j\mid\cdot\sim\Nor\bigl(m_j,q_j^{-1}\bigr),\qquad
 q_j=\sum_{i=1}^nV_{ij}^2+\lambda_j,\qquad
 m_j=\theta_j+\frac{1}{q_j}\Bigl(\sum_{i=1}^nV_{ij}r_i-\lambda_j\theta_j\Bigr),
\]
$z_i\mid\cdot\sim\Nor(\eta_i,1)$ truncated to $\{s_iz_i>0\}$, and
\[
 \tau_k\mid\cdot\sim\mathrm{Gamma}\Bigl(\nu+\tfrac{G_k}2,\,\nu+\tfrac12\Norm{a^{(k)}}^2\Bigr),\qquad k\in[K].
\]

\paragraph{Matrix factorisation (Section~\ref{sec:mf}).}
Given the item biases and factors, user blocks $\theta_j=(a_j,u_j)\in\R^{K+1}$ are conditionally Gaussian with precision $Q_j$ and mean $\eta_j$ given by
\begin{equation}
  \label{eq:matrix_factorization_cond_precision_mean}
   Q_j=\tau_0\sum_{i:\,j(i)=j}\tilde x_{j'(i)}\tilde x_{j'(i)}^\transpose+\diag(\tau_a,\tau_F,\dots,\tau_F),\qquad Q_j\eta_j=\tau_0\sum_{i:\,j(i)=j}\tilde y_i\tilde x_{j'(i)},
\end{equation}
with $\tilde x_{j'}=(1,v_{j'}^\transpose)^\transpose$ and $\tilde y_i=y_i-\mu-b_{j'(i)}$. Similarly, item blocks $(b_{j'},v_{j'})$ are conditionally Gaussian with precision and mean as in \eqref{eq:matrix_factorization_cond_precision_mean} with $(1,u_j^\transpose)^\transpose$ in place of $\tilde x_{j'}$ and $\tau_b$ in place of $\tau_a$.   $\mu\mid\cdot\sim\Nor\bigl(\mu+n^{-1}\sum_ir_i,(\tau_0n)^{-1}\bigr)$, with $r_i$ the residual of rating $i$, and the precisions have Gamma conditionals with shape $(n-1)/2$ and rate $\frac12\sum_ir_i^2$ for $\tau_0$, shape $(G_1-1)/2$ and rate $\frac12\Norm{a}^2$ for $\tau_a$, similarly for $\tau_b$, and shape $(K(G_1+G_2)-1)/2$ and rate $\frac12(\Norm{U}_F^2+\Norm{V}_F^2)$ for $\tau_F$.

\subsection{Extended results}\label{app:extended_results}

\providecommand{\appnew}[1]{\textcolor{red}{#1}}

This section reports the detailed results of all the samplers run in Sections~\ref{sec:crossed}, \ref{sec:probit} and~\ref{sec:mf}, namely GS, NUTS and AG with $h=\pi$ and $\gamma\in\{0.1,0.01,0.001\}$, under the protocol of Section~\ref{sec:applications}. Table~\ref{tab:convergence_supp} gives the convergence times $\hat i_{1.01}$, in iterations and in hours, and Tables~\ref{tab:crossed_insteval_supp}-\ref{tab:mf_movielens_supp} the ESS of every monitored quantity (for the random effects of the probit model, the mean of the ESS over the levels of each set). In all tables the AG reported in Section~\ref{sec:applications} is in bold, and the ESS of a sampler that has not converged within the burn-in ($\hat i_{1.01}>N/3$) is not reported.
\begin{table}[!htbp]
  \centering\footnotesize\setlength{\tabcolsep}{3pt}
\begin{tabular}{llrrrrr}
\toprule
 &  &  &  & \multicolumn{3}{c}{AG, $\gamma=$} \\
\cmidrule(lr){5-7}
Application &  & GS & NUTS & $0.1$ & $0.01$ & $0.001$ \\
\midrule
Crossed random effects & $\hat i_{1.01}$ & 298{,}174 & 149{,}095 & 15{,}597 & \bfseries\boldmath 6{,}526 & 43{,}677 \\
($N=10^{6}$) & seconds & 503.2 & 177.6 & 27.1 & \bfseries\boldmath 11.3 & 75.8 \\
\addlinespace
Probit regression & $\hat i_{1.01}$ & $(>8 \times 10^6)$ & 316{,}424 & 741{,}442 & \bfseries\boldmath 56{,}501 & 164{,}613 \\
($N=10^{6}$) & minutes & $(>1440)$ & 28.5 & 293.4 & \bfseries\boldmath 22.4 & 65.1 \\
\addlinespace
Matrix factorisation & $\hat i_{1.01}$ & 41{,}981 & $(>1.5\times 10^5)$ & \bfseries\boldmath 4{,}392 & 23{,}176 & $(>4.5\cdot10^{4})$ \\
($N=4.5\cdot10^{4}$) & hours & 15.1 & $(>24)$ & \bfseries\boldmath 1.6 & 8.7 & $(>16.8)$ \\
\bottomrule
\end{tabular}
  \caption{Convergence times of GS, NUTS and AG with $h=\pi$ and $\gamma\in\{0.1,0.01,0.001\}$ in the applications of Sections~\ref{sec:crossed}, \ref{sec:probit} and~\ref{sec:mf}: $\hat i_{1.01}$ and the corresponding time, in seconds, minutes and hours respectively (results in between brackets if $\hat R<1.01$ is not reached within the computational budget). In bold the AG reported in Table~\ref{tab:applications}.}
  \label{tab:convergence_supp}
\end{table}

\begin{table}[!htbp]
  \centering\footnotesize\setlength{\tabcolsep}{3pt}
\begin{tabular}{lrrrrrrrrrrrr}
\toprule
Scheme & $a^{(0)}$ & $\bar a^{(1)}$ & $\bar a^{(2)}$ & $\bar a^{(3)}$ & $\bar a^{(4)}$ & $\bar a^{(5)}$ & $\sigma_0$ & $\sigma_1$ & $\sigma_2$ & $\sigma_3$ & $\sigma_4$ & $\sigma_5$ \\
\midrule
\multicolumn{13}{l}{\emph{ESS per $10^3$ iterations}} \\
GS & 0.45 & 243.2 & 29.4 & 0.84 & 1.1 & 3.8 & 875.1 & 235.0 & 438.1 & 2.7 & 9.9 & 22.5 \\
NUTS & 1.4 & 7.0 & 2.0 & 1.7 & 2.4 & 5.0 & 24.6 & 6.4 & 13.1 & 2.3 & 6.4 & 1.0 \\
AG ($\gamma=0.1$) & 6.2 & 2{,}567.6 & 404.5 & 9.8 & 18.3 & 76.4 & 4{,}790.3 & 316.1 & 2{,}218.1 & 23.9 & 89.2 & 127.0 \\
\bfseries\boldmath AG ($\gamma=0.01$) & \bfseries\boldmath 29.1 & \bfseries\boldmath 24{,}308.0 & \bfseries\boldmath 3{,}800.0 & \bfseries\boldmath 33.9 & \bfseries\boldmath 122.8 & \bfseries\boldmath 428.6 & \bfseries\boldmath 1{,}044.5 & \bfseries\boldmath 36.3 & \bfseries\boldmath 568.4 & \bfseries\boldmath 31.2 & \bfseries\boldmath 94.0 & \bfseries\boldmath 34.7 \\
AG ($\gamma=0.001$) & 73.7 & 56{,}660.9 & 35{,}480.1 & 65.0 & 467.8 & 629.9 & 112.9 & 3.5 & 77.1 & 10.6 & 20.7 & 6.0 \\
\midrule
\multicolumn{13}{l}{\emph{ESS per second}} \\
GS & 0.27 & 144.1 & 17.4 & 0.50 & 0.63 & 2.3 & 518.5 & 139.2 & 259.6 & 1.6 & 5.8 & 13.4 \\
NUTS & 1.1 & 5.9 & 1.6 & 1.4 & 2.0 & 4.2 & 20.7 & 5.4 & 11.0 & 1.9 & 5.4 & 0.85 \\
AG ($\gamma=0.1$) & 3.6 & 1{,}479.6 & 233.1 & 5.7 & 10.5 & 44.0 & 2{,}760.6 & 182.2 & 1{,}278.3 & 13.8 & 51.4 & 73.2 \\
\bfseries\boldmath AG ($\gamma=0.01$) & \bfseries\boldmath 16.8 & \bfseries\boldmath 14{,}008.4 & \bfseries\boldmath 2{,}189.9 & \bfseries\boldmath 19.5 & \bfseries\boldmath 70.8 & \bfseries\boldmath 247.0 & \bfseries\boldmath 602.0 & \bfseries\boldmath 20.9 & \bfseries\boldmath 327.5 & \bfseries\boldmath 18.0 & \bfseries\boldmath 54.2 & \bfseries\boldmath 20.0 \\
AG ($\gamma=0.001$) & 42.5 & 32{,}653.0 & 20{,}446.8 & 37.5 & 269.6 & 363.0 & 65.1 & 2.0 & 44.5 & 6.1 & 11.9 & 3.5 \\
\bottomrule
\end{tabular}
  \caption{Crossed random effects model on InstEval. ESS per $10^3$ iterations and per second of all the monitored quantities, for GS, NUTS and AG with $h=\pi$ and $\gamma\in\{0.1,0.01,0.001\}$. In bold the AG reported in Table~\ref{tab:applications}.}
  \label{tab:crossed_insteval_supp}
\end{table}

\begin{table}[!htbp]
  \centering\footnotesize\setlength{\tabcolsep}{3pt}
\begin{tabular}{lrrr@{\hspace{8pt}}rrr@{\hspace{14pt}}rrr@{\hspace{8pt}}rrr}
\toprule
 & \multicolumn{6}{c}{Coefficients} & \multicolumn{6}{c}{Standard  deviations $\sigma_k$} \\
\cmidrule(lr){2-7}\cmidrule(lr){8-13}
 & \multicolumn{3}{c}{ESS per $10^3$ iterations} & \multicolumn{3}{c}{ESS per second} & \multicolumn{3}{c}{ESS per $10^3$ iterations} & \multicolumn{3}{c}{ESS per second} \\
\cmidrule(lr){2-4}\cmidrule(lr){5-7}\cmidrule(lr){8-10}\cmidrule(lr){11-13}
 &  & \multicolumn{2}{c}{AG, $\gamma=$} &  & \multicolumn{2}{c}{AG, $\gamma=$} &  & \multicolumn{2}{c}{AG, $\gamma=$} &  & \multicolumn{2}{c}{AG, $\gamma=$} \\
\cmidrule(lr){3-4}\cmidrule(lr){6-7}\cmidrule(lr){9-10}\cmidrule(lr){12-13}
Quantity & NUTS & \bfseries\boldmath $0.01$ & $0.001$ & NUTS & \bfseries\boldmath $0.01$ & $0.001$ & NUTS & \bfseries\boldmath $0.01$ & $0.001$ & NUTS & \bfseries\boldmath $0.01$ & $0.001$ \\
\midrule
\multicolumn{13}{l}{\emph{Fixed effects}} \\
\quad intercept & 0.67 & \bfseries\boldmath 2.1 & 8.9 & 0.12 & \bfseries\boldmath 0.089 & 0.38 &  &  &  &  &  &  \\
\quad ind.\ income & 0.57 & \bfseries\boldmath 29.4 & 83.1 & 0.11 & \bfseries\boldmath 1.2 & 3.5 &  &  &  &  &  &  \\
\quad state income & 1.8 & \bfseries\boldmath 972.6 & 153.9 & 0.33 & \bfseries\boldmath 41.0 & 6.5 &  &  &  &  &  &  \\
\quad prev.\ turnout & 2.0 & \bfseries\boldmath 1{,}043.5 & 193.5 & 0.38 & \bfseries\boldmath 43.9 & 8.2 &  &  &  &  &  &  \\
\addlinespace
\multicolumn{13}{l}{\emph{Sets of random effects $a^{(k)}$ (coefficients: mean of the ESS over the $G_k$ levels)}} \\
\quad age & 0.78 & \bfseries\boldmath 3.7 & 13.6 & 0.14 & \bfseries\boldmath 0.16 & 0.57 & 1.4 & \bfseries\boldmath 10.5 & 6.2 & 0.26 & \bfseries\boldmath 0.44 & 0.26 \\
\quad ethnicity & 1.1 & \bfseries\boldmath 5.8 & 20.6 & 0.20 & \bfseries\boldmath 0.24 & 0.87 & 1.2 & \bfseries\boldmath 17.7 & 9.0 & 0.23 & \bfseries\boldmath 0.74 & 0.38 \\
\quad state & 2.3 & \bfseries\boldmath 1{,}531.0 & 326.5 & 0.42 & \bfseries\boldmath 64.5 & 13.7 & 0.45 & \bfseries\boldmath 32.8 & 8.3 & 0.083 & \bfseries\boldmath 1.4 & 0.35 \\
\quad income & 0.82 & \bfseries\boldmath 30.6 & 80.4 & 0.15 & \bfseries\boldmath 1.3 & 3.4 & 0.48 & \bfseries\boldmath 16.1 & 4.7 & 0.089 & \bfseries\boldmath 0.68 & 0.20 \\
\quad age$\times$ethnicity & 1.6 & \bfseries\boldmath 543.6 & 189.8 & 0.29 & \bfseries\boldmath 22.9 & 8.0 & 0.64 & \bfseries\boldmath 67.9 & 18.3 & 0.12 & \bfseries\boldmath 2.9 & 0.77 \\
\quad age$\times$state & 3.0 & \bfseries\boldmath 957.9 & 110.9 & 0.56 & \bfseries\boldmath 40.3 & 4.7 & 0.72 & \bfseries\boldmath 38.4 & 5.9 & 0.13 & \bfseries\boldmath 1.6 & 0.25 \\
\quad age$\times$income & 1.5 & \bfseries\boldmath 324.5 & 219.5 & 0.28 & \bfseries\boldmath 13.7 & 9.2 & 1.4 & \bfseries\boldmath 52.1 & 10.7 & 0.26 & \bfseries\boldmath 2.2 & 0.45 \\
\quad ethnicity$\times$state & 3.1 & \bfseries\boldmath 1{,}879.5 & 577.7 & 0.57 & \bfseries\boldmath 79.2 & 24.3 & 0.30 & \bfseries\boldmath 10.9 & 1.7 & 0.055 & \bfseries\boldmath 0.46 & 0.071 \\
\quad ethnicity$\times$income & 2.0 & \bfseries\boldmath 603.5 & 189.6 & 0.36 & \bfseries\boldmath 25.4 & 8.0 & 1.2 & \bfseries\boldmath 73.7 & 16.0 & 0.21 & \bfseries\boldmath 3.1 & 0.67 \\
\quad state$\times$income & 3.1 & \bfseries\boldmath 1{,}167.2 & 139.2 & 0.58 & \bfseries\boldmath 49.2 & 5.9 & 0.34 & \bfseries\boldmath 21.2 & 3.4 & 0.064 & \bfseries\boldmath 0.89 & 0.14 \\
\bottomrule
\end{tabular}
  \caption{Probit model on the voter data. ESS per $10^3$ iterations and per second, for NUTS and AG with $h=\pi$ and $\gamma\in\{0.1,0.01,0.001\}$. GS and AG with $\gamma=0.1$ have not converged within the burn-in ($\hat i_{1.01}>N/3$) and are not shown. 
  In bold the AG reported in Table~\ref{tab:applications}. }
  \label{tab:probit_voter_supp}
\end{table}

\begin{table}[!htbp]
  \centering\footnotesize\setlength{\tabcolsep}{3pt}
\begin{tabular}{lrrrrrrrrr}
\toprule
 & $\mu$ & $\bar a$ & $\bar b$ & $\bar u^{\mathsf T}\bar v$ & $\|UV^{\mathsf T}\|_{\mathrm{rms}}$ & $\sigma_0$ & $\sigma_a$ & $\sigma_b$ & $\sigma_F$ \\
\midrule
ESS per $10^3$ iterations & 27.5 & 93.6 & 56.2 & 337.7 & 48.7 & 4{,}592.0 & 883.3 & 178.6 & 56.6 \\
ESS per second & 0.020 & 0.069 & 0.042 & 0.25 & 0.036 & 3.4 & 0.66 & 0.13 & 0.042 \\
\bottomrule
\end{tabular}
  \caption{Matrix factorisation on MovieLens 32M. ESS of all the monitored quantities, for AG ($h=\pi$, $\gamma = 0.1$). GS, NUTS, AG ($\gamma=0.01$) and AG ($\gamma=0.001$) have not converged within the burn-in ($\hat i_{1.01}>N/3$) and are not shown.}
  \label{tab:mf_movielens_supp}
\end{table}

\paragraph{Computing environment.}
The experiments of Section~\ref{sec:sim_study_conditionally_conjugate_models} were run on a server with AMD EPYC 7713 processors, in Julia 1.12 with single-threaded BLAS. Each chain runs on a single thread.

\begin{table}[!htbp]
  \centering\footnotesize\setlength{\tabcolsep}{3pt}
\begin{tabular}{lrrrrr}
\toprule
 & \multicolumn{2}{c}{Warm-up} & step size & leapfrog steps & kept \\
\cmidrule(lr){2-3}
Application & transitions & gradient evaluations & after warm-up & per transition & transitions \\
\midrule
Crossed random effects (InstEval) & 1000 & 88451--109968 & 0.038--0.057 & 63--127 & 5208--10417 \\
Probit regression (voter data) & 1000 & 315672--361458 & 0.01--0.013 & 255--1023 & 1302--2543 \\
Matrix factorisation (MovieLens) & 1000 & 319899--356098 & 0.023--0.027 & 127--255 & 117--234 \\
\bottomrule
\end{tabular}
  \caption{NUTS: warm-up cost, step size after warm-up and leapfrog steps per transition
  (ranges over the 5 chains).}
  \label{tab:nuts_settings}
\end{table}
\ifdefined\JRSSBPageAudit\else
  \end{appendices}
\fi

\end{document}